\documentclass[prd,twocolumn,superscriptaddress,nofootinbib,amsmath,amssymb,floatfix]{revtex4-2}

\usepackage{graphicx}
\usepackage{dcolumn}
\usepackage{bm}
\usepackage{xcolor}
\usepackage{booktabs}
\usepackage[colorlinks=true,linkcolor=blue,citecolor=blue,urlcolor=blue]{hyperref}
\usepackage{orcidlink}

\newcommand{\PT}{\mathrm{PT}}
\newcommand{\FC}{\mathrm{FC}}
\newcommand{\LC}{\mathrm{LC}}
\newcommand{\Tr}{\mathrm{Tr}}

\newcommand{\ang}[1]{\langle #1\rangle}

\begin{document}

\title{Exact bounds on the full-color to leading-color ratio\\ of squared six-gluon MHV tree amplitudes}

\author{Sanmay Ganguly\,\orcidlink{0000-0003-1285-9261}}
\email{sanmay@iitk.ac.in}
\affiliation{Department of Physics, Indian Institute of Technology Kanpur, Uttar Pradesh 208016, India}

\date{\today}

\begin{abstract}
Leading-color event generation starts from the standard approximation
$\sum_{\rm colors}|\mathcal M_n|^2\simeq N^{n-2}(N^2-1)\sum_{\sigma\in\mathcal O_n}|A_\sigma|^2$ for $n$ gluons in SU($N$) gauge
theory and reweights events to full color with the ratio $r$ of the full-color to the leading-color squared amplitude, for
which this approximation gives $r=1-1/N^2$. We ask which values $r$ can take. For tree-level MHV amplitudes of any
multiplicity and every $N$, the formula is exact for the color sum taken without complex conjugation, and for the physical
color sum whenever all but one of the gluon directions lie on one circle of the celestial sphere, which for real momenta
means planar events. Six gluons are the first multiplicity at which the subleading-color term is not fixed. There we prove
that MHV amplitudes obey $1-1/N^2\le r_{\rm MHV}\le(1-1/N^2)(1+3/(2N^2))$, that is $8/9\le r_{\rm MHV}\le28/27$ for SU(3). The floor holds because the subleading term is manifestly positive, an explicit sum of squares of Mandelstam and parity-odd
invariants, and it is reached only by
planar events. The ceiling is reached only when the six gluons move along the coordinate axes of some Lorentz frame.
Representation theory of the color space and the coherent radiation pattern of one gluon off the other five explain much of
this structure. For other helicities the Kleiss-Kuijf relations confine $r$ between exact rational eigenvalues of the color
matrix, and in four dimensions the helicity sectors decouple. As a possible use, full-color reweighting of six-gluon
MHV events that are unweighted separately from the other helicities would have a safe maximum weight known in advance
and would accept at least $6/7$ of them.
\end{abstract}

\maketitle

\section{Introduction}
\label{sec:intro}

Multi-jet final states, produced mainly by gluons in the initial state, are among the most expensive processes to simulate for the Large Hadron Collider (LHC) program~\cite{HSFPhysicsEventGeneratorWG:2020gxw,Campbell:2022qmc,Bothmann:2023gew,vanBeekveld:2026uxl},
and much of the cost comes from color factors. A full-color (FC) squared amplitude for $n$ gluons is a quadratic form in
the $(n-1)!$ color-ordered amplitudes of the trace basis~\cite{Berends:1987cv,Mangano:1987xk,Mangano:1990by}, of which only $(n-2)!$ are
independent~\cite{Kleiss:1988ne,DelDuca:1999rs}. The leading-color (LC) approximation keeps only the diagonal of this form.
Frederix and Vitos compensated for this gap between LC and FC with an algorithm for the event weights~\cite{Frederix:2024uvy}. Events are generated and unweighted at leading color and
then reweighted to full color with the factor $r=|\mathcal M_\FC|^2/|\mathcal M_\LC|^2$, the ratio of the full-color and
leading-color squared amplitudes. This gives the exact FC prediction at a cost close to that of LC. Their AmpliCol program
extends the idea to general Standard Model processes, with run times that grow exponentially, rather than factorially, with the
multiplicity~\cite{Frederix:2026ejl}. The reweighting is exact only if its maximum weight is not exceeded, and its
efficiency depends on how far $r$ spreads. So the values that $r$ can take matter in practice.

Exact properties of $r$ have yet to be established. Every leading-color method starts from the classic formula of Mangano, Parke and
Xu~\cite{Mangano:1987xk,Mangano:1990by},
$\sum_{\rm colors}|\mathcal M_n|^2\simeq{N^{n-2}(N^2-1)}\sum_{\sigma\in\mathcal O_n}|A_\sigma|^2$, which drops the subleading
terms and, in terms of $r$, states that $r\simeq1-1/N^2$. Mangano and Parke showed that it is exact for four and five gluons,
and they wrote the six-gluon correction in closed form~\cite{Mangano:1990by}. Since then, most work on color has gone in other
directions. One line of work builds good bases for color space and explicit color
tensors~\cite{DelDuca:1999rs,Maltoni:2002mq,Keppeler:2012ih,Du:2015apa,Sjodahl:2018cca,Chargeishvili:2024pnq,Bourjaily:2024jbt,Bourjaily:2025hvq,Bourjaily:2026whq}. Another
treats exact color efficiently, with color-dressed recursion, color sampling, multiplet bases and fast Fourier transforms
on the symmetric group~\cite{Duhr:2006iq,Isaacson:2018zdi,Bolinder:2025gbj,Frederix:2026cay,Frederix:2026lml}. A third studies subleading color in
fixed-order calculations and parton showers~\cite{Frederix:2021wdv,Czakon:2025wgs,Platzer:2018pmd,Hamilton:2020rcu,Hoche:2020pxj,DeAngelis:2020rvq}.
Whether the six-gluon correction has a definite sign has not been settled, analytically. In this paper we ask a more basic question: which
values can $r$ take, and which of them are fixed exactly by the Slavnov-Taylor identities~\cite{Taylor:1971ff,Slavnov:1972fg}, by the Kleiss-Kuijf (KK)~\cite{Kleiss:1988ne}
and Bern-Carrasco-Johansson (BCJ)~\cite{Bern:2008qj} relations, or by the Parke-Taylor form of MHV
amplitudes~\cite{Parke:1986gb}? We work with tree-level pure-gluon amplitudes throughout.

For MHV amplitudes two exact identities, valid at every multiplicity, explain why the familiar formula works so well.
Without complex conjugation, the color sum of an MHV amplitude is given exactly by the same formula, at any multiplicity
and for every $N$, so all subleading color of MHV amplitudes comes from complex conjugation. A refinement of this result
pairs two configurations that differ in the direction of one gluon. It fixes $r_{\rm MHV}=1-1/N^2$ whenever $n-1$ of the
momenta span a three-dimensional subspace, that is, whenever $n-1$ of the gluon directions lie on one circle of the celestial
sphere. For real momenta this means planar events. Both identities rest on an exact color-dressed eikonal insertion, which is the
Ward identity of a Kac-Moody current algebra on the celestial sphere~\cite{Nair:1988bq}. What is new here are these identities
and what they imply for the physical, conjugated color sum: where it equals the approximate value, and how far it can depart from it.

Up to five gluons the KK relations leave no room for a correction. Six gluons are the first multiplicity at which the
subleading-color term is not fixed, and there we bound it from both sides. The conventional estimate is a sharp lower bound,
because the subleading-color term is an explicit sum of 60 squares of polynomials in the Mandelstam and parity-odd
invariants. The squares carry a representation of $S_6$ tied to its exceptional outer automorphism, and the same certificate gives all
the cases of equality, which are the planar events. A second, larger sum-of-squares certificate shows that $r_{\rm MHV}$ never
exceeds $(1-1/N^2)(1+3/(2N^2))$, which is $28/27$ for SU(3). An exact ideal-membership computation shows that this ceiling
is reached only when the six gluon directions form a regular octahedron in some Lorentz frame. We also explain much of this
structure. The KK subspace of six gluons splits into three irreducible representations of the permutation group, and the
subleading-color term is fixed by how the amplitude is shared among them. This gives a proof by hand of the Mangano-Parke
form of the subleading term. The octahedron is a strict local maximum for reasons of symmetry, and the coherent radiation
pattern of one gluon off the other five gives $r_{\rm MHV}$ in closed form along a family of configurations through it.

For helicities other than MHV the bounds come from linear algebra. On the KK subspace the spectrum of the color matrix is
rational up to seven gluons, and we derive it exactly. At six points the KK relations alone would allow $r$ as low as
$40/81$. For two incoming gluons, however, our numerics strongly suggest that the BCJ relations raise the floor back to
$8/9$ for all helicities. With three incoming gluons they do not. We trace part of this difference to real solutions of the
scattering equations. For generic kinematics in five or more dimensions they cannot occur with two incoming gluons, and we
found none at the four-dimensional points we sampled. In four dimensions we prove that the helicity sectors decouple,
through an identity for Parke-Taylor factors whose celestial coordinates are related by a rational map of degree two. The
floor then reduces to one inequality for NMHV amplitudes. Beyond six points the floor would follow from the positivity of a family
of partial genus sums, which we test at seven and eight points. At seven points a semidefinite search finds no certificate
of the six-point type, and at ten points one of the partial sums becomes negative near planar events.

Our proofs for MHV amplitudes follow one plan. The hard part of $r_{\rm MHV}$ is complex conjugation. We therefore first
prove identities for the color sum without conjugation, which is a rational function of the celestial coordinates. Adding a
gluon then acts on the amplitude of the other gluons through the exact color-dressed eikonal current. An induction on the
number of gluons, closed by Liouville's theorem, gives the holomorphic color sum and its pairing refinement. Conjugation
enters only at the end. When all directions, or all but one, lie on a circle, a Lorentz transformation makes conjugation act on at most one celestial coordinate, and this is why $r_{\rm MHV}$ is fixed exactly there. At six points the problem reduces to
one interference term, and each bound to the positivity of one polynomial. We prove positivity with sum-of-squares
certificates. They are found numerically but checked exactly: each is a polynomial identity, and Lorentz covariance and a
degree count reduce it to finitely many exact evaluations. The cases of equality follow from the condition that every square
vanishes.

The results may also be useful in event generation. If six-gluon MHV events are unweighted separately from the other
helicities, their largest reweighting factor is known in advance and need not be estimated from a sample, and the full-color reweighting accepts at least $6/7$ of them. For NMHV
events only the Kleiss-Kuijf bound $104/81$ is proved. Exact properties of $r$ also constrain neural-network surrogates for
it~\cite{Villadamigo:2025our}: a surrogate that violates them is certainly wrong, whatever its training data. We leave this
application to separate work.

The paper is organized as follows. Section~\ref{sec:setup} sets up our conventions and the color algebra, writes MHV
amplitudes in celestial coordinates, and organizes the color sum in powers of $1/N^2$; its partial-sum formula relates the
question of a floor to the signs of partial genus sums. Section~\ref{sec:spectra} opens with a short roadmap of our bounds
and of the physics behind them, the interference of different cubic diagrams. It then derives the range of $r$ that the KK
relations allow, with the representations of the permutation group that organize it, and studies numerically how far the
BCJ relations narrow it. Section~\ref{sec:identities} proves the exact identities for MHV amplitudes.
Section~\ref{sec:floor} proves the six-point floor. Section~\ref{sec:ceiling} proves the ceiling, explains the structure of the two bounds and draws the consequences for event generation. Section~\ref{sec:beyond} collects what we know
beyond six points, and Sec.~\ref{sec:conclusions} concludes. The appendices describe the amplitude generator and the event
samples behind our numbers and test the amplitudes, derive the five-point truncation of the genus expansion from the pairing
identity, give the computer-assisted parts of the six-point proofs, prove the Mangano-Parke form with Schur's lemma, discuss
the real solutions of the scattering equations, prove that the helicity sectors decouple in four dimensions, draw the genus
expansion in double-line notation, evaluate the color factors of interfering diagrams, and prove the color identities, the
dressed eikonal insertion and the pairing identity of Sec.~\ref{sec:identities}.

\section{Color sums and the ratio $r$}
\label{sec:setup}

The color orderings of the $n$ gluons are labeled by $\sigma=(\sigma_1,\dots,\sigma_n)$, up to cyclic shifts and with
indices taken modulo $n$, and $\mathcal O_n$ denotes the set of all $(n-1)!$ of them. The reversed ordering is
$\sigma^R=(\sigma_n,\dots,\sigma_1)$. When two traces are contracted, what matters is how their color lines join up. We
encode this by regarding $\sigma$ also as the permutation $\hat\sigma$ that sends each gluon to its right-hand neighbor,
$\hat\sigma(\sigma_k)=\sigma_{k+1}$. Then $\sigma^R$ corresponds to $\hat\sigma^{-1}$. For any permutation $\pi$ we write
$c(\pi)$ for the number of its cycles, counting fixed points.

We use the kinematic and color conventions of Badger, Henn, Plefka and Zoia~\cite{Badger:2023eqz}. The metric is $\eta={\rm diag}(+,-,-,-)$, and all momenta are outgoing. A massless momentum is written as
$p^{\dot\alpha\alpha}=\tilde\lambda^{\dot\alpha}\lambda^\alpha$, and the brackets are
$\ang{ij}=\lambda_i^\alpha\lambda_{j\alpha}$ and $[ij]=\tilde\lambda_{i\dot\alpha}\tilde\lambda_j^{\dot\alpha}$, so that
$s_{ij}=2p_i\cdot p_j=\ang{ij}[ji]$. An incoming leg is continued as $|{-p}\rangle=i|p\rangle$, $|{-p}]=i|p]$. The conventions matter
only through overall phases, which cancel in every color sum below. The gluon polarizations and the color-ordered Feynman rules
enter only the numerical evaluation of the amplitudes. They are given in App.~\ref{app:generator}, with the tests of our code
against Ref.~\cite{Badger:2023eqz}. Couplings are absorbed into the color-ordered amplitudes. Every $n$-gluon tree amplitude
carries the factor $g_s^{n-2}$, where $g_s$ is the strong coupling, so it cancels in $r$ and factors out of every color sum below.

\subsection{Color algebra and the ratio $r$}
\label{sec:colour}

For the color algebra we use Hermitian generators $T^a$ of U($N$), $a=0,\dots,N^2-1$, normalized to
\(\Tr(T^aT^b)=\delta^{ab}\), with \(T^0=N^{-1/2}\mathbf 1\) the U(1) generator. Dropping $a=0$ gives SU($N$). The generators
obey \([T^a,T^b]=i\sqrt2\sum_{c=1}^{N^2-1}f^{abc}T^c\) and the Fierz identity
\(\sum_{a=0}^{N^2-1}T^a_{ij}T^a_{kl}=\delta_{il}\delta_{jk}\). The color-dressed tree amplitude is
\begin{equation}
\begin{gathered}
\mathcal M^{a_1\cdots a_n}=\sum_{\sigma\in\mathcal O_n}A_\sigma\,t_\sigma^{a_1\cdots a_n},\\
t_\sigma^{a_1\cdots a_n}=\Tr(T^{a_{\sigma_1}}\cdots T^{a_{\sigma_n}}),
\end{gathered}
\end{equation}
where the $A_\sigma$ are the color-ordered amplitudes with couplings absorbed. For fixed momenta and helicities we collect
them into the vector $A=(A_\sigma)_{\sigma\in\mathcal O_n}\in\mathbb C^{(n-1)!}$. Its complex conjugate is
$\overline{A}=(\overline{A_\sigma})_{\sigma\in\mathcal O_n}$, with $\overline{A_\sigma}={\rm Re}\,A_\sigma-i\,{\rm Im}\,A_\sigma$, and
$A^\dagger=\overline{A}^{\,T}$ is its conjugate transpose. The bar denotes complex conjugation throughout. Summing over colors
gives
\begin{equation}
\begin{gathered}
|\mathcal M_\FC|^2\equiv\sum_{a_1,\dots,a_n=1}^{N^2-1}|\mathcal M^{a}|^2=A^\dagger CA,\\
C_{\sigma\tau}\equiv C^{{\rm SU}(N)}_{\sigma\tau}=\sum_{a_1,\dots,a_n=1}^{N^2-1}\overline{t_\sigma^a}\,t_\tau^a ,
\end{gathered}
\end{equation}
with $a=(a_1,\dots,a_n)$ running over SU($N$) indices. We will also need the color sum \emph{without} complex conjugation,
$\ang{X,Y}=\sum_{a_1,\dots,a_n=0}^{N^2-1}X^{a_1,\dots,a_n}Y^{a_1,\dots,a_n}$, with the $a_i$ running over U($N$) indices. For example,
$\ang{\mathcal M,\mathcal M}$ is the color sum of $\mathcal M\cdot\mathcal M$, not of $\overline{\mathcal M}\cdot\mathcal M$.

Everything below rests on three standard facts about these sums. Contracting two traces with the Fierz identity joins
their color lines into closed loops, each worth a factor $N$, as in 't~Hooft's double-line
notation~\cite{tHooft:1973alw,Maltoni:2002mq,DelDuca:1999rs}. The loops are the cycles of $\hat\sigma\hat\rho$, so that
$\ang{t_\sigma,t_\rho}=N^{c(\hat\sigma\hat\rho)}$. Hermiticity reverses a trace under complex conjugation,
$\overline{t_\sigma}=t_{\sigma^R}$. Together the two facts give the color matrix
\begin{equation}
C_N[\sigma,\tau]=N^{c(\hat\sigma\hat\tau^{-1})}
\label{eq:CN}
\end{equation}
for U($N$). Finally, the U(1) gluon decouples. If one index is $a_j=0$, then $t_\sigma=N^{-1/2}t_{\sigma\setminus j}$, where
$\sigma\setminus j$ is the ordering $\sigma$ with $j$ removed. All components of $\mathcal M$ with a U(1) index are therefore
combinations of the sums $\sum_{\sigma\supset\sigma'}A_\sigma$ over the $n-1$ ways of inserting $j$ into an ordering
$\sigma'$ of the other gluons, that is, over the orderings with $\sigma\setminus j=\sigma'$. These sums vanish by the U(1)
decoupling identity. For physical amplitudes the U($N$) and SU($N$) color sums therefore agree,
$A^\dagger C^{{\rm SU}(N)}A=A^\dagger C_NA$.

We therefore use the simpler U($N$) form $C_N$ throughout. Its diagonal entries equal $N^n$, which suggests the planar
normalization of leading color,
\begin{equation}
|\mathcal M_\LC|^2=N^n A^\dagger A,\qquad r=\frac{|\mathcal M_\FC|^2}{|\mathcal M_\LC|^2}=\frac{A^\dagger C_NA}{N^nA^\dagger A}.
\label{eq:r}
\end{equation}
AmpliCol~\cite{Frederix:2026ejl} uses the same normalization, with the gluon leading-color factor $N_c^n\delta_{\sigma\tau}$. With
AmpliCol's own trace algebra, as implemented in pyAmpliCol~\cite{Frederix:2026lml}, we checked that its
full-color matrix agrees with ours entry by entry for $n=4,5,6$. The $r$ of this paper is therefore exactly AmpliCol's
reweighting factor for gluons. The earlier convention of Ref.~\cite{Frederix:2024uvy} uses the SU($N$) diagonal instead,
$|\mathcal M_\LC|^2=\sum_{\sigma\in\mathcal O_n}C^{{\rm SU}(N)}_{\sigma\sigma}|A_\sigma|^2$. That diagonal is also constant, so
the two conventions differ by a fixed factor, $C^{{\rm SU}(N)}_{\sigma\sigma}/N^n=0.626$, $0.555$ and $0.493$ for SU(3) at
$n=4,5,6$. All thresholds quoted below ($8/9$, $40/81$, \dots) refer to Eq.~\eqref{eq:r}.

The amplitudes do not fill the whole space of orderings. The KK relations~\cite{Kleiss:1988ne} confine them to a fixed subspace of
dimension $(n-2)!$, and the BCJ relations~\cite{Bern:2008qj,Bern:2019prr} cut this down further to a kinematics-dependent subspace of
dimension $(n-3)!$~\cite{Cachazo:2013gna}. We build the latter directly from the Mandelstam invariants, so we can work in any number of
dimensions.

\subsection{MHV amplitudes in celestial coordinates}
\label{sec:celestial}

MHV amplitudes are most naturally written in terms of the directions of the gluons. For the $i$-th external leg we write $\lambda_i=t_i(1,z_i)$ and
label its massless momentum by a complex number $z_i$, its celestial coordinate. Then $\ang{ij}=t_it_j(z_j-z_i)$. For a
real momentum the celestial coordinate is the stereographic image of the direction of motion $\hat n_i$ on the celestial
sphere, $z_i=(\hat n_i^1+i\hat n_i^2)/(1+\hat n_i^3)$. In our spinor conventions
\begin{equation}
p_i^\mu=\tfrac12\,{\rm sgn}(E_i)\,|t_i|^2\,\big(1+|z_i|^2,\;2\,{\rm Re}\,z_i,\;2\,{\rm Im}\,z_i,\;1-|z_i|^2\big),
\label{eq:dict}
\end{equation}
for incoming ($E_i<0$) and outgoing gluons alike. We will use two consequences many times. The Mandelstam invariants are
$s_{ij}={\rm sgn}(E_iE_j)\,|t_it_j|^2\,|z_i-z_j|^2$, and the parity-odd invariant of four momenta,
$\varepsilon(p_a,p_b,p_c,p_d)=\det(p_a,p_b,p_c,p_d)$, is proportional to the determinant of the four vectors
$(1,{\rm Re}\,z,{\rm Im}\,z,|z|^2)$. Four momenta are therefore linearly dependent exactly when their four directions lie on
one circle of the celestial sphere. More generally, a set of momenta spans only a three-dimensional subspace exactly when
all their directions lie on one circle. Planar momentum configurations, that is, $(2+1)$-dimensional kinematics, are the simplest example. A Lorentz
transformation acts on undotted spinors as $\lambda\mapsto M\lambda$, with
$M=\big(\begin{smallmatrix}\delta&\gamma\\ \beta&\alpha\end{smallmatrix}\big) \in{\rm SL}(2,\mathbb C)$. The corresponding action of
the Lorentz group on the celestial coordinates is realized through M\"obius transformations
$z\mapsto(\alpha z+\beta)/(\gamma z+\delta)$~\cite{Pasterski:2017ylz,Zhu:2026ofh}, which map circles to circles.

Let us define the Parke-Taylor factors of the celestial coordinates,
\begin{equation}
\begin{aligned}
\PT_\sigma(z)&=\prod_{k=1}^n\frac{1}{z_{\sigma_k}-z_{\sigma_{k+1}}},\\
\PT_{\sigma^R}(z)&=(-1)^n\PT_\sigma(z) .
\end{aligned}
\label{eq:PT}
\end{equation}
Here $z=(z_1,\dots,z_n)$ denotes the celestial coordinates of the $n$ gluons. With the measure on the
moduli space of $n$ points, $\PT_\sigma$ is the canonical form of the region in which real points are ordered as in $\sigma$, a
positive geometry~\cite{Arkani-Hamed:2017tmz,Arkani-Hamed:2017mur}.
The MHV amplitude with negative-helicity gluons $a$ and $b$ is~\cite{Parke:1986gb}
\begin{equation}
\begin{aligned}
A_\sigma&=i\,g_s^{n-2} \frac{\ang{ab}^4}{\ang{\sigma_1\sigma_2}\cdots\ang{\sigma_n\sigma_1}}\\
&=(-1)^n\,i\,g_s^{n-2}\ang{ab}^4\Big(\prod_{i=1}^n t_i^{-2}\Big)\PT_\sigma(z).
\end{aligned}
\label{eq:mhvamp}
\end{equation}
The prefactor, including the coupling factor $g_s^{n-2}$, is common to all orderings and drops out of the numerator and the
denominator of Eq.~\eqref{eq:r}, leaving
\begin{equation}
r_{\rm MHV}(z)=\frac{\PT(z)^\dagger C_N\PT(z)}{N^n\,\PT(z)^\dagger\PT(z)} .
\label{eq:rMHV}
\end{equation}
Two features of this formula will matter. It depends only on the directions of the gluons, not on which two of them carry
negative helicity. For real momenta the anti-MHV amplitudes give the same value, so $r_{\rm MHV}$ is blind to helicity. It is
also Lorentz invariant, because under a M\"obius transformation every $\PT_\sigma$ picks up the same factor
$\prod_{i=1}^n(\gamma z_i+\delta)^2$.

\subsection{The $1/N^2$ expansion}
\label{sec:expansion}

We now organize the color sum in powers of $1/N^2$, as in 't~Hooft's large-$N$
expansion~\cite{tHooft:1973alw,Coleman:1985rnk,Manohar:1998xv,Moshe:2003xn,Srednicki:2007qs,Schwartz:2014sze}. Gluing the trace of
$\sigma$ to the conjugate trace of $\tau$ gives a closed orientable surface. It is made of two polygons, one for each trace,
with one side for each gluon. Each side of one polygon is glued to the side of the same gluon in the other, and the corners
join up into one vertex for each color loop. The surface has two faces, $n$ edges and $c(\hat\sigma\hat\tau^{-1})$
vertices, so its Euler characteristic is $c(\hat\sigma\hat\tau^{-1})-n+2=2-2g$, where $g$ is the genus of the closed
surface~\cite{tHooft:1973alw}. The number of color loops therefore fixes
the genus $g$, through $c(\hat\sigma\hat\tau^{-1})=n-2g$. This number always has the parity of $n$, since both $\hat\sigma$
and $\hat\tau$ are $n$-cycles, and it is at least one, so the genus never exceeds $g_{\max}=\lfloor(n-1)/2\rfloor$. Every
ordering reaches this bound with its reverse. Appendix~\ref{app:genus} draws the same count in 't~Hooft's double-line notation
and works it out for six gluons. For any vector of partial amplitudes we collect the interference terms by genus and define
their partial sums,
\begin{equation}
\begin{gathered}
H_g=\sum_{\substack{\sigma,\tau\in\mathcal O_n\\ c(\hat\sigma\hat\tau^{-1})=n-2g}}\overline{A_\sigma}\,A_\tau,\qquad
\Gamma_k=\sum_{g=0}^kH_g \,,
\end{gathered}
\label{eq:Hg}
\end{equation}
so that $A^\dagger C_NA=\sum_{g=0}^{g_{\max}}N^{n-2g}H_g$. The planar term ($g=0$) is
$H_0= A^\dagger A \equiv L$, and the non-planar terms are given by
\begin{equation*}
\begin{gathered}
H_g=2\!\!\sum_{\substack{\{\sigma,\tau\}\subset\mathcal O_n\\ c(\hat\sigma\hat\tau^{-1})=n-2g}}\!\!{\rm Re}\big(\overline{A_\sigma}\,A_\tau\big)\qquad(g\ge1) \,.
\end{gathered}
\end{equation*}
The summation runs over the
${(n-1)!\,d_g(n)/2}$ unordered pairs at genus $g$: each of the $(n-1)!$ rows of the color matrix~\eqref{eq:CN} has $d_g(n)$
entries equal to $N^{n-2g}$, one for each ordering $\tau$ that forms a genus-$g$ pair with the ordering $\sigma$ of that row,
and each pair appears in two rows (App.~\ref{app:genus}). So $H_0$ collects the squared moduli of the partial amplitudes, and each $H_g$ with $g\ge1$ collects
interference terms between different orderings: it is real, but for a general vector it can have either sign. The sum of all
terms is $\Gamma_{g_{\max}}=A^\dagger C_1A=|\sum_{\sigma\in\mathcal O_n}A_\sigma|^2$.

For amplitudes this last sum vanishes. Every ordering arises exactly once by inserting a given gluon $j$ into an ordering
$\sigma'$ of the others, so $\sum_{\sigma\in\mathcal O_n}A_\sigma=\sum_{\sigma'\in\mathcal O_{n-1}}\sum_{\sigma\supset\sigma'}A_\sigma$,
and each inner sum vanishes by the U(1) decoupling identity of Sec.~\ref{sec:colour}. Hence $\Gamma_{g_{\max}}=0$. Let us define
$G=g_{\max}$. Since $H_g=\Gamma_g-\Gamma_{g-1}$ with $\Gamma_{-1}=0$, a summation by parts in
$A^\dagger C_NA=\sum_{g=0}^{G}N^{n-2g}H_g$, with $g=k+1$ in the second sum, gives
\begin{equation}
\begin{aligned}
A^\dagger C_NA&=\sum_{g=0}^{G}N^{n-2g}\Gamma_g-\sum_{k=0}^{G-1}N^{n-2k-2}\Gamma_k\\
&=(N^2-1)\sum_{k=0}^{G-1}N^{n-2-2k}\Gamma_k+N^{n-2G}\Gamma_G .
\end{aligned}
\label{eq:sumparts}
\end{equation}
The last term is zero, since $\Gamma_G=0$. Dividing by $N^nL$ and using $\Gamma_0=H_0=L$ for the $k=0$ term gives
\begin{equation}
r=\Big(1-\frac1{N^2}\Big)\Big(1+\sum_{k=1}^{g_{\max}-1}N^{-2k}\,\frac{\Gamma_k}{L}\Big)
\label{eq:partial}
\end{equation}
exactly, for every $N$. The leading-color value $1-N^{-2}$ is thus corrected by the partial genus sums $\Gamma_k$, and the
floor holds whenever these are non-negative. Without complex conjugation the answer is simple: for MHV amplitudes
every unconjugated partial sum with $k\ge1$ vanishes (Sec.~\ref{sec:holo}).

The number of partial sums that enter depends on the parity of $n$. For even $n$ the sum in Eq.~\eqref{eq:partial} stops at
$k=(n-4)/2$. For odd $n$ it formally runs to $k=(n-3)/2$, but the last term is $-H_{(n-1)/2}$, the top-genus form, built
from pairs of orderings that form a single color loop. Appendix~\ref{app:interference} shows that this form vanishes on the KK
subspace for every odd $n\ge5$, so that the sum then stops at $k=(n-5)/2$. At six points Eq.~\eqref{eq:partial} has a single correction,
$r=(1-N^{-2})(1+N^{-2}\Gamma_1/L)$, and this is the form on which the six-point floor and ceiling of
Secs.~\ref{sec:floor} and \ref{sec:ceiling} rest.

\section{Spectral bounds}
\label{sec:spectra}

The simplest bounds come from linear algebra. Linear relations among the color-ordered amplitudes, such as the KK relations,
confine the amplitude vector $A$ to the subspace $S\subset\mathbb C^{(n-1)!}$ of all vectors that obey them. The ratio $r$ of
Eq.~\eqref{eq:r} then lies between the minimum and the maximum of $v^\dagger C_Nv/(N^nv^\dagger v)$ over the nonzero vectors
$v\in S$. We call the stationary values of this quotient the eigenvalues of $C_N/N^n$ on $S$; they are the roots of
Eq.~\eqref{eq:pencil} below. The more relations we know, the
smaller is $S$ and the narrower this range.

The physics behind these bounds is interference. A single cubic diagram has $r=1-1/N^2$, because the only effect of
subleading color on its color sum is that a gluon has $N^2-1$ colors instead of $N^2$ [Eq.~\eqref{eq:onediagram}]. Every
deviation from this value comes from the interference of different diagrams, of which leading color keeps only a part. The
deviation depends on the weights of the diagrams, and our knowledge of them grows in three stages.

The KK relations follow from the color structure alone and leave the weights arbitrary. Up to five points they still
exclude any deviation. At six points the interference can have either sign, $-4\le\Gamma_1/L\le4$ in Eq.~\eqref{eq:partial},
and at its most destructive the diagrams cancel completely for SU(2) (Secs.~\ref{sec:kkspace} and \ref{sec:kkderivation}).
The BCJ relations add the propagators, which tie the weights to the momenta. For two incoming gluons this seems to exclude
destructive interference at six points, $\Gamma_1\ge0$, but not at seven (Sec.~\ref{sec:bcjspace}). The Parke-Taylor
formula, finally, fixes MHV amplitudes completely. In the color sum without complex conjugation the deviation then
vanishes. It is therefore due to the relative phases of the color-ordered amplitudes, and it is absent in planar events,
where these are relatively real (Sec.~\ref{sec:identities}). At six points the phases make the interference constructive,
$0\le\Gamma_1/L\le\frac32$ (Secs.~\ref{sec:floor} and \ref{sec:ceiling}), and Sec.~\ref{sec:beyond} asks whether this persists beyond six points.

The applications use these ranges, whose upper end is a safe maximum weight in event generation
(Sec.~\ref{sec:efficiency}). For helicities other than MHV and anti-MHV the bounds of this section are the only ones. The
MHV proofs use its matrix $K$ and, for the Mangano-Parke form of Sec.~\ref{sec:floor}, the representations of
Sec.~\ref{sec:kkderivation}. A reader interested mainly in them can go directly to Sec.~\ref{sec:identities} and return
to Sec.~\ref{sec:kkderivation} when it is needed.

\subsection{The Kleiss-Kuijf subspace}
\label{sec:kkspace}

On the KK subspace the eigenvalues of $C_N/N^n$ can be computed exactly (Table~\ref{tab:spectra}). The KK relations express all
orderings through the $(n-2)!$ amplitudes $A(1,\omega,n)$ of the Del Duca-Dixon-Maltoni (DDM)
basis~\cite{Kleiss:1988ne,DelDuca:1999rs}, $A=KA_{\rm DDM}$ with an integer matrix $K$. Its entry in the row of the ordering
$(1,\alpha,n,\beta)$ and the column of $\omega$ is $(-1)^{|\beta|}$ if $\omega$ is a shuffle of $\alpha$ and the reverse of $\beta$,
and zero otherwise. On the KK subspace $r$ is therefore the ratio of two quadratic forms in $A_{\rm DDM}$, the color matrix
$K^TC_NK$ of this basis and its leading-color part $N^nK^TK$, and the eigenvalues are the roots $\mu$ of
\begin{equation}
\det\big(K^TC_NK-\mu\,N^nK^TK\big)=0 .
\label{eq:pencil}
\end{equation}
The KK-compressed color matrix is also used to speed up color sums, for example in Ref.~\cite{Gu:2026zbf}, but not to bound~$r$.

\begin{table}[t]
\caption{Exact spectrum of $C_N/N^n$ on the Kleiss-Kuijf subspace. For each irreducible representation of $S_n$ the table lists
its dimension, which is the multiplicity of the eigenvalue, the vector from which Sec.~\ref{sec:kkderivation} derives it, with
its $L$ and $|\mathcal E|^2$, the ratio $\Gamma_1/L$ of Eq.~\eqref{eq:su2}, which holds for every $N$, and the eigenvalue
$\frac89(1+\frac19\Gamma_1/L)$ for SU(3).}
\label{tab:spectra}
\begin{ruledtabular}
\begin{tabular}{cccccccc}
$n$ & rep. & dim. & vector & $L$ & $|\mathcal E|^2$ & $\Gamma_1/L$ & SU(3)\\
\hline
4 & $(2^2)$ & 2 & $v$ & 12 & 36 & 0 & $8/9$\\
5 & $(3,1^2)$ & 6 & $v$ & 120 & 360 & 0 & $8/9$\\
6 & $(3,1^3)$ & 10 & & & 0 & $-4$ & $40/81$\\
 & $(4,2)$ & 9 & $v$ & 1680 & 7200 & $12/7$ & $200/189$\\
 & $(2^3)$ & 5 & $u$ & 216 & 1296 & $4$ & $104/81$\\
7 & $(4,2,1)$ & 35 & & & 0 & $-4$ & $40/81$\\
 & $(3,2,1^2)$ & 35 & & & 0 & $-4$ & $40/81$\\
 & $(2^2,1^3)$ & 14 & & & 0 & $-4$ & $40/81$\\
 & $(5,1^2)$ & 15 & $v$ & 30240 & 201600 & $44/9$ & $1000/729$\\
 & $(3^2,1)$ & 21 & $w$ & 2592 & 25920 & $28/3$ & $440/243$\\
\end{tabular}
\end{ruledtabular}
\end{table}

Permutation symmetry has long been used to diagonalize color factors~\cite{Zeppenfeld:1988bz}, and it underlies a recent fast
evaluation of exact color sums~\cite{Frederix:2026cay,Frederix:2026lml}. Here it determines the form of the spectrum. Relabeling
the gluons leaves both forms unchanged, and it splits the KK subspace into irreducible representations of
$S_n$~\cite{Edison:2012fn,Kol:2014yua}. Up to seven points no representation occurs twice. By Schur's lemma $r$ then takes a
single value on each of them. The multiplicity of this value is the dimension of the representation, and one vector is enough
to compute it. The image of a DDM basis vector under a Young symmetrizer~\cite{Fulton:2004uyc} is such a vector. Its components
are integers, so the eigenvalues are rational, and we computed them in exact arithmetic. As a check that does not rely on
representation theory we also computed, for $N=3$ and every eigenvalue $p/q$, the rank of the integer matrix
$q\,K^TC_NK-p\,N^nK^TK$. It falls short of $(n-2)!$ by the multiplicity of $p/q$, and the multiplicities add up to $(n-2)!$, so no
eigenvalue is missing. At four and five points the spectrum consists of the single value $8/9$. This is the Mangano-Parke
result $r\equiv1-1/N^2$~\cite{Mangano:1990by}, seen from the spectral side. At six points, however, three eigenvalues appear, and
the KK relations alone would allow $r$ anywhere between $40/81$ and $104/81$. At eight points two representations, $(4,2^2)$ and
$(3^2,1^2)$, occur twice, and the spectrum is no longer rational.

\subsection{Derivation of the spectrum}
\label{sec:kkderivation}

The numbers in Table~\ref{tab:spectra} can also be derived by hand. We first read the vectors of the KK subspace as color
factors. The color factor of a cubic diagram has a structure constant $i\sqrt2f^{abc}=\Tr([T^a,T^b]T^c)$ at each of its $n-2$
vertices, so it is a trace of nested commutators. Expanding the commutators gives a combination
$\sum_{\sigma\in\mathcal O_n}A_\sigma t_\sigma$ of traces, and we call $A$ the vector of the diagram. For the half-ladders
with gluons 1 and $n$ at their ends, written with $T_i\equiv T^{a_i}$, these vectors are the columns of $K$,
\begin{equation}
\Tr\big(T_1[T_{\omega_2},[\cdots,[T_{\omega_{n-1}},T_n]\cdots]]\big)=\sum_{\sigma\in\mathcal O_n}K_{\sigma\omega}\,t_\sigma ,
\label{eq:halfladder}
\end{equation}
because every gluon that a commutator places to the right of $T_n$ brings a minus sign, and these gluons appear there in
reversed order. The half-ladders thus form a basis of the KK subspace, and by the Jacobi identity the vectors of all other
cubic diagrams lie in it as well. We call the vectors of this subspace KK vectors. A single cubic diagram expands into
$2^{n-2}$ different traces with coefficients $\pm1$, and its color sum follows from
$\sum_{c,d=1}^{N^2-1}f^{acd}f^{bcd}=N\delta^{ab}$, applied to one outer vertex after another. Hence
\begin{equation}
L=2^{n-2},\qquad A^\dagger C_NA=(2N)^{n-2}(N^2-1).
\label{eq:onediagram}
\end{equation}
A single diagram has $r=1-1/N^2$ at every $n$, and all corrections to this value come from the interference of different
diagrams. At four and five points the KK subspace is a single representation, so $r=1-1/N^2$ holds there for every amplitude.

The color sum of two different cubic diagrams is, up to a sign, the color factor of the vacuum diagram that results from
joining their external lines. This diagram has $2(n-2)$ vertices, and all its lines are in the adjoint representation. As
usual, its color factor is evaluated by removing the smallest loop again and again~\cite{vanRitbergen:1998pn}. A loop of two
lines gives a factor $C_A=2N$, and a loop of three lines gives $\frac12C_A$ times a vertex. In a loop of four lines, the trace of four adjoint
generators, exchanging two neighboring generators costs a commutator, which leaves a loop of three lines. A loop of four lines is therefore the symmetrized trace $d_A^{abcd}$, plus tree diagrams with a factor $C_A$. A loop of five lines changes sign when
its direction is reversed, and the same exchanges restore the old direction, so it reduces to loops of four lines. Diagrams
in which every loop has at least six lines need 14 vertices (Table~2 of Ref.~\cite{vanRitbergen:1998pn}) and do not occur up
to seven points.

Up to five points the diagram has at most six vertices. Two lines of $d_A^{abcd}$ then end on the same vertex, and the tensor
drops out, because it is symmetric and the structure constants are antisymmetric. All color sums are multiples of
$C_A^{n-2}(N^2-1)$, and $r=1-1/N^2$ once more. At six points two tensors fit into the diagram for the first time, and the
quartic Casimir known from the four-loop QCD beta function~\cite{vanRitbergen:1997va,Czakon:2004bu} appears. In our
normalization it is $\sum_{a,b,c,d=1}^{N^2-1}d_A^{abcd}d_A^{abcd}=\frac23N^2(N^2-1)(N^2+36)$. It comes from two diagrams only,
shown in Fig.~\ref{fig:quartic}. At seven points there are two more vertices, and they give a factor $C_A$, even between two
tensors (App.~\ref{app:interference}). Both color structures have the form $(N^2-1)(\alpha N^{n-2}+\beta N^{n-4})$, and the
coefficients of $N^n$ and $N^{n-2}$ in the color sum are $H_0=L$ and $H_1=\Gamma_1-L$. For every KK vector at six and seven
points we thus have
\begin{equation}
A^\dagger C_NA=(N^2-1)\big(N^{n-2}L+N^{n-4}\Gamma_1\big),
\label{eq:quartic}
\end{equation}
and $r=(1-N^{-2})(1+N^{-2}\Gamma_1/L)$, where $\Gamma_1$ comes from the quartic Casimir alone. In the partial-sum
formula~\eqref{eq:partial} the top-genus form vanishes at seven points. Appendix~\ref{app:interference} proves that the top-genus form $H_{(n-1)/2}$ vanishes on the KK subspace for every odd $n\ge5$, so that the sum in Eq.~\eqref{eq:partial}
then stops at $k=(n-5)/2$. At five points App.~\ref{app:fivepoint} derives this also from the pairing identity of
Sec.~\ref{sec:pairing}. At seven points we have confirmed it in exact integer arithmetic as a check: with $K$ of size
$720\times120$, the $120\times120$ matrix $K^TM_{H_3}K$, with $M_{H_3}$ the 0/1
matrix of $H_3$, vanishes identically.

In Eq.~\eqref{eq:quartic} $L$ and $\Gamma_1$ do not depend on $N$, so $\Gamma_1/L$ can be computed for SU(2). There $T^a=\sigma^a/\sqrt2$ with the
Pauli matrices $\sigma^a$, the structure constants are $f^{abc}=\epsilon^{abc}$, and commutators become cross products.
Contracting the color index of every gluon $i$ with a three-vector $x_i$ turns the color factor of a KK vector into
$(i\sqrt2)^{n-2}$ times a function $\mathcal E(x_1,\dots,x_n)$ that is linear in every $x_i$ and invariant under rotations.
For the half-ladder it is $x_1\cdot(x_{\omega_2}\times(\cdots(x_{\omega_{n-1}}\times x_n)))$. Let $|\mathcal E|^2$ be the sum
of the squared moduli of the $3^n$ coefficients of $\mathcal E$. The SU(2) color sum is $2^{n-2}|\mathcal E|^2$, so
$r=|\mathcal E|^2/(4L)$ at $N=2$, and the comparison with $r=\frac34(1+\frac14\Gamma_1/L)$ gives
\begin{equation}
\frac{\Gamma_1}{L}=4\Big(\frac{|\mathcal E|^2}{3L}-1\Big)\ge-4 .
\label{eq:su2}
\end{equation}
The color sum of SU(2) cannot be negative, and every vector of the KK subspace at six and seven points therefore has
$r\ge(1-N^{-2})(1-4N^{-2})$. This is the lowest eigenvalue, $40/81$ for SU(3), and its eigenvectors are the KK vectors with
$\mathcal E=0$.

The dimension of this eigenspace follows from counting the functions $\mathcal E$. There are as many independent functions
that are linear in each of $n$ vectors and invariant under rotations as there are ways to couple $n$ unit spins to spin zero,
namely 15 for six vectors and 36 for seven, as we find by adding one spin after another. Relabeling the gluons permutes
their arguments, so they form a representation of $S_n$. The Young diagram of a function can be read off when it is a product of cross and triple products. Each cross product of two of the vectors or triple
product of three is a column of two or three boxes, and each vector outside these products is a column of one box~\cite{Fulton:2004uyc}. In this way the functions of the vectors below belong to
$(4,2)$ and $(2^3)$, of dimensions 9 and 5, and to $(5,1^2)$ and $(3^2,1)$, of dimensions 15 and 21, as the hook-length
formula gives. At six points the sum of the 15 products of three scalar products belongs to $(6)$, of dimension 1. Since
$1+9+5=15$ and $15+21=36$, there are no other functions. No KK vector gives $(6)$, whose functions are symmetric in all
gluons, because a cubic diagram changes sign when the two gluons at one of its outer vertices are exchanged. The functions
$\mathcal E$ of the KK vectors thus span $9+5=14$ dimensions at six points and $15+21=36$ at seven, and $\mathcal E=0$ on a
subspace of dimension $24-14=10$ and $120-36=84$, respectively. It carries the other representations of
Table~\ref{tab:spectra}~\cite{Kol:2014yua}, with $35+35+14=84$ at seven points. The KK vectors orthogonal to this subspace
carry the same representations as the functions $\mathcal E$, each once. By Schur's lemma $\Gamma_1/L$ takes one value on
each of them, and it remains to find one vector for each.

For $(4,2)$ and $(5,1^2)$ we take the sum $v$ of all half-ladders with gluons 1 and $n$ at their ends. It is symmetric in the
other $n-2$ gluons, and it is the only such KK vector, up to normalization, because the permutations of these gluons just
permute the half-ladders, which form a basis. The projection of $v$ onto the subspace $\mathcal E=0$ is symmetric in the same
gluons and thus a multiple of $v$, and it vanishes since $\mathcal E(v)\ne0$. Hence $v$ is orthogonal to this subspace. For
an ordering $(1,\alpha,n,\beta)$ with $|\beta|=k$ the entries of $K$ add up to $A_\sigma=(-1)^k\binom{n-2}{k}$, and there are
$(n-2)!$ such orderings, so
\begin{equation}
L(v)=(n-2)!\sum_{k=0}^{n-2}\binom{n-2}{k}^2=(n-2)!\binom{2n-4}{n-2} .
\label{eq:Lv}
\end{equation}
To find $|\mathcal E|^2$ we set $x_1=y$, $x_n=z$ and all other vectors equal to $x$. Since
$x\times(x\times(x\times z))=-x^2\,(x\times z)$,
\begin{equation}
\mathcal E(v)=\begin{cases}4!\,x^2\,(x\times y)\cdot(x\times z),&{\rm for}~n=6,\\[2pt] 5!\,x^4\,y\cdot(x\times z),&{\rm for}~n=7,\end{cases}
\label{eq:Ev}
\end{equation}
so $v$ belongs to $(4,2)$ and $(5,1^2)$, respectively. Equation~\eqref{eq:Ev} has the form
$\mathcal E(v)=(n-2)!\sum_{a,b=1}^{3}y_az_bQ_{ab}(x)$. To turn it into $|\mathcal E(v)|^2$ we use a property of symmetric functions.
Let $F(x_1,\dots,x_m)$ be linear in each of the $m$ vectors and unchanged when they are permuted, and let $Q(x)=F(x,\dots,x)$.
Then the squares of the $3^m$ coefficients of $F$ add up to $Q(\partial)Q(x)/m!$, where $Q(\partial)$ is $Q$ with every component
$x_a$ replaced by $\partial/\partial x_a$. The $m$ derivatives can act on the $m$ factors of $x$ in $m!$ ways, and because $F$ is
symmetric, each way gives the sum of the squared coefficients. For every $a$ and $b$, the coefficient of $y_az_b$ in $\mathcal E(v)$
is such a function of the vectors of the $n-2$ gluons $2,\dots,n-1$, and it equals $(n-2)!\,Q_{ab}(x)$ when they are all $x$.
Hence $|\mathcal E(v)|^2=(n-2)!\sum_{a,b=1}^{3}Q_{ab}(\partial)Q_{ab}(x)$. At six points $Q_{ab}=x^2(x^2\delta_{ab}-x_ax_b)$, and
from $\partial^2x^4=20x^2$ and $\partial^2(x^2x_ax_b)=14x_ax_b+2x^2\delta_{ab}$ we find
$\partial^2Q_{ab}=18x^2\delta_{ab}-14x_ax_b$. At seven points $Q_{ab}=x^4\sum_{c=1}^{3}\epsilon_{acb}x_c$, and from
$\partial^2(x^4x_c)=28x^2x_c$ and $\partial^2(x^2x_c)=10x_c$ we find $\partial^2\partial^2(x^4x_c)=280x_c$. The sums
$\sum_{a,b=1}^{3}Q_{ab}(\partial)Q_{ab}(x)$ at six and seven points are therefore
\begin{equation}
\begin{gathered}
\sum_{a,b=1}^{3}(\partial^2\delta_{ab}-\partial_a\partial_b)(18x^2\delta_{ab}-14x_ax_b)=300,\\
2\sum_{c=1}^{3}\partial_c(280x_c)=1680,
\end{gathered}
\label{eq:normv}
\end{equation}
so that $|\mathcal E(v)|^2=4!\cdot300=7200$ and $5!\cdot1680=201600$, for six and seven points, respectively. With $L(v)=1680$ and $30240$ the ratio $\Gamma_1/L$ is
$12/7$ and $44/9$. At four and five points the same steps give $L(v)=12$ and $120$ and $|\mathcal E(v)|^2=36$ and $360$, so
that $\Gamma_1=0$ there, as it must be.

For $(2^3)$ we take the sum of nine diagrams,
\begin{equation}
u=\sum_{i=1}^{3}\sum_{j=4}^{6}\Tr\big([[T_{i'},T_{i''}],[T_i,T_j]]\,[T_{j'},T_{j''}]\big),
\label{eq:udef}
\end{equation}
where $(i,i',i'')$ is a cyclic permutation of $(1,2,3)$ and $(j,j',j'')$ one of $(4,5,6)$. It is antisymmetric in the gluons
$1,2,3$ and in $4,5,6$, and again it is the only such KK vector, up to normalization. To see this, let us antisymmetrize any cubic
diagram in both triples. If the diagram consists of three pairs of gluons joined at a central vertex, it either becomes a
multiple of $u$ or, if all pairs are mixed, it vanishes, because the structure constant at the center is antisymmetric. All
other diagrams are traces of two nested commutators of three gluons each. By the Jacobi identity the nested commutator of the
three gluons of one triple vanishes, and those of two gluons of one triple and one of the other are multiples of
$[[T_1,T_2],T_4]$ and $[[T_5,T_6],T_3]$, antisymmetrized. The trace of their product equals that of
$[T_1,T_2]\,[[T_5,T_6],[T_4,T_3]]$, because $[T_4,[T_5,T_6]]$ drops out, and this is a multiple of $u$. Like $v$, therefore,
$u$ is orthogonal to the subspace $\mathcal E=0$. A diagram in $u$ contributes $\pm1$ to the orderings in which its three
pairs are neighbors, and every ordering has two sets of three pairs of neighbors. Two of the nine diagrams therefore
contribute, with equal signs, to each of the 36 orderings in which both triples are consecutive, none to the 12 orderings in
which the triples alternate, and one to each of the other 72, so $L(u)=36\cdot4+72=216$. If $x_1,x_2,x_3$ and also
$x_4,x_5,x_6$ are the unit vectors $e_1,e_2,e_3$, then $\mathcal E(u)=\sum_{i,j=1}^{3}[e_i\times(e_i\times e_j)]\cdot
e_j=\sum_{i,j=1}^{3}(\delta_{ij}-1)=-6$. By antisymmetry
\begin{equation}
\begin{gathered}
\mathcal E(u)=-6\,[x_1\cdot(x_2\times x_3)]\,[x_4\cdot(x_5\times x_6)],\\
|\mathcal E(u)|^2=36\cdot6\cdot6=1296,
\end{gathered}
\label{eq:Eu}
\end{equation}
so $u$ belongs to $(2^3)$, and $\Gamma_1/L=4$.

For $(3^2,1)$ we look for a vector that is symmetric in the gluons $1,2,3$ and in $4,5,6$. The KK vectors with this property
are the traces $\Tr(P\,T_7)$, where $P$ is a combination of nested commutators of three letters $X$ and three letters $Y$,
and the gluons $1,2,3$ are assigned to the $X$ and $4,5,6$ to the $Y$ in all $3!\,3!$ ways. We take
\begin{equation}
w=\Tr\big([[X,U],[Y,U]]\,T_7\big),\qquad U=[X,Y].
\label{eq:wdef}
\end{equation}
Since $[U,U]=0$, the Jacobi identity gives $[X,[Y,U]]=[Y,[X,U]]\equiv W$, and it reduces every $P$ to a combination of
$[[X,U],[Y,U]]$, $[X,[Y,W]]$ and $[Y,[X,W]]$. For example, $[X,[X,[Y,[Y,U]]]]=[[X,U],[Y,U]]+2[X,[Y,W]]-[Y,[X,W]]$. For SU(2),
with $x$ and $y$ the vectors of $X$ and $Y$, $z$ that of gluon 7, and $\ell=x\times y$, the commutators $U$ and $W$ become
$\ell$ and $-(x\cdot y)\,\ell$, up to factors of $i\sqrt2$. The difference of the last two $P$ is $[U,W]$. It is even under
the exchange of $X$ and $Y$ and has $\mathcal E=0$. Their sum and the first $P$ are odd, with $\mathcal E$ proportional to
$(x\cdot y)^2\,z\cdot\ell$ and to $\ell^2\,z\cdot\ell$, the latter because $(x\times\ell)\times(y\times\ell)=\ell^2\ell$. No
odd combination of these has $\mathcal E=0$, so the projection of $w$ onto the subspace $\mathcal E=0$, which is odd,
vanishes, and $w$ is orthogonal to this subspace. From $[X,U]=XXY-2XYX+YXX$ and $[Y,U]=-XYY+2YXY-YYX$ the squared
coefficients of the 18 words in $[[X,U],[Y,U]]$ add up to $2\cdot6\cdot6=72$. Each word stands for $3!\,3!$ orderings, so
$L(w)=36\cdot72=2592$. The rule used for $v$ and Cayley's identity,
$f(\partial_x\times\partial_y)f(x\times y)=(k+1)!\,f(\partial_\ell)f(\ell)$ for functions $f$ of degree $k$, give
\begin{equation}
\begin{gathered}
\mathcal E(w)=36\,\ell^2\,z\cdot\ell,\\
|\mathcal E(w)|^2=36\cdot4!\sum_{a=1}^{3}\partial_a\partial^2(\ell^2\ell_a)=25920,
\end{gathered}
\label{eq:Ew}
\end{equation}
where $\partial$ is the gradient with respect to $\ell$ and the sum is 30. Thus $w$ belongs to $(3^2,1)$, and
$\Gamma_1/L=28/3$, which completes Table~\ref{tab:spectra}.

\subsection{The BCJ subspace}
\label{sec:bcjspace}

\begin{figure*}[t]
\centering
\includegraphics[width=\textwidth]{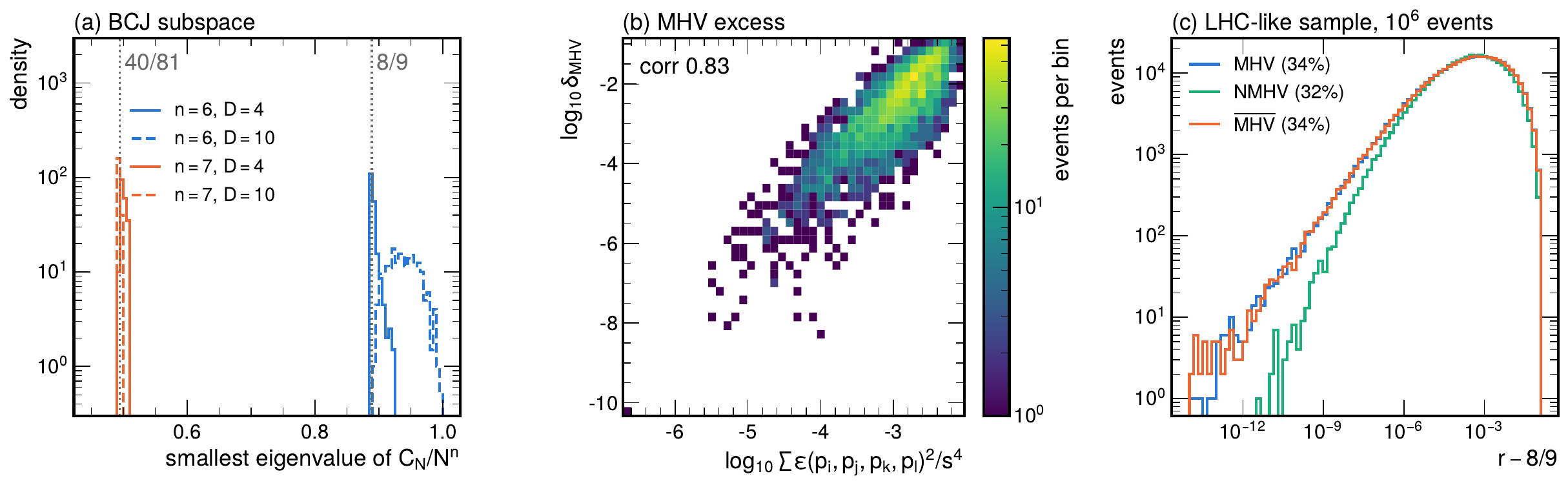}
\caption{(a) Smallest eigenvalue of $C_N/N^n$ on the BCJ subspace at random $2\to n-2$ kinematics (400 points
each at $n=6$, 40 at $n=7$). It never falls below $8/9$ at $n=6$ in $D=4$ and $D=10$, and it is near $40/81$ at $n=7$.
(b) Two-dimensional histogram of the MHV correction $\delta_{\rm MHV}$, $r_{\rm MHV}=\frac89(1+\delta_{\rm MHV})$,
against the parity-odd invariants for 3000 six-gluon events. (c) $r-8/9$ on the $10^6$ events of the LHC-like sample of
App.~\ref{app:generator}, by helicity class ($\overline{\rm MHV}$ denotes anti-MHV). No event falls below the floor, including the NMHV events, which the MHV floor
of Eq.~\eqref{eq:floor} does not cover.}
\label{fig:theory}
\end{figure*}

Physical amplitudes satisfy more than the KK relations, and at six points the additional BCJ constraints make a large
difference. The BCJ subspace depends on the kinematics, so we sampled it for $2\to4$ scattering with two incoming gluons. At
400 random points in $D=4$, and at another 400 in $D=10$, the smallest eigenvalue never fell below $8/9$
[Fig.~\ref{fig:theory}(a)]. We then tried hard to break this bound. We minimized the smallest eigenvalue over $2\to4$
kinematics from 40 starting points in four dimensions and from 20 in ten. In four dimensions every run converged to $8/9$ to
within $2\times10^{-14}$, and in ten every run ended within $3\times10^{-9}$ of it. No run went below it. Wherever a run
converged, it did so near a planar event or in a collinear limit. Physical events tell the same story. Among the $10^6$
events of the LHC-like sample described in App.~\ref{app:generator}, a third of which are NMHV (the amplitudes are tested in
App.~\ref{app:properties}), none has $r$ below $8/9$
[Fig.~\ref{fig:theory}(c)]. The incoming gluons matter, however. For $3\to3$ kinematics, which obey the same BCJ relations,
the smallest eigenvalue falls below $8/9$ at most points we sampled, to about $0.7$. About a quarter of the NMHV amplitudes
we sampled lie below the floor, down to $r\approx0.81$. These observations lead us to conjecture a BCJ floor: at six points
and for $2\to4$ kinematics in any dimension, every vector in the BCJ subspace satisfies $r\ge8/9$, and in particular so does
every six-gluon helicity amplitude. Since $r=(1-N^{-2})(1+N^{-2}\Gamma_1/L)$ for every such vector [Eq.~\eqref{eq:partial}],
the conjecture for SU(3) is the conjecture $r\ge1-N^{-2}$ for every $N$. By Eq.~\eqref{eq:su2} it states that
$|\mathcal E|^2\ge3L$, that is, the SU(2) color sum, which can vanish on the KK subspace, never falls below its value without
subleading color. Appendix~\ref{app:real} explains why the conjecture needs two incoming gluons. For generic $2\to4$ kinematics in five
or more dimensions the scattering equations~\cite{Cachazo:2013hca} have no real solution, and we found none at the
four-dimensional points we sampled, whereas for $3\to3$ kinematics they often have one. A real solution gives a real vector
of the BCJ subspace on which $\Gamma_1$ vanishes. Unless this vector lies in the kernel of $\Gamma_1$, which it never did at
the points we sampled, $\Gamma_1$ then takes negative values on the subspace. In four dimensions the conjecture concerns NMHV
amplitudes alone. Appendix~\ref{app:sectors} proves that $\Gamma_1$ does not couple different helicity sectors there, so the
six-point MHV floor of Sec.~\ref{sec:floor} covers the MHV and anti-MHV directions of the BCJ subspace. What remains is one
inequality between the two conjugate pairs of NMHV solutions of the scattering equations.

The mechanism does not survive at seven points. There the BCJ subspace reaches down to about $40/81$ at every point we
examined, close to vectors whose SU(2) color factor vanishes, so gauge invariance alone no longer protects the floor. At a given
kinematic point physical amplitudes are again more constrained than the
subspace they live in. In four dimensions the amplitudes of the MHV, NMHV, N$^2$MHV and anti-MHV classes span only 1, 11,
11 and 1 dimensions, respectively. The MHV and anti-MHV amplitudes stay above $8/9$, but at the 24 points we sampled the
NMHV and N$^2$MHV amplitudes dip to $r\approx0.844$, and a minimization over the kinematics goes much lower. Beyond six points, then, the floor discussed in the rest of the paper
can hold only for MHV amplitudes.

\section{Exact identities for MHV amplitudes}
\label{sec:identities}

We now turn to MHV amplitudes. By Eq.~\eqref{eq:rMHV} the problem concerns the color algebra of Parke-Taylor factors,
and the tools we need are familiar ones. They are color operators acting on individual legs, as in the Catani-Seymour
formalism~\cite{Catani:1996vz}, the eikonal (soft-gluon) factorization of MHV amplitudes, and a Cauchy argument of the kind
used to establish on-shell recursion. Throughout this section the celestial coordinates are pairwise distinct and we define
$\mathcal N_n\equiv N^n-N^{n-2}=N^n(1-N^{-2})$. For given celestial coordinates $x_1,\dots,x_m$ we write
$e_j(u)\equiv(u-x_j)^{-1}$.

\subsection{Color operators and the eikonal insertion}
\label{sec:colourops}

The central object is the color-dressed Parke-Taylor factor,
\begin{equation}
\begin{aligned}
\mathcal P_n(z)&=\sum_{\sigma\in\mathcal O_n}\PT_\sigma(z)\,t_\sigma,\\
\Pi_n(w,z)&=\sum_{\sigma\in\mathcal O_n}\PT_\sigma(w)\,\PT_\sigma(z).
\end{aligned}
\label{eq:dressed}
\end{equation}
Up to the common factor $(-1)^ni\,g_s^{n-2}\,\ang{ab}^4\prod_{i=1}^nt_i^{-2}$, $\mathcal P_n$ is the full color-dressed MHV amplitude
$\mathcal M$, and $\Pi_n(z,z)$ is its planar color sum without complex conjugation. The contraction rule
$\ang{t_\sigma,t_\rho}=N^{c(\hat\sigma\hat\rho)}$ and Eq.~\eqref{eq:PT} relate the color matrix to the unconjugated color
sum of dressed factors. For all $w$ and $z$,
\begin{equation}
\sum_{\sigma,\tau\in\mathcal O_n}\PT_\sigma(w)\,C_N[\sigma,\tau]\,\PT_\tau(z)=(-1)^n\ang{\mathcal P_n(w),\mathcal P_n(z)} .
\label{eq:bilinear}
\end{equation}
Appendix~\ref{app:colormatrix} proves this in three steps: the color matrix is a contraction of two traces,
$C_N[\sigma,\tau]=\ang{t_{\sigma^R},t_\tau}$, the color sum is bilinear, and reversing all orderings gives the factor $(-1)^n$.

The color operator $\mathbf T^c_k$ acts on the adjoint index of gluon $k$ with the adjoint generator
$(\mathbf T^c)_{be}=-i\sqrt2f^{cbe}$. The color correlator of gluons $k$ and $l$ is
$\mathbf T_k\cdot\mathbf T_l\equiv\sum_{c=1}^{N^2-1}\mathbf T^c_k\mathbf T^c_l$. We use four standard properties of these
operators. With $P_0$ the projector onto the U(1) component and $C_A=2N$ the adjoint Casimir in our normalization,
\begin{equation}
\begin{gathered}
\ang{\mathbf T^c_kX,Y}=-\ang{X,\mathbf T^c_kY},\qquad \sum_{k=1}^{n}\mathbf T^c_k\,t_\sigma=0,\\
\sum_{c=1}^{N^2-1}\mathbf T^c\mathbf T^c=C_A(\mathbf 1-P_0),\\
\sum_{c=1}^{N^2-1}\mathbf T^c\mathbf T^d\mathbf T^c=\tfrac12C_A\,\mathbf T^d .
\end{gathered}
\label{eq:colourops}
\end{equation}
The first relation is the antisymmetry of $(\mathbf T^c)_{be}$ in $b$ and $e$, the second is color conservation, the third
is the quadratic Casimir, and the last contracts two generators around a third. They are
standard~\cite{Catani:1996vz,vanRitbergen:1998pn}, and App.~\ref{app:standard} recalls how they follow from the commutators
and the Fierz identity of Sec.~\ref{sec:colour}.

Parke-Taylor factors obey an exact eikonal identity. Removing gluon $p$ from an ordering in which it sits between $a$ and
$b$ leaves the Parke-Taylor factor of the other $n-1$ gluons times the eikonal factor,
\begin{equation}
\PT_\sigma(x)=\PT_{\sigma\setminus p}(\hat x)\,\big[e_b(x_p)-e_a(x_p)\big],
\label{eq:insertPT}
\end{equation}
where $\hat x$ is $x$ with $x_p$ removed and $\sigma\setminus p$ is the ordering $\sigma$ with $p$ removed. This is the
partial-fraction decomposition $(x_a-x_b)/[(x_a-x_p)(x_p-x_b)]=1/(x_p-x_b)-1/(x_p-x_a)$. It is the celestial form of the
soft factor $\ang{ab}/(\ang{ap}\ang{pb})$, but here it holds for any $x_p$, not only in the soft limit. Summing over
orderings with their color factors turns it into a statement about the color-dressed factor,
\begin{equation}
\mathcal P_m(x)=\sum_{j=1,\,j\ne p}^{m}\frac{\mathbf T^{a_p}_j}{x_j-x_p}\,\mathcal P_{m-1}(\hat x),
\label{eq:insert}
\end{equation}
in which the adjoint index $a_p$ of the new gluon acts through the color operator of gluon $j$. This is exactly the form of
the color-dressed eikonal current $\sum_{j=1,\,j\ne p}^{m}\mathbf T_j\,\ang{\xi j}/(\ang{\xi p}\ang{pj})$, with the reference
spinor $\xi$ at $z=\infty$ and up to the factor $t_p^{-2}$. For MHV amplitudes it holds exactly.

Equation~\eqref{eq:insert} holds for every $m\ge3$, and Appendix~\ref{app:insertion} proves it in four steps.
Equation~\eqref{eq:insertPT} sorts the terms of $\mathcal P_m$ by the position of gluon $p$. Each eikonal factor $e_j(x_p)$ then
multiplies two traces that differ only in whether $T^{a_p}$ stands immediately before or immediately after $T^{a_j}$, and their
difference is $-\mathbf T^{a_p}_j$ acting on $t_{\sigma\setminus p}$. Since $\mathbf T^0=0$, Eq.~\eqref{eq:insert} also shows that
$P_0^{(p)}\mathcal P_m=0$ for every $p$, which is U(1) decoupling.

Equation~\eqref{eq:insert} also has a second interpretation. It is the single-trace Ward identity of a Kac-Moody current
algebra on the celestial sphere. Nair observed that MHV amplitudes are correlators of such currents~\cite{Nair:1988bq}, and this
observation has been developed further in celestial holography~\cite{Banerjee:2020vnt,Melton:2024akx,Seet:2025mes,Zhu:2026ofh}. In this language the
holomorphic color sum below is a statement about the color-contracted square of a current correlator, in which two
correlators are contracted index by index. It should not be confused with the color sums of the celestial Sugawara
construction~\cite{Fan:2020xjj}, which contract a pair of currents inside a single correlator.

\subsection{The holomorphic color sum}
\label{sec:holo}

Our first result is that, without complex conjugation, the color sum of an MHV amplitude is exactly $1-1/N^2$ times its
leading-color value, for every multiplicity, every $N$ and all kinematics. For all $n\ge3$, all $N$ and all distinct
celestial coordinates,
\begin{equation}
\sum_{\sigma,\tau\in\mathcal O_n}\PT_\sigma\,C_N[\sigma,\tau]\,\PT_\tau=\mathcal N_n\sum_{\sigma\in\mathcal O_n}\PT_\sigma^2,
\label{eq:holo}
\end{equation}
equivalently $\ang{\mathcal P_n,\mathcal P_n}=(-1)^n\mathcal N_n\,\Pi_n(z,z)$. For MHV amplitudes this reads
$A^TC_NA=N^n(1-N^{-2})\,A^TA$, with $A^T$ the transpose. All of the subleading-color structure of $r_{\rm MHV}$ therefore
comes from complex conjugation.

The two forms of Eq.~\eqref{eq:holo} are equivalent by Eq.~\eqref{eq:bilinear}. We prove the identity by induction on $n$.
For $n=3$ there are two orderings, with $\PT_{(132)}=-\PT_{(123)}$, and Eq.~\eqref{eq:CN} gives
$C_N=\big(\begin{smallmatrix}N^3&N\\N&N^3\end{smallmatrix}\big)$. Both sides then equal $2(N^3-N)\PT_{(123)}^2$.

For $n\ge4$ let $\Phi=\ang{\mathcal P_n,\mathcal P_n}-(-1)^n\mathcal N_n\Pi_n(z,z)$. We fix the directions of gluons
$1,\dots,n-1$ and regard $\Phi$ as a function of the celestial coordinate $z_n$ of the last gluon. We show that this function
has no poles. Let $\mathcal P'=\mathcal P_{n-1}(z_1,\dots,z_{n-1})$ and $e_j=e_j(z_n)$. Equation~\eqref{eq:insert} with $p=n$
reads $\mathcal P_n=-\sum_{j=1}^{n-1}e_j\mathbf T^{a_n}_j\mathcal P'$. With the color index of gluon $n$ summed, this gives
\begin{equation}
\ang{\mathcal P_n,\mathcal P_n}=\sum_{j,l=1}^{n-1}e_je_l\,\ang{\mathbf T_j\mathcal P',\mathbf T_l\mathcal P'}.
\label{eq:PPexp}
\end{equation}
On the planar side, Eq.~\eqref{eq:insertPT} gives $\PT_\sigma=\PT_{\sigma\setminus n}\sum_{j=1}^{n-1}c_j[\sigma]e_j$. Here
$c_j[\sigma]=+1$ ($-1$) if $n$ immediately precedes (follows) $j$ in $\sigma$, and $c_j[\sigma]=0$ otherwise. Hence
$\Pi_n(z,z)=\sum_{j,l=1}^{n-1}e_je_l\Pi_{jl}$ with $\Pi_{jl}=\sum_{\sigma\in\mathcal O_n}c_j[\sigma]c_l[\sigma]\,\PT_{\sigma\setminus n}^2$.
Subtracting,
\begin{equation}
\Phi=\sum_{j,l=1}^{n-1}e_j(z_n)e_l(z_n)\Big[\ang{\mathbf T_j\mathcal P',\mathbf T_l\mathcal P'}
-(-1)^n\mathcal N_n\,\Pi_{jl}\Big],
\label{eq:Phiexp}
\end{equation}
and we call the bracket $B_{jl}$. It does not depend on $z_n$ and is symmetric in $j$ and $l$. Using
$e_je_l=(e_j-e_l)/(z_j-z_l)$ for $j\ne l$ separates the double and the simple poles,
\begin{equation}
\begin{gathered}
\Phi=\sum_{j=1}^{n-1}B_{jj}\,e_j^2+\sum_{j=1}^{n-1}R_j\,e_j,\\
R_j=2\sum_{l=1,\,l\ne j}^{n-1}\frac{B_{jl}}{z_j-z_l}.
\end{gathered}
\label{eq:Philaurent}
\end{equation}
Hence $\Phi$ is a rational function of $z_n$ that vanishes as $z_n\to\infty$. Its only poles are at $z_n=z_j$, where gluon
$n$ becomes collinear with gluon $j$, and they are at most double poles.

\emph{Double poles: the Casimir.} The coefficient of $e_j^2$ is
$B_{jj}=\ang{\mathbf T_j\mathcal P',\mathbf T_j\mathcal P'}-(-1)^n\mathcal N_n\Pi_{jj}$. We use the first and third relations in
Eq.~\eqref{eq:colourops} and the U(1) decoupling of $\mathcal P'$, which holds since $n-1\ge3$:
\begin{equation}
\begin{aligned}
\ang{\mathbf T_j\mathcal P',\mathbf T_j\mathcal P'}&=-\ang{\mathcal P',\textstyle\sum_{c=1}^{N^2-1}\mathbf T^c_j\mathbf T^c_j\,\mathcal P'}\\
&=-C_A\ang{\mathcal P',(\mathbf 1-P_0^{(j)})\mathcal P'}\\
&=-2N\ang{\mathcal P',\mathcal P'}.
\end{aligned}
\label{eq:casimirP}
\end{equation}
Each ordering of $n-1$ gluons has exactly two insertions of $n$ next to $j$, one on each side, with $c_j=\pm1$. Hence
$\Pi_{jj}=2\Pi_{n-1}$. With $\mathcal N_n=N\mathcal N_{n-1}$ and $(-1)^n=-(-1)^{n-1}$ the coefficient becomes
\begin{equation}
B_{jj}=-2N\big[\ang{\mathcal P',\mathcal P'}-(-1)^{n-1}\mathcal N_{n-1}\Pi_{n-1}\big],
\label{eq:Bjj}
\end{equation}
which is $-2N$ times the same function at $n-1$ points. It vanishes by the induction hypothesis.

\emph{Simple poles: Bose symmetry.} $\Phi$ is invariant under any relabeling of the gluons, which permutes the orderings
and the color indices together. Let us consider $\Phi$ near $z_n=z_j$, with the other celestial coordinates distinct. Since
$B_{jj}=0$, there is at most a simple pole, so the function $\tilde{\Phi}\equiv(z_n-z_j)\Phi$ is regular there. It is also odd under
the exchange of $z_n$ and $z_j$, because $\Phi$ is even and $z_n-z_j$ is odd. It therefore vanishes at $z_n=z_j$. Its value
there is the residue $R_j$, so $R_j=0$, and $\Phi$ has no pole at $z_n=z_j$ either.

Hence $\Phi$ has no poles at all and vanishes as $z_n\to\infty$. By Liouville's theorem, $\Phi\equiv0$. The identity therefore
holds for every positive integer $N$, and since both sides are polynomials in $N$, it holds for all $N$.

In the language of Sec.~\ref{sec:expansion}, Eq.~\eqref{eq:holo} constrains every genus at once. Let $H_g^{\rm hol}$ be the
genus forms of Eq.~\eqref{eq:Hg} with $\PT_\sigma\PT_\tau$ in place of $\overline{A_\sigma}A_\tau$. The superscript stands for
holomorphic: like the color sum in Eq.~\eqref{eq:holo}, these forms contain no complex conjugation. The right-hand side of
Eq.~\eqref{eq:holo} contains only the powers $N^n$ and $N^{n-2}$, so comparing powers of $N$ gives
$H_0^{\rm hol}=-H_1^{\rm hol}=\Pi_n$ and $H_{g\ge2}^{\rm hol}=0$. Every unconjugated partial sum $\Gamma_k^{\rm hol}=\sum_{g=0}^{k}H_g^{\rm hol}$ with $k\ge1$
therefore vanishes, and the physical partial sums of Eq.~\eqref{eq:partial} differ from these only by complex conjugation.

When the Parke-Taylor vector is real, complex conjugation has no effect, and Eq.~\eqref{eq:holo} fixes $r$ completely.
This is the case for planar events, the kinematics of planar radiation zeros~\cite{Harland-Lang:2015faa,MedranoJimenez:2016mjd,MedranoJimenez:2017scx}. If the
directions of all $n$ gluons lie on one circle of the celestial sphere, then
$r_{\rm MHV}=1-N^{-2}$. For real momenta this condition means that all $n$ momenta span only a three-dimensional subspace.
It includes all $(2+1)$-dimensional kinematics and, since the spinors are then real, all kinematics in split signature. To see it, let us choose three points $k_1,k_2,k_3$ on the circle, with $k_3$ different from every celestial coordinate, and let
$\mu(z)=(z-k_1)(k_2-k_3)/[(z-k_3)(k_2-k_1)]$. This M\"obius map sends $k_1,k_2,k_3$ to $0,1,\infty$. It therefore maps the
circle to the real axis and every celestial coordinate to a finite real number. It is a Lorentz transformation, so
$r_{\rm MHV}(z)=r_{\rm MHV}(\mu(z))$, and $\PT(\mu(z))$ is real. For a real vector Eq.~\eqref{eq:holo} reads
$\PT^\dagger C_N\PT=\mathcal N_n\PT^\dagger\PT$, and inserting this in Eq.~\eqref{eq:rMHV} gives
$r_{\rm MHV}=\mathcal N_n/N^n=1-N^{-2}$.

For generic kinematics Eq.~\eqref{eq:holo} still does much of the work. Let us write $\PT=u+iv$ with real $u$ and $v$, and let
$D_N=C_N/N^n-(1-N^{-2})\mathbf 1$. The real and imaginary parts of Eq.~\eqref{eq:holo} give $u^TD_Nu=v^TD_Nv$ and
$u^TD_Nv=0$. The deviation from the floor, $r_{\rm MHV}-(1-N^{-2})=2u^TD_Nu/(|u|^2+|v|^2)$, is therefore governed by a
single real quadratic form.

The holomorphic color sum does not extend to other helicities, and the scattering equations~\cite{Cachazo:2013hca} show why. Since
Eq.~\eqref{eq:holo} holds for arbitrary complex $z_i$, it holds on every solution of these equations. A non-MHV tree
amplitude, however, is a weighted sum of Parke-Taylor vectors evaluated on different solutions, and the interference
between solutions spoils the identity. For six-gluon NMHV amplitudes we find that $A^TC_NA/(\mathcal N_6A^TA)$ deviates from one
by as much as $33\%$. MHV amplitudes are supported on a single solution~\cite{Roiban:2004yf,Geyer:2014fka}, on which the Parke-Taylor factor
carries the whole color structure. Part of the identity nevertheless survives at six points. Without conjugation, the
genus-one form still vanishes between Parke-Taylor vectors whose celestial coordinates are related by a rational map of
degree two, and in four dimensions every NMHV solution is related in this way to the MHV and anti-MHV solutions.
Appendix~\ref{app:sectors} proves this degree-two pairing identity and shows that it decouples the helicity sectors in the
color sum.

\subsection{Pairing two configurations}
\label{sec:pairing}

The holomorphic color sum pairs an amplitude with itself. A stronger statement pairs the amplitudes of two configurations
that differ in the direction of a single gluon. It is this statement that controls the physical, conjugated color sum.
Complex conjugation acts on the celestial coordinates as $z\mapsto\bar z$. If all but one of them are real, $z$ and
$\bar z$ therefore differ in a single entry. The proof needs the unconjugated color-correlated square
$\ang{\mathcal P,\mathbf T_k\cdot\mathbf T_l\,\mathcal P}$, the MHV analog of the color-correlated Born amplitudes of
dipole subtraction~\cite{Catani:1996vz}. For $m\ge3$, $x\in\mathbb C^m$ with distinct entries, and $k\ne l$,
\begin{equation}
\ang{\mathcal P_m,\mathbf T_k\cdot\mathbf T_l\,\mathcal P_m}=-(-1)^mN\mathcal N_m\,\mathcal A_{kl},
\label{eq:correlated}
\end{equation}
where $\mathcal A_{kl}=\sum_{\sigma\in\mathcal O_m:\,k,l\ \text{adjacent}}\PT_\sigma(x)^2$ is summed over the orderings in which gluons
$k$ and $l$ are adjacent.

To prove Eq.~\eqref{eq:correlated}, let $G_{kl}$ be the left side minus the right side. For $m=3$, color conservation gives
$2\,\mathbf T_1\cdot\mathbf T_2=\mathbf T_3^2-\mathbf T_1^2-\mathbf T_2^2$, which equals $-C_A=-2N$ on $\mathcal P_3$ by
Eq.~\eqref{eq:colourops} and U(1) decoupling. Hence
$\ang{\mathcal P_3,\mathbf T_1\cdot\mathbf T_2\mathcal P_3}=-N\ang{\mathcal P_3,\mathcal P_3}=N\mathcal N_3\Pi_3$ by
Eq.~\eqref{eq:holo}. All pairs are adjacent at $m=3$, so $\mathcal A_{12}=\Pi_3$ and $G_{12}=0$. The other pairs follow by symmetry.

For $m\ge4$ we assume the statement at $m-1$. We choose a gluon $p\notin\{k,l\}$ and regard $G_{kl}$ as a function of its
celestial coordinate $x_p$. By Eq.~\eqref{eq:insert}, $G_{kl}$ is rational in $x_p$. Its poles are at most double, and they
lie where gluon $p$ becomes collinear with another gluon, $x_p=x_q$. Moreover $G_{kl}=O(x_p^{-4})$ as $x_p\to\infty$,
because every $\PT_\sigma(x)$ is $O(x_p^{-2})$. Explicitly, Eq.~\eqref{eq:insert} gives
$\mathcal P_m=-\sum_{q=1,\,q\ne p}^{m}e_q(x_p)\mathbf T^{a_p}_q\mathcal P'$ with $\mathcal P'=\mathcal P_{m-1}(\hat x)$. With
the first relation in Eq.~\eqref{eq:colourops},
\begin{equation}
\begin{aligned}
G_{kl}&=\sum_{\substack{q,q'=1\\ q,q'\ne p}}^{m}e_q(x_p)\,e_{q'}(x_p)\,g_{qq'},\\
g_{qq'}&=-\sum_{c=1}^{N^2-1}\ang{\mathcal P',\mathbf T^c_q(\mathbf T_k\cdot\mathbf T_l)\mathbf T^c_{q'}\mathcal P'}\\
&\quad+(-1)^mN\mathcal N_m\!\!\sum_{\sigma\in\mathcal O_m:\,k,l\ \text{adjacent}}\!\!c_q[\sigma]c_{q'}[\sigma]\,\PT_{\sigma\setminus p}^2,
\end{aligned}
\label{eq:Gkl}
\end{equation}
with symmetric coefficients $g_{qq'}$ that do not depend on $x_p$. As in the proof of Eq.~\eqref{eq:holo}, this is
$\sum_{q=1,\,q\ne p}^{m}g_{qq}e_q^2+\sum_{q=1,\,q\ne p}^{m}R_qe_q$.

\emph{Double poles.} The first term of $g_{qq}$ is
$-\sum_{c=1}^{N^2-1}\ang{\mathcal P',\mathbf T^c_q\,(\mathbf T_k\cdot\mathbf T_l)\,\mathbf T^c_q\mathcal P'}$. If
$q\notin\{k,l\}$, $\mathbf T^c_q$ commutes with $\mathbf T_k\cdot\mathbf T_l$. The Casimir relation and U(1) decoupling then
turn the coefficient into $-C_A\ang{\mathcal P',\mathbf T_k\cdot\mathbf T_l\mathcal P'}$. In $\mathcal A_{kl}$, inserting $p$ on
either side of $q$ preserves the adjacency of $k$ and $l$, so the coefficient of $e_q^2$ there is $2\mathcal A'_{kl}$. If instead
$q=k$ (the case $q=l$ is the same), the last relation in Eq.~\eqref{eq:colourops} gives
$-\sum_{c,d=1}^{N^2-1}\ang{\mathcal P',\mathbf T^c_k\mathbf T^d_k\mathbf T^c_k\mathbf T^d_l\mathcal P'}=-\tfrac12C_A\ang{\mathcal P',\mathbf T_k\cdot\mathbf T_l\mathcal P'}$.
In $\mathcal A_{kl}$, exactly one of the two insertions of $p$ next to $k$ separates $k$ from $l$ when they are adjacent, and neither
insertion creates an adjacency. The coefficient of $e_k^2$ is therefore $\mathcal A'_{kl}$. Since $\mathcal N_m=N\mathcal N_{m-1}$, the
double-pole coefficient is $-2N\,G'_{kl}$ in the first case and $-N\,G'_{kl}$ in the second, with $G'_{kl}$ the
$(m-1)$-gluon quantity. It vanishes by the induction hypothesis.

\emph{Simple poles at $x_q$, $q\notin\{k,l\}$.} $G_{kl}$ is symmetric under the exchange of gluons $p$ and $q$, since this
relabeling leaves $k$ and $l$ alone. The argument in the proof of Eq.~\eqref{eq:holo} then shows that $G_{kl}$ is regular
at $x_p=x_q$.

\emph{Conclusion.} The only remaining singularities are simple poles at $x_k$ and $x_l$, so
$G_{kl}=R_k/(x_p-x_k)+R_l/(x_p-x_l)$. There is no further entire part, because $G_{kl}\to0$ at infinity. Expanding at
large $x_p$ gives $G_{kl}=(R_k+R_l)x_p^{-1}+(R_kx_k+R_lx_l)x_p^{-2}+\dots$. Since $G_{kl}=O(x_p^{-4})$ and
$x_k\ne x_l$, we conclude that $R_k=R_l=0$ and $G_{kl}\equiv0$.

With Eq.~\eqref{eq:correlated} in hand we can pair two configurations. Let $n\ge3$, and let two configurations of $n$ gluons,
with distinct celestial coordinates $w$ and $z$, differ in the direction of at most one gluon. Then, for every $N$,
\begin{equation}
\begin{aligned}
&\sum_{\sigma,\tau\in\mathcal O_n}\PT_\sigma(w)\,C_N[\sigma,\tau]\,\PT_\tau(z)\\
&\qquad=\mathcal N_n\sum_{\sigma\in\mathcal O_n}\PT_\sigma(w)\,\PT_\sigma(z).
\end{aligned}
\label{eq:polarized}
\end{equation}
We call this the pairing identity, and Appendix~\ref{app:pairingproof} proves it step by step. A relabeling of the gluons
changes neither side, so we may take gluon $n$ to be the one whose direction can differ. We write $w=(x,u)$ and $z=(x,v)$,
where $x\in\mathbb C^{m}$, $m=n-1\ge3$, holds the celestial coordinates of gluons $1,\dots,m$, which the two configurations
share, and $u$ and $v$ are the celestial coordinates of gluon $n$ in $w$ and in $z$. With $\mathcal P_m=\mathcal P_m(x)$,
Eqs.~\eqref{eq:bilinear} and \eqref{eq:insert} and the antisymmetry of the color operators turn the left side into
\begin{equation}
\begin{aligned}
&\sum_{\sigma,\tau\in\mathcal O_n}\PT_\sigma(w)\,C_N[\sigma,\tau]\,\PT_\tau(z)\\
&\qquad=(-1)^{n+1}\sum_{k,l=1}^{m}e_k(u)e_l(v)\,\ang{\mathcal P_m,\mathbf T_k\cdot\mathbf T_l\,\mathcal P_m}.
\end{aligned}
\label{eq:pairLHS}
\end{equation}
The right side of Eq.~\eqref{eq:polarized} equals $\mathcal N_n\sum_{k,l=1}^{m}e_k(u)e_l(v)\Pi_{kl}$ by
Eq.~\eqref{eq:insertPT}, with $\Pi_{kk}=2\Pi_m(x,x)$ and, for $k\ne l$, $\Pi_{kl}=-\mathcal A_{kl}$. The two sides
agree term by term. The Casimir relation with Eqs.~\eqref{eq:holo} and \eqref{eq:correlated} gives, for $k=l$ and for $k\ne l$
respectively,
\begin{equation}
\begin{aligned}
(-1)^{n+1}C_A\ang{\mathcal P_m,\mathcal P_m}&=2N\mathcal N_m\Pi_m=\mathcal N_n\Pi_{kk},\\
(-1)^{n+1}\big[-(-1)^mN\mathcal N_m\mathcal A_{kl}\big]&=-\mathcal N_n\mathcal A_{kl}=\mathcal N_n\Pi_{kl}.
\end{aligned}
\label{eq:paircompare}
\end{equation}

As a consequence, the physical, conjugated color sum is fixed on a much larger set of configurations than the planar
events of Sec.~\ref{sec:holo}. If the directions of $n-1$ of the $n$ gluons lie on one circle of the celestial sphere, then
$r_{\rm MHV}=1-N^{-2}$, for every $n$ and $N$. For real momenta this condition means that $n-1$ of the momenta span only a
three-dimensional subspace. To see it, let us map the $n-1$ celestial coordinates to finite real values by a Lorentz
transformation. Then $\overline{\PT_\sigma(z)}=\PT_\sigma(\bar z)$, and $\bar z$ differs from $z$ in one entry. The pairing
identity~\eqref{eq:polarized} with $w=\bar z$ then gives $\PT^\dagger C_N\PT=\mathcal N_n\PT^\dagger\PT$.

For complex momenta the locus is much larger than the planar one. For real scattering it is not, because momentum conservation intervenes. Let us consider real momenta of a
$2\to n-2$ process, $n\ge5$, with pairwise distinct directions of motion. If $n-1$ of the $n$ momenta span only a
three-dimensional subspace, then the event is planar: all momenta lie in one plane through the collision axis.

To see this, let us note that the condition is Lorentz invariant. We may therefore work in the center-of-mass frame with the beams
along $\pm\hat e_3$, where their celestial coordinates are $z=0$ and $z=\infty$. The $n-1$ concyclic directions include at
least one beam. Two facts about circles in the $z$-plane are useful here. A circle through $0$ that is not a line, with
center $c$, satisfies ${\rm Re}(z\bar c)=|z|^2/2>0$ at its points $z\ne0$. A line not through $0$ satisfies
${\rm Re}(z\bar u)=d>0$ for a unit normal $u$. The transverse momentum of an outgoing gluon points in the direction of its celestial coordinate $z$.
In both cases, therefore, all outgoing gluons on the circle have transverse momenta with a positive component along a fixed direction,
and so does their sum. If the other beam is off the circle, all $n-2$ outgoing gluons lie on it, and transverse momentum is not
conserved. Hence the circle is a line through $0$, that is, a plane containing the collision axis, and it contains both
beams and $n-3$ outgoing gluons. Conservation of transverse momentum perpendicular to this plane then forces the last outgoing gluon into the
plane as well.

The condition cannot be weakened: for every $n\ge6$, $n-2$ concyclic directions do not suffice. At six points this follows
from the equality case of the floor in Sec.~\ref{sec:floor}, which requires five concyclic directions, so that every
configuration with four concyclic directions and no five has $r_{\rm MHV}\ne1-N^{-2}$. The collinear limit proved at the end
of Sec.~\ref{sec:floor}, Eq.~\eqref{eq:collinear}, carries this to every $n$ by induction. Let us suppose that $n$ gluons have $n-2$
directions on a circle $\mathcal C$ of the celestial sphere, among them $z_1$, and that $r^{(n)}_{\rm MHV}\ne1-N^{-2}$. We add a
gluon whose direction $z_{n+1}$ lies on $\mathcal C$. As $z_{n+1}\to z_1$, $r^{(n+1)}_{\rm MHV}\to r^{(n)}_{\rm MHV}$. For
$z_{n+1}$ close enough to $z_1$, the $n+1$ gluons therefore have $n-1$ directions on $\mathcal C$ and
$r^{(n+1)}_{\rm MHV}\ne1-N^{-2}$, and by continuity so do all nearby configurations with $n-1$ concyclic directions. No $n$ of
their directions are concyclic, since the pairing identity~\eqref{eq:polarized} would then give
$r^{(n+1)}_{\rm MHV}=1-N^{-2}$. Whether $n-1$
concyclic directions are also necessary for $r_{\rm MHV}=1-N^{-2}$ at $n\ge7$ is the equality case of the all-$n$ floor
conjectured in Sec.~\ref{sec:beyond}.

We have also checked every statement in this section numerically, with explicit U(2) and U(3) generators for up to five
gluons and, where only the color matrix $C_N$ enters, for up to seven.

\section{The six-point MHV floor}
\label{sec:floor}

For generic kinematics the identities of the previous section do not fix $r_{\rm MHV}$. At six points, however, they reduce
the problem to a single interference term. We first identify this term with the subleading-color structure found by
Mangano and Parke. We then introduce the parity-odd invariants that control it. Finally we show that it is a sum of squares
of these invariants and the Mandelstam variables. This proves the floor and determines exactly where it is reached.

\subsection{Reduction to one interference term}
\label{sec:reduction}

At six points $g_{\max}=2$, and Eq.~\eqref{eq:partial} reduces everything to a single interference term,
$r_{\rm MHV}=(1-N^{-2})(1+N^{-2}\Gamma_1/L)$, with $\Gamma_1=L+H_1$ evaluated on the Parke-Taylor vector. Mangano and Parke
found the same structure in a different form in Ref.~\cite{Mangano:1990by}. Their subleading term interferes each
ordering $\sigma$ with the orderings that share no adjacent pair of gluons with it. Up to reversal there are exactly three of
these, $\sigma\pi_i$ with $\pi_1=(135264)$, $\pi_2=(153624)$ and $\pi_3=(136425)$ acting on positions,
$(\sigma\pi)_k=\sigma_{\pi_k}$; another cyclic form of $\sigma$ gives the same three orderings, up to order and reversal. We
collect their interference in
\begin{equation}
X_h=\sum_{\sigma\in\mathcal O_6}\sum_{i=1}^3\overline{\PT_\sigma}\,\PT_{\sigma\pi_i}.
\label{eq:Xh}
\end{equation}
The subscript $h$ stands for Hermitian, since the first factor is complex conjugated.
That there are exactly three is a small exercise in graph theory. For $\sigma=(1,\dots,6)$ the pairs of gluons that are not
adjacent in $\sigma$ form a triangular prism, with triangles $\{1,3,5\}$ and $\{2,4,6\}$ and rungs $14$, $25$ and $36$. An
ordering that shares no adjacent pair with $\sigma$ is a Hamiltonian cycle of this prism. Such a cycle passes between the two
triangles an even, nonzero number of times. It therefore uses exactly two of the three rungs, and it is determined by the rung
it omits. There are thus three such cycles, and the $\sigma\pi_i$ are one orientation of each. Since $\PT_{\rho^R}=\PT_\rho$
at six points, including the reversed orientations would only double $X_h$.

Let $M_X$ be the integer matrix of this form, $X_h=\tilde{A}^\dagger M_X\tilde{A}$ with $\tilde{A}=\PT(z)$. Let $M_{\Gamma_1}$ be that of $\Gamma_1$,
with $(M_{\Gamma_1})_{\sigma\tau}=1$ if $c(\hat\sigma\hat\tau^{-1})\in\{6,4\}$ and $0$ otherwise. For all partial amplitudes
that satisfy the Kleiss-Kuijf relations, $\Gamma_1=2X_h$, and the same holds for the corresponding bilinear forms. In
particular $X_h$ is real for MHV amplitudes. We call this the Mangano-Parke form of $\Gamma_1$.

The representations of Sec.~\ref{sec:kkderivation} prove it with three numbers. A relabeling of the gluons permutes the
orderings and maps two orderings that share no adjacent pair to two others with the same property, so it leaves both forms
unchanged. On KK vectors $A_{\rho^R}=A_\rho$ at six points, so both forms are Hermitian there. The KK subspace carries the
representations $(4,2)$, $(2^3)$ and $(3,1^3)$ of $S_6$, each once (Table~\ref{tab:spectra}), and by Schur's lemma the
form $\Gamma_1-2X_h$ is a multiple of $L$ on each of them. It therefore vanishes on the KK subspace if it vanishes on one
vector of each representation. Appendix~\ref{app:schur} checks this by hand for three vectors: the sum $v$ of the
half-ladders of Sec.~\ref{sec:kkderivation}, which belongs to $(4,2)$; the half-ladders antisymmetrized in the gluons
$2,\dots,5$, which belong to $(3,1^3)$ because their SU(2) function $\mathcal E$ vanishes; and a single cubic diagram, which
has a component in $(2^3)$. On a single diagram both forms vanish. For $\Gamma_1$ this is Eq.~\eqref{eq:onediagram}. For
$X_h$, a diagram contributes only to orderings in which the two gluons at each of its outer vertices are adjacent, and an
ordering that shares no adjacent pair with such an ordering separates them. Since the representations are real, the same
argument gives the bilinear forms, with or without complex conjugation, and since $\Gamma_1$ is real, so is $X_h$. As a check
that does not use representation theory, the $24\times24$ integer matrix $K^T(M_{\Gamma_1}-2M_X)K$, with the KK matrix
$K\in\mathbb Z^{120\times24}$ of Sec.~\ref{sec:kkspace}, vanishes identically (App.~\ref{app:schur}).
Appendix~\ref{app:fivepoint} explains why the pairing identity, which gives the corresponding statement at five points,
does not suffice here. Parke-Taylor vectors satisfy the KK relations for all kinematics~\cite{Kol:2014yua}.

The Mangano-Parke form is less trivial than it may look. Orderings that share no adjacent pair always form exactly two
color loops, so $X_h$ is built entirely from genus-two interference terms. $\Gamma_1$, in contrast, contains only terms of
genus zero and one. Moreover, $M_{\Gamma_1}-2M_X$ does not vanish on general vectors of partial amplitudes, so the KK
relations are essential. In effect, this is an independent derivation of Mangano and Parke's formula. It leaves us with
\begin{equation}
r_{\rm MHV}=\Big(1-\frac1{N^2}\Big)\Big(1+\frac2{N^2}\,\frac{X_h}{L}\Big),
\label{eq:rXh}
\end{equation}
and since $L>0$, the six-point MHV floor is the statement $X_h\ge0$.

Without the complex conjugation, Eq.~\eqref{eq:Xh} becomes the unconjugated analog
$X=\sum_{\sigma\in\mathcal O_6}\sum_{i=1}^{3}\PT_\sigma\PT_{\sigma\pi_i}$. By the Mangano-Parke form it equals $\Gamma_1^{\rm hol}/2$, and it therefore vanishes by Eq.~\eqref{eq:holo}. There is also a direct
proof. We first treat the fifteen differences $z_{ij}=-z_{ji}$, $i<j$, as independent variables. Two orderings that share no
adjacent pair leave exactly one pairing $M$ of the six gluons whose pairs are adjacent in neither. Hence
$\PT_\sigma\PT_{\sigma\pi_i}=\pm\prod_{(ij)\in M}z_{ij}/V$ with $V=\prod_{1\le i<j\le6}z_{ij}$, and collecting the 360 terms gives the
polynomial identity $VX=24\,\mathrm{Pf}(z_{ij})_{i,j=1}^6$. Only then do we set $z_{ij}=z_i-z_j$. The Pfaffian polynomial then vanishes,
because the antisymmetric matrix $(z_i-z_j)$ has rank two.

\subsection{Parity-odd invariants}
\label{sec:parity}

By Eq.~\eqref{eq:rXh}, proving the floor $r_{\rm MHV}\ge1-N^{-2}$ means proving $X_h\ge0$, and finding where it is
reached means finding the zeros of $X_h$. Both are controlled by the parity-odd invariants of the six momenta.
For two distinct gluons $i$ and $j$, let $k_1<k_2<k_3<k_4$ be the four \emph{other} gluons. We define the
$\varepsilon$-invariant of their momenta,
\begin{equation}
\varepsilon_{ij}={\rm sgn}(i,j,k_1,k_2,k_3,k_4)\,\varepsilon(p_{k_1},p_{k_2},p_{k_3},p_{k_4}),
\label{eq:epsij}
\end{equation}
where ${\rm sgn}(i,j,k_1,k_2,k_3,k_4)$ is the sign of the permutation
$(i,j,k_1,k_2,k_3,k_4)$ of $(1,\dots,6)$. Exchanging $i$ and $j$ exchanges two entries of the permutation and leaves the other four
in place. The sign therefore flips, and $\varepsilon_{ji}=-\varepsilon_{ij}$ by construction. For $i<j$ the sign is
$(-1)^{i+j+1}$. In four dimensions six
momenta always satisfy at least two independent linear relations, $\sum_{i=1}^{6}\omega^{(\alpha)}_ip_i=0$ for $\alpha=1,2$.
One of them is momentum conservation. We collect the coefficients of gluon $i$ in a two-vector
$\omega_i=(\omega^{(1)}_i,\omega^{(2)}_i)$. These relations have three properties that we use below.
\begin{enumerate}
\item[(a)] Four momenta are linearly dependent if and only if their directions lie on one circle of the celestial sphere.
\item[(b)] If the six momenta span all four dimensions, they satisfy exactly two independent relations, and there is a
constant $\kappa\ne0$ with $\varepsilon_{ij}=\kappa\det(\omega_i,\omega_j)$ for all $i,j$.
\item[(c)] In that case $\omega_i=0$ if and only if the five momenta other than $p_i$ span only three dimensions, that is,
if their directions lie on one circle. If the six momenta do not span four dimensions, all six directions lie on one
circle.
\end{enumerate}

For (a), we note that by Eq.~\eqref{eq:dict} $p_i$ is a nonzero multiple of the image of $(1,x_i,y_i,x_i^2+y_i^2)$, with
$z_i=x_i+iy_i$, under a fixed invertible matrix. Four momenta are therefore dependent if and only if these vectors lie in a
hyperplane $\alpha+\beta x+\gamma y+\delta(x^2+y^2)=0$, where $\alpha,\beta,\gamma,\delta\in\mathbb R$ are not all zero. This is a circle ($\delta\ne0$) or a line ($\delta=0$) in the
$z$-plane, that is, a circle on the celestial sphere. For (b), let us write $P=(p_1,\dots,p_6)$, a $4\times6$ matrix of rank four.
Its relations form the kernel of $P$, of dimension $6-4=2$, spanned by the rows of the $2\times6$ matrix
$\Omega=(\omega_1,\dots,\omega_6)$. We then complete $P$ by two further rows to an invertible $6\times6$ matrix $Q$. Since $PQ^{-1}$
consists of the first four rows of the identity, the last two columns of $Q^{-1}$ are annihilated by $P$ and span the
kernel. They therefore equal $\Omega^TG$ for an invertible $2\times2$ matrix $G$. Jacobi's complementary-minor
theorem~\cite{horn2012matrix} states that, for index sets $I,J$ of equal size,
$\det(Q^{-1})[I,J]=(-1)^{\Sigma I+\Sigma J}\det Q[J^c,I^c]/\det Q$. Here $[I,J]$ selects rows $I$ and columns $J$,
$\Sigma I$ is the sum of the indices in $I$, and $^c$ denotes the complement. With $I=\{i,j\}$, $i<j$, and $J=\{5,6\}$,
$Q[J^c,I^c]$ is the minor of $P$ on the columns $k_1<k_2<k_3<k_4$ complementary to $\{i,j\}$, and Eq.~\eqref{eq:epsij} gives
\begin{equation}
\begin{aligned}
\det(\omega_i,\omega_j)\,\det G&=(-1)^{i+j+11}~\frac{\det(p_{k_1},p_{k_2},p_{k_3},p_{k_4})}{\det Q}\\
&=\frac{\varepsilon_{ij}}{\det Q}.
\end{aligned}
\label{eq:gale}
\end{equation}
Hence $\varepsilon_{ij}=\kappa\det(\omega_i,\omega_j)$ with $\kappa=\det Q\det G\ne0$, the same for all $i<j$. Both sides
are antisymmetric in $i$ and $j$, so the relation holds for $i>j$ as well. This is the
Gale duality between the momenta and their relations~\cite{eisenbud2000projective}. For (c), $\omega_i=0$ if and only if every
relation has vanishing coefficient on gluon $i$, that is, if the other five momenta satisfy two relations among themselves.
They then span only three dimensions, and by (a) their directions are concyclic. The last statement is (a) applied to any
four of the momenta. For complex momenta the same statements hold with $p_i$ replaced by the real null vector built from
$\lambda_i$ and its complex conjugate, which is $\pm p_i$ for real momenta.

The certificate below can be stated in two equivalent sets of variables: the Mandelstam and parity-odd invariants, which
have a direct physical meaning, and their celestial counterparts, in which its proof becomes an identity between polynomials.
In terms of the celestial coordinates, Eq.~\eqref{eq:dict} reads
$p_i=\tfrac12{\rm sgn}(E_i)|t_i|^2M_0Z_i$, where $Z_i=(1,x_i,y_i,|z_i|^2)$. The constant matrix $M_0$, which maps
$(1,x,y,|z|^2)$ to $(1+|z|^2,2x,2y,1-|z|^2)$, has determinant $-8$. A determinant of four momenta is therefore $-8$ times the
determinant of their $Z$ vectors times the four factors $\tfrac12{\rm sgn}(E_q)|t_q|^2$. Together with the form of $s_{ij}$
given above, this yields the exact dictionary
\begin{equation}
\begin{gathered}
\det\big(Z_{k_1},\dots,Z_{k_4}\big)=-\frac{2\,\varepsilon(p_{k_1},\dots,p_{k_4})}{\prod_{q\in\{k_1,\dots,k_4\}}{\rm sgn}(E_q)\,|t_q|^2},\\
|z_i-z_j|^2=\frac{|s_{ij}|}{|t_it_j|^2}.
\end{gathered}
\label{eq:dict2}
\end{equation}
We write $\hat B_{ij}$ and $d_{ij}=|z_i-z_j|^2$ for the
celestial counterparts of $\varepsilon_{ij}$ and $|s_{ij}|$. That is, $\hat B_{ij}$ is given by Eq.~\eqref{eq:epsij} with $\varepsilon(p_{k_1},\dots,p_{k_4})$ replaced by
$\det(Z_{k_1},\dots,Z_{k_4})$.

\subsection{The certificate}

In scattering amplitudes, positivity is usually manifest. A color-summed squared amplitude is a sum of squares, and the optical
theorem writes the imaginary part of a forward amplitude as a sum of squared moduli over final states. Positivity that is not
manifest is known as well: in planar $\mathcal N=4$ super-Yang-Mills theory the amplitude form is conjectured to be positive
inside the amplituhedron~\cite{Arkani-Hamed:2013jha,Arkani-Hamed:2014dca}, and six-point amplitudes are found to stay positive
in the corresponding kinematic region through several loops~\cite{Dixon:2016apl}. The subleading-color
term $X_h$ is not of this form. It is a sum of interference terms between different orderings, which can have either sign.
Scans over phase space give $X_h\ge0$, but no scan can rule out a small negative value near the planar and collinear
configurations, where the floor is reached or approached. We therefore make the positivity manifest. We multiply $X_h$ by a
factor that is positive by construction and write the product as a sum of squares of polynomials in the Mandelstam and
parity-odd invariants. Such an identity is called a sum-of-squares certificate. Like any algebraic identity, it can be
checked by expanding both sides, and how it was found plays no role in the proof. The squares also locate the equality
cases, since their sum vanishes only where every square does.

We construct the squares in the certificate for $X_h$, Eq.~\eqref{eq:sosmom} below, from two requirements. Each square must vanish wherever $X_h$ does, and $X_h$ vanishes when the
directions of five gluons lie on one circle (Sec.~\ref{sec:pairing}). We label the sixth gluon as $q$. By property (a), any four of
the other five momenta are then linearly dependent, so every invariant $\varepsilon_{iq}$ vanishes, because its four momenta
exclude $q$. Each square must also scale like the left side of the certificate when one momentum is multiplied by a positive
number. The left side of Eq.~\eqref{eq:sosmom} below is then multiplied by the fourth power of that number, so every square
has degree four in each momentum, and the polynomial inside it has degree two. Since $\varepsilon_{ij}$ has degree one in
each of the four momenta other than $p_i$ and $p_j$, a product of parity-odd invariants alone needs exactly three factors.
It vanishes for every choice of $q$ only if each gluon is an index of one of the factors, so the three index pairs split the
six gluons into pairs. We call such a splitting a pairing; the set $\mathfrak M$ of pairings has 15 elements. For
$M=\{a,b,e\}\in\mathfrak M$ and $a=(a_1a_2)$ we write $\varepsilon_a=\varepsilon_{a_1a_2}$ and $s_a=|s_{a_1a_2}|$, and define
\begin{equation}
T_M=\varepsilon_a\varepsilon_b\varepsilon_e .
\end{equation}
Reversing the orientation of a pair changes the sign of $T_M$ but not of $T_M^2$.

The other squares are parity even. We obtain them from $T_M$ by replacing $\varepsilon_e$, the invariant of the four gluons
outside $e$, by Mandelstam invariants of the same four gluons. Like the $s$-, $t$- and $u$-channels of a four-particle
process, these gluons can be split into two pairs in three ways: into $a=(a_1a_2)$ and $b=(b_1b_2)$, or crosswise into
$(a_1b_1)$ and $(a_2b_2)$ or into $(a_1b_2)$ and $(a_2b_1)$. The products of the Mandelstam invariants of the two pairs,
$s_as_b$, $s_c=|s_{a_1b_1}s_{a_2b_2}|$ and $s_d=|s_{a_1b_2}s_{a_2b_1}|$, have the same degree as $\varepsilon_e$ in every
momentum, and they fix its square through the K\"all\'en function,
$-16\,\varepsilon_e^2=s_a^2s_b^2+s_c^2+s_d^2-2s_as_bs_c-2s_cs_d-2s_ds_as_b$. Replacing $\varepsilon_e$ by $s_c-s_d$ gives
$\varepsilon_a\varepsilon_b\,(s_c-s_d)$, which does not depend on orientations: reversing $a$ flips $\varepsilon_a$ and
exchanges $s_c$ with $s_d$. With the crossed products of parity-odd invariants,
$\varepsilon_c=\varepsilon_{a_1b_1}\varepsilon_{a_2b_2}$ and $\varepsilon_d=\varepsilon_{a_1b_2}\varepsilon_{a_2b_1}$, the same
construction with the roles of the splittings exchanged gives $s_as_b\,(\varepsilon_c+\varepsilon_d)$. Both terms are parity
even, since the product of two $\varepsilon$-tensors is a determinant of scalar products. Both vanish when $q$ lies in $a$ or
$b$, because each of their terms then contains an invariant $\varepsilon_{iq}$. When $q$ lies in $e$, they do not vanish
separately, but they are equal, as the certificate below confirms. Their difference,
\begin{equation}
Y_{M,e}=\varepsilon_a\varepsilon_b\,(s_c-s_d)-s_as_b\,(\varepsilon_c+\varepsilon_d),
\end{equation}
therefore vanishes wherever the floor is reached. There are 45 pairs $(M,e)$. The same expressions built from $\hat B_{ij}$
and $d_{ij}$ are denoted by the same letters, with a hat where needed.

The six-point subleading term is a sum of squares. Let $\hat A_\sigma=1/(\ang{\sigma_1\sigma_2}\cdots\ang{\sigma_6\sigma_1})$ be
the helicity-stripped MHV amplitude, and let $W=\sum_{M\in\mathfrak M}s_as_bs_e$, summed over the 15 pairings. For any six real
massless momenta with distinct directions,
\begin{equation}
\begin{aligned}
&\Big(\prod_{1\le i<j\le6}|s_{ij}|\Big)\,X_h(\hat A)\,W\\
&\quad=256\Big[\,48\sum_{M\in\mathfrak M}T_M^{\,2}+\sum_{M\in\mathfrak M}\sum_{e\in M}Y_{M,e}^{\,2}\Big].
\end{aligned}
\label{eq:sosmom}
\end{equation}
Equivalently, in celestial coordinates, for all distinct $z\in\mathbb C^6$, real or complex momenta,
\begin{equation}
|V|^2\,X_h\,\hat W=192\sum_{M\in\mathfrak M}\hat T_M^{\,2}+16\sum_{M\in\mathfrak M}\sum_{e\in M}\hat Y_{M,e}^{\,2},
\label{eq:sos}
\end{equation}
with $X_h$ evaluated on $\PT(z)$, $V=\prod_{1\le i<j\le6}(z_i-z_j)$, and $\hat W$, $\hat T_M$, $\hat Y_{M,e}$ built from $d_{ij}$ and
$\hat B_{ij}$. We prove these sum-of-squares identities in four steps.

\emph{Equivalence of the two forms.} We substitute Eq.~\eqref{eq:dict2}. In every term of Eq.~\eqref{eq:sos} each gluon $q$
appears with the same total weight. The substitution therefore produces a common factor $\prod_{q=1}^6|t_q|^{-8}$ on both sides,
together with $2^6$ from $\hat T_M^2$ and $2^4$ from $\hat Y_{M,e}^2$. The signs ${\rm sgn}(E_q)$ appear squared. On the left,
$|V|^2=\prod_{1\le i<j\le6}|s_{ij}|/\prod_{q=1}^6|t_q|^{10}$, $X_h(\PT)=\prod_{q=1}^6|t_q|^4\,X_h(\hat A)$ and $\hat W=W/\prod_{q=1}^6|t_q|^2$. Collecting the
factors turns Eq.~\eqref{eq:sos} into Eq.~\eqref{eq:sosmom}, since $192\cdot2^6=256\cdot48$ and $16\cdot2^4=256$.

\emph{Proof of Eq.~\eqref{eq:sos}.} Both sides are polynomials in the real and imaginary parts $(x_i,y_i)$ of the celestial
coordinates. This is because $V\PT_\tau$ is a polynomial for every $\tau$ and
$|V|^2X_h=\sum_{\sigma\in\mathcal O_6}\sum_{i=1}^{3}\overline{V\PT_\sigma}\,V\PT_{\sigma\pi_i}$. We substitute $x_i=(z_i+w_i)/2$ and
$y_i=(z_i-w_i)/(2i)$ with independent complex variables $z_i$ and $w_i$. The physical slice is $w=\bar z$. Then
$d_{ij}=z_{ij}w_{ij}$, $\overline{\PT_\sigma(z)}$ becomes $\PT_\sigma(w)$, and $Z_i$ is the image of $(1,z_i,w_i,z_iw_i)$ under a
constant matrix of determinant $(-2i)^{-1}$. Every determinant of four $Z_i$ is therefore $(-2i)^{-1}$ times the determinant of their rows $(1,z_i,w_i,z_iw_i)$, and Eq.~\eqref{eq:sos} becomes the identity
\begin{equation}
V(z)V(w)\,X(z,w)\,\hat W=-3\sum_{M\in\mathfrak M}\hat T_M'^{\,2}+\sum_{M\in\mathfrak M}\sum_{e\in M}\hat Y_{M,e}'^{\,2}
\label{eq:soscomplex}
\end{equation}
between polynomials with integer coefficients in $(z,w)\in\mathbb C^{12}$. Here primes denote the same expressions built from these determinants and $d_{ij}=z_{ij}w_{ij}$, and $X(z,w)=\sum_{\sigma\in\mathcal O_6}\sum_{i=1}^{3}\PT_\sigma(w)\PT_{\sigma\pi_i}(z)$. The
factors follow from $(-2i)^{-6}=-1/64$ and $(-2i)^{-4}=1/16$.

\emph{Lorentz covariance.} Let $\mathfrak g=\big(\begin{smallmatrix}\alpha&\beta\\\gamma&\delta\end{smallmatrix}\big)\in
{\rm SL}(2,\mathbb C)$ act on the $z_i$ and, independently, $\mathfrak g'$ on the $w_i$. Then
$(1,\mathfrak g z_i)=(\gamma z_i+\delta)^{-1}\tilde{\mathfrak g}(1,z_i)$ with $\det\tilde{\mathfrak g}=1$. Each row $(1,z_i)\otimes(1,w_i)$ is therefore
multiplied by $(\gamma z_i+\delta)^{-1}(\gamma'w_i+\delta')^{-1}$ up to a unimodular linear map, and the determinant of the rows of four gluons $k_1,\dots,k_4$ acquires the factor
$\prod_{q\in\{k_1,\dots,k_4\}}(\gamma z_q+\delta)^{-1}(\gamma'w_q+\delta')^{-1}$. Likewise
$z_{ij}\mapsto z_{ij}(\gamma z_i+\delta)^{-1}(\gamma z_j+\delta)^{-1}$. Let us now count the factors. $V(z)\PT_\tau(z)$ has weight
$-3$ in each $z_i$, and $\hat W$ has weight $-1$. Each gluon occurs in exactly two of the three determinants of $\hat T_M'$,
and in two determinants or $d$-factors in each of the two terms of $\hat Y'_{M,e}$. Hence every term of
Eq.~\eqref{eq:soscomplex} carries the same factor $\prod_{i=1}^6(\gamma z_i+\delta)^{-4}(\gamma'w_i+\delta')^{-4}$.

\emph{Fixing the frame, and a finite check.} Any configuration with $z_1,z_2,z_3$ distinct and $w_1,w_2,w_3$ distinct can be
mapped to $z_{1,2,3}=w_{1,2,3}=(0,1,-1)$. It therefore suffices to prove Eq.~\eqref{eq:soscomplex} on this slice, since the
identity then holds on a dense open set and hence everywhere. On the slice both sides are polynomials in
$(z_4,z_5,z_6,w_4,w_5,w_6)$ of degree at most four in each variable. The degree of $V\PT_\tau$ in each $z_i$ is $5-2=3$ and
that of $\hat W$ is one. Each determinant has degree at most one in $z_q$ and in $w_q$, and each gluon occurs twice per term.
A polynomial of degree at most four in each of six variables that vanishes on a product $S_1\times\dots\times S_6$ of
five-element sets vanishes identically. This follows by induction on the number of variables, since a polynomial of degree
at most four in one variable with five zeros is zero. We evaluated both sides of Eq.~\eqref{eq:soscomplex} on the
$5^6=15\,625$ points of such a grid in exact integer arithmetic and found them equal at every point. Multi-loop amplitude
calculations rely on the same fact, that a function of bounded degree is fixed by finitely many exact values, when they
reconstruct rational functions from evaluations over finite fields~\cite{Peraro:2016wsq,Peraro:2019svx}. An independent symbolic
expansion confirms the identity (App.~\ref{app:certificate}), and Eq.~\eqref{eq:sosmom} holds numerically on physical events
to the precision of the arithmetic.

The six-point MHV color floor follows. For every six-gluon MHV and anti-MHV amplitude, real or complex momenta, and every
$N$,
\begin{equation}
r_{\rm MHV}\ \ge\ 1-\frac1{N^2}.
\label{eq:floor}
\end{equation}
Equality holds if and only if the directions of five of the six gluons lie on one circle of the celestial sphere. For real
momenta this means that five of the momenta span only three dimensions. For physical scattering with distinct directions
this happens if and only if the event is planar, by the planarity argument of Sec.~\ref{sec:pairing}.

\emph{Inequality.} For distinct directions $\hat W>0$ and $|V|^2>0$. Hence $X_h\ge0$ by Eq.~\eqref{eq:sos}, and
$r_{\rm MHV}\ge1-N^{-2}$ by Eq.~\eqref{eq:rXh}.

\emph{Equality implies five concyclic directions.} If $X_h=0$, every square on the right of Eq.~\eqref{eq:sos} vanishes, and
in particular $\hat T_M=0$ for every pairing $M$. If the vectors $Z_i$ do not span four dimensions, all six directions are
concyclic by property (c) of Sec.~\ref{sec:parity}. Otherwise we apply property (b) to the $Z_i$, which differ from the
momenta only by nonzero factors [Eq.~\eqref{eq:dict}]. The $\omega_i$ are now the coefficients of their linear relations.
This gives $\hat T_M=\kappa^3\prod_{(ij)\in M}\det(\omega_i,\omega_j)$. Every pairing therefore contains a pair $(ij)$ with
$\omega_i$ parallel to $\omega_j$, where the zero vector counts as parallel to every vector. If some $\omega_i$ vanishes, the
other five directions are concyclic, again by (c). If none vanishes, parallelism sorts the six gluons into classes. Let us suppose
that every class had at most three members. We list the gluons class by class and pair the $k$-th gluon in the list with the
$(k+3)$-th. Since each class occupies at most three consecutive places, no pair lies within one class. This pairing would
then contain no parallel pair, which is impossible. Hence some class contains four gluons $a,b,c,d$. Let $e,f$ be the other
two. Then $\hat B_{ab}=\hat B_{ac}=0$, that is, the momenta $\{c,d,e,f\}$ are linearly dependent, and so are $\{b,d,e,f\}$.
By property (a) both quadruples of directions are concyclic. The two circles share the three distinct directions of $d,e,f$
and therefore coincide, so the directions of $b,c,d,e,f$ are concyclic.

\emph{Five concyclic directions imply equality.} This is the equality locus of Sec.~\ref{sec:pairing} at $n=6$.

\emph{Anti-MHV.} Anti-MHV amplitudes are Parke-Taylor vectors in the ratios $\tilde\lambda_i^2/\tilde\lambda_i^1$, and the
argument applies unchanged.

In physical terms, Eq.~\eqref{eq:sosmom} says that the subleading-color part of every six-gluon MHV amplitude is a positive
sum of squares of polynomials in the Mandelstam invariants and the parity-odd invariants. The fifteen squares $T_M^2$ vanish
only when, for every way of pairing the gluons, some pair leaves behind four linearly dependent momenta. The argument above
turns this into the five-concyclic condition.

Although it plays no role in the proof, the way the certificate was found explains its structure. We first searched
numerically, with semidefinite programming~\cite{parrilo2003semidefinite}, for a representation of $|V|^2X_hW$ as a sum of squares of
polynomials that are linear and quadratic in the parity-odd invariants, modulo the Gram relations among them. The same
convex optimization excludes spectra in the numerical conformal bootstrap~\cite{Simmons-Duffin:2015qma,Poland:2018epd} and
bounds effective field theories by positivity~\cite{Caron-Huot:2020cmc}. The Gram
matrices that came out had rank exactly five, and this was the clue. Both five-dimensional spaces carry the same irreducible
representation of the permutations of the six gluons, and that representation is special. It is the standard one composed
with the outer automorphism of $S_6$~\cite{janusz1982outer,howard2008description}. This symmetry exists only for six objects, and it exchanges
pairs of gluons with pairings of all six. By Schur's lemma, which underlies the symmetry reduction of sum-of-squares
programs~\cite{gatermann2004symmetry}, the invariant quadratic form on such a representation is unique up to normalization. A
single function therefore generates the whole certificate, and $T_M$ and $Y_{M,e}$ are simply the most economical choices.
Because every $T_M$ involves every gluon, the squares can vanish together only when one of the vectors $\omega_i$ does. This
is why the equality locus comes out so cleanly.

For real collisions the floor has a simple meaning. By the planarity argument of Sec.~\ref{sec:pairing}, in six-gluon
$2\to4$ scattering with distinct directions the floor is reached exactly on planar events and nowhere else. It is also approached at
the edge of phase space. When two gluons, or a gluon and a beam, become collinear, the eikonal insertion~(\ref{eq:insert})
and the Casimir relation show that the full-color and planar sums factorize with the same splitting function. The Casimir
$C_A=2N$ compensates for the two adjacent insertions, so that $r_6\to r_5=1-N^{-2}$. We prove this at every multiplicity at
the end of this section. Numerically this is the only way to get close to the floor. An adversarial search over strongly
non-planar kinematics reaches it only at exactly collinear configurations. In the LHC-like sample of App.~\ref{app:generator},
where the outgoing gluons are separated by $\Delta R>0.4$, the smallest excess above the floor is $3\times10^{-9}$ among events with
non-planarity above 0.05 and $1.4\times10^{-5}$ among those above 0.2. The non-planarity is the ratio of the smallest to
the largest singular value of the $6\times3$ matrix of the three-momenta, and it vanishes exactly for planar events. Away from these regions the correction $\delta_{\rm MHV}=r_{\rm MHV}/(1-N^{-2})-1$ grows with the distance from the five-concyclic locus. In four dimensions it is even in the
parity-odd invariants, as Eq.~\eqref{eq:sosmom} requires, and it correlates strongly with
$\sum_{1\le i<j<k<l\le6}\varepsilon(p_i,p_j,p_k,p_l)^2/s^4$, with $s$ the squared center-of-mass energy
[Fig.~\ref{fig:theory}(b)].

The collinear limit holds at every multiplicity. For $n\ge4$, distinct $z_1,\dots,z_{n-1}$ and every $j<n$,
$\lim_{z_n\to z_j}r^{(n)}_{\rm MHV}=r^{(n-1)}_{\rm MHV}(z_1,\dots,z_{n-1})$. To see this, we note that by Eq.~\eqref{eq:insertPT},
$\PT_\sigma=\PT_{\sigma\setminus n}\sum_{k=1}^{n-1}c_k[\sigma]e_k(z_n)$, and only $e_j$ diverges as $z_n\to z_j$. Hence
$\PT(z)=u/(z_n-z_j)+O(1)$ with $u_\sigma=c_j[\sigma]\PT_{\sigma\setminus n}$. Let $\PT'$ be the vector of the first $n-1$
gluons. Exactly two insertions of $n$ are adjacent to $j$, so $u^\dagger u=2\,\PT'^\dagger\PT'$. The color tensor of $u$ is
the coefficient of $e_j$ in Eq.~\eqref{eq:insert}, $\sum_{\sigma\in\mathcal O_n}u_\sigma t_\sigma=-\mathbf T^{a_n}_j\mathcal P_{n-1}$.
The adjoint generators are Hermitian, so the Casimir relation and U(1) decoupling give its conjugated color sum,
\begin{equation}
\begin{aligned}
u^\dagger C_Nu&=\sum_{c=1}^{N^2-1}\ang{\overline{\mathbf T^c_j\mathcal P_{n-1}},\mathbf T^c_j\mathcal P_{n-1}}\\
&=\ang{\overline{\mathcal P_{n-1}},\textstyle\sum_{c=1}^{N^2-1}\mathbf T^c_j\mathbf T^c_j\,\mathcal P_{n-1}}=2N\ang{\overline{\mathcal P_{n-1}},\mathcal P_{n-1}}\\
&=2N\,\PT'^\dagger C^{(n-1)}_N\PT'.
\end{aligned}
\label{eq:collinear}
\end{equation}
Multiplying the numerator and the denominator of Eq.~\eqref{eq:rMHV} by $|z_n-z_j|^2$ and taking the limit gives
$r^{(n)}_{\rm MHV}\to2N\,\PT'^\dagger C^{(n-1)}_N\PT'/(N^n\cdot2\,\PT'^\dagger\PT')=r^{(n-1)}_{\rm MHV}$.

\section{The six-point MHV ceiling}
\label{sec:ceiling}

We now turn to the opposite question, namely how large the subleading-color correction can become. Since $X_h/L$ does not
depend on $N$, any bound on it gives, through Eq.~\eqref{eq:rXh}, a ceiling for $r_{\rm MHV}$ that holds
for every $N$. The numerical
answer is clear. Maximizing $r_{\rm MHV}$ over the real and imaginary parts of six celestial coordinates from 60 random starts
gives a largest value of $X_h/L=3/4$, to within $10^{-8}$. None of $2\times10^4$ random configurations exceeds it. In this
section we prove the bound and find exactly where it is attained.

\subsection{Statement}

For every six-gluon MHV and anti-MHV amplitude with distinct directions, real or complex momenta, $X_h\le\frac34L$. Hence,
for every $N$,
\begin{equation}
1-\frac1{N^2}\ \le\ r_{\rm MHV}\ \le\ \Big(1-\frac1{N^2}\Big)\Big(1+\frac{3}{2N^2}\Big),
\label{eq:band}
\end{equation}
that is $8/9\le r_{\rm MHV}\le28/27$ for SU(3). The upper bound is attained if and only if a Lorentz transformation maps the
six gluon directions to $\pm\hat x,\pm\hat y,\pm\hat z$. Equivalently, the celestial coordinates are a M\"obius image of the
vertices $0,\infty,\pm1,\pm i$ of a regular octahedron, in some order.

The full-color sum of a six-gluon MHV amplitude therefore exceeds the value
$N^4(N^2-1)\sum_{\sigma\in\mathcal O_6}|A_\sigma|^2$ of Mangano, Parke and Xu~\cite{Mangano:1987xk,Mangano:1990by} by a factor of at most
$1+3/(2N^2)$, which is $7/6$ for SU(3). We recall that the celestial coordinate of a massless momentum gives its direction of
motion, for incoming and outgoing particles alike [Eq.~\eqref{eq:dict}]. The ceiling is therefore reached by exactly those
events that, in some Lorentz frame, have the six particles moving along the three coordinate axes, two in opposite
directions along each. For a $2\to4$ collision, momentum conservation fixes what such an event looks like. The beams cannot
move along two different axes, because the momentum of either beam along its own axis would then have no outgoing gluon to
balance it. They therefore move along $\pm\hat z$, say, with equal energies, so the frame is the center-of-mass frame. The
four gluons are emitted at rapidity zero, along $\pm\hat x$ and $\pm\hat y$. They form two back-to-back pairs at right angles
to each other, and the two pairs may carry different energies. Any Lorentz transformation of such an event is again on the
ceiling. Together with the floor~\eqref{eq:floor}, the two extremes of $r_{\rm MHV}$ have a simple geometry. The floor is
reached when the directions are as degenerate as they can be (five on one circle, that is, planar), and the ceiling when
they are as symmetric as they can be.

The proof follows the same pattern as that of the floor, with two differences. The certificate is larger, with no closed
form comparable to Eq.~\eqref{eq:sos}. The equality case also needs a second computer-assisted step, because the squares no
longer have the product structure that made the analysis of $T_M=0$ elementary.

\subsection{The certificate}

By Eq.~\eqref{eq:rXh} the upper bound is equivalent to $3L-4X_h\ge0$. Since $|V|^2>0$ and $\hat W>0$ for distinct celestial
coordinates, it is also equivalent to
\begin{equation}
P_c\equiv|V|^2\,(3L-4X_h)\,\hat W\ \ge\ 0 ,
\label{eq:Pc}
\end{equation}
with $V$ and $\hat W$ as in Eq.~\eqref{eq:sos}. Both $|V|^2L=\sum_{\sigma\in\mathcal O_6}|V\PT_\sigma|^2$ and
$|V|^2X_h=\sum_{\sigma\in\mathcal O_6}\sum_{i=1}^{3}\overline{V\PT_\sigma}\,V\PT_{\sigma\pi_i}$ are polynomials in the real and
imaginary parts of the celestial coordinates. $P_c$ is therefore a polynomial of the same M\"obius weight as the left side of
Eq.~\eqref{eq:sos}. For anti-MHV amplitudes the celestial coordinates are replaced by their complex conjugates. This leaves
$X_h/L$ unchanged, since $X_h$ is real, and maps octahedra to octahedra.

The building blocks are again the celestial invariants $d_{ij}=|z_i-z_j|^2$ and $\hat B_{ij}$ of Sec.~\ref{sec:floor}. We now
combine them into polynomials of M\"obius weight $-2$ in every gluon, half the weight of $P_c$. The \emph{even generators} are
the products $\prod_{1\le i<j\le6}d_{ij}^{\,m_{ij}}$ over the loopless multigraphs $m$ on the six gluons in which every gluon has
degree two, that is, unions of cycles with double edges allowed. There are 130 of them. The \emph{odd generators} are the
products $\hat B_e\prod_{1\le i<j\le6}d_{ij}^{\,m_{ij}}$, where $e=(e_1e_2)$ is a pair of gluons and $m$ is a multigraph in which $e_1$
and $e_2$ have degree two and the other four gluons degree one. Since $\hat B_e$ has weight $-1$ in each of the four gluons
outside $e$, every gluon again has weight $-2$. There are $15\times21=315$ such generators. As functions the generators obey
linear relations: the even ones span 120 dimensions and the odd ones 105.

The permutation group acts by $(\pi f)(z)=f(z\circ\pi)$, with $(z\circ\pi)_q=z_{\pi(q)}$. It permutes the even generators and
maps each odd generator to plus or minus another one, because relabeling the rows of a minor changes it at most by a sign.
We call an integer combination of generators of one parity a \emph{seed}. For real momenta every seed is real.

The ceiling certificate has thirteen blocks $\beta$. Each block consists of $m_\beta\le3$ seeds
$h^\beta_1,\dots,h^\beta_{m_\beta}$ of one parity and a positive-definite rational symmetric $m_\beta\times m_\beta$ matrix
$G^\beta$. For all distinct celestial coordinates,
\begin{equation}
P_c(z)=\sum_{\beta=1}^{13}\sum_{\pi\in S_6}\sum_{a,b=1}^{m_\beta}G^\beta_{ab}\,h^\beta_a(z\circ\pi)\,h^\beta_b(z\circ\pi).
\label{eq:ceilcert}
\end{equation}
The blocks are labeled by irreducible representations of $S_6$: even $(6)$, $(5,1)$, $(4,2)$, $(3,2,1)$, $(3,1^3)$,
$(2^3)$, $(2,1^4)$ with $m_\beta=1,1,3,2,1,3,1$, and odd $(4,2)$, $(4,1^2)$, $(3,2,1)$, $(3,1^3)$, $(2^3)$, $(2,1^4)$ with
$m_\beta=2,1,2,2,1,1$.

The certificate implies the inequality at once. By Cholesky factorization we can write $G^\beta=\mathcal L_\beta \mathcal L_\beta^T$ with
$\mathcal L_\beta$ real. Block $\beta$ then contributes
$\sum_{\pi\in S_6}\sum_{c=1}^{m_\beta}\big(\sum_{a=1}^{m_\beta}(\mathcal L_\beta)_{ac}h^\beta_a(z\circ\pi)\big)^2$, a sum of squares of real
polynomials, and so $P_c\ge0$. The seeds and Gram matrices are part of the data accompanying this paper. The certificate has
$\sum_{\beta=1}^{13}m_\beta=21$ seeds, and with the $720$ permutations it is a sum of at most $21\times720$ squares of polynomials of weight $-2$ in every gluon. We have not been able to compress it into a form as transparent as Eq.~\eqref{eq:sos}.

The proof of Eq.~\eqref{eq:ceilcert} follows that of Eq.~\eqref{eq:sos}. Positive definiteness of every $G^\beta$ is checked by
an exact $LDL^T$ factorization over $\mathbb Q$, in which every pivot is a positive rational. For the identity, we substitute
$x_i=(z_i+w_i)/2$ and $y_i=(z_i-w_i)/(2i)$ with independent $z_i$ and $w_i$. Then $d_{ij}\to z_{ij}w_{ij}$ and
$\hat B_e\to(-2i)^{-1}\hat B'_e$, with $\hat B'_e$ the integer minor of the rows $(1,z_q,w_q,z_qw_q)$. Even generators thus
become integer polynomials, while odd ones acquire a factor $(-2i)^{-1}$, so an odd square acquires $(-2i)^{-2}=-\frac14$. On
the left, $|V|^2L\to V(z)V(w)\sum_{\sigma\in\mathcal O_6}\PT_\sigma(z)\PT_\sigma(w)$, and $|V|^2X_h\to V(z)V(w)X'$ with
$X'=\frac12\sum_{\sigma\in\mathcal O_6}\sum_{i=1}^{3}[\PT_\sigma(w)\PT_{\sigma\pi_i}(z)+\PT_\sigma(z)\PT_{\sigma\pi_i}(w)]$. By the
Mangano-Parke form, $X'$ equals ${\rm Re}\,X_h=X_h$ on $w=\bar z$. Multiplying by $4\mathcal D$, with $\mathcal D$ the common denominator of
the $G^\beta$, turns Eq.~\eqref{eq:ceilcert} into an identity between polynomials with integer coefficients in
$(z,w)\in\mathbb C^{12}$. Every generator has weight $-2$ per gluon in $z$ and in $w$. Every term therefore has weight $-4$, the
weight of the left side, and permuting the arguments does not change a uniform weight. As in the proof of Eq.~\eqref{eq:sos},
it therefore suffices to prove the identity on the slice $z_{1,2,3}=w_{1,2,3}=(0,1,-1)$. There the left side has degree at
most $3+1=4$ in each of $z_4,z_5,z_6,w_4,w_5,w_6$. Each generator has degree at most two, because a factor $z_{ij}w_{ij}$ and
a row of a minor are both linear in each variable, so each square has degree at most four. Exact evaluation on a product of
six five-point sets proves the identity (App.~\ref{app:certificate}).

\subsection{Attainment and the equality case}
\label{sec:attainment}

A M\"obius map multiplies every $\PT_\sigma$ by the same factor, and relabeling the gluons permutes the $\PT_\sigma$ and the
pairs $(\sigma,\sigma\pi_i)$ among themselves. $X_h/L$ is therefore invariant under both, and it is enough to evaluate it at
one octahedron. We do this by hand. Let gluons 1 and 6 move along $\pm\hat z$, gluons 2 and 4 along $\pm\hat x$ and gluons 3
and 5 along $\pm\hat y$, so that $z=(0,1,i,-1,-i,\infty)$. Since one direction lies at $z=\infty$, we use homogeneous
coordinates $\zeta_q=(\zeta^1_q,\zeta^2_q)$, with $z_q=\zeta^1_q/\zeta^2_q$ (upper indices label components) and
$\ang{\zeta_i\zeta_j}=\zeta^1_i\zeta^2_j-\zeta^2_i\zeta^1_j$. When all $z_q$ are finite,
$z_i-z_j=\ang{\zeta_i\zeta_j}/(\zeta^2_i\zeta^2_j)$ gives
$\PT_\sigma=\prod_{q=1}^{6}(\zeta^2_q)^2\big/\prod_{m=1}^{6}\ang{\zeta_{\sigma_m}\zeta_{\sigma_{m+1}}}$, with $\sigma_7=\sigma_1$. The first
factor is the same for every $\sigma$ and cancels in $X_h/L$. In this subsection we therefore write $\PT_\sigma$ for
$1/\prod_{m=1}^{6}\ang{\zeta_{\sigma_m}\zeta_{\sigma_{m+1}}}$. With it $X_h/L$ does not change when a $\zeta_q$ is rescaled or when all
of them are transformed by the same matrix of ${\rm SL}(2,\mathbb C)$, so it depends only on the six directions, also when one of
them lies at $z=\infty$. We take $\zeta_q=(z_q,1)$ for $q=1,\dots,5$ and $\zeta_6=(1,0)$, so that $\ang{\zeta_i\zeta_j}=z_i-z_j$ for
$i,j\le5$ and $\ang{\zeta_i\zeta_6}=-1$.

The brackets of gluon 1 or 6 have modulus 1, those of two neighbors on the equator, such as $\ang{\zeta_2\zeta_3}=1-i$, modulus
$\sqrt2$, and those of two opposite gluons on the equator, $\ang{\zeta_2\zeta_4}=2$ and $\ang{\zeta_3\zeta_5}=2i$, modulus 2. Let
$\ell(\sigma)$ be the number of back-to-back pairs, $(1,6)$, $(2,4)$ and $(3,5)$, that are adjacent in $\sigma$. If gluons 1
and 6 are adjacent in $\sigma$, they take part in three of its six adjacencies, and the other three join gluons on the equator, $\ell(\sigma)-1$ of them opposite ones. Otherwise they take part in four, and the other two join gluons on the equator,
$\ell(\sigma)$ of them opposite ones. In both cases $|\PT_\sigma|^2=2^{-2-\ell(\sigma)}$. A given set of $j$ back-to-back pairs is
adjacent in $2^j(5-j)!$ of the 120 orderings, and inclusion and exclusion give 32, 48, 24 and 16 orderings with $\ell=0$, 1, 2
and 3. Hence $L=\frac14\big(32+\frac{48}2+\frac{24}4+\frac{16}8\big)=16$.

For $X_h$ we use the 48 symmetries of the octahedron, which relabel the gluons while keeping the back-to-back pairs $(1,6)$,
$(2,4)$ and $(3,5)$ together. A rotation acts on the $\zeta_q$ by a matrix
of ${\rm SU}(2)$ and maps each $\zeta_q$ to a multiple $c_q\zeta_{q'}$, where $q'$ is the gluon that moves along the rotated direction of
gluon $q$. It therefore multiplies every $\PT_\sigma$ by the same factor $\prod_{q=1}^{6}c_q^2$, which has modulus 1 because
$|c_q|=|\zeta_q|/|\zeta_{q'}|$. The reflection $y\to-y$ maps $z$ to $\bar z$. Since $\bar\zeta_3=\zeta_5$, $\bar\zeta_5=\zeta_3$ and the other
$\zeta_q$ are real, it maps $\PT_\sigma$ to $\overline{\PT_\sigma}$, and every other reflection is this one followed by a rotation. Each
term $\overline{\PT_\sigma}\PT_{\sigma\pi_i}$ of Eq.~\eqref{eq:Xh} is therefore unchanged by the rotations and conjugated by the
reflections. A symmetry maps the octahedron to itself with the gluons relabeled, which replaces $\sigma$ by the relabeled
ordering, so the real part of $\sum_{i=1}^{3}\overline{\PT_\sigma}\PT_{\sigma\pi_i}$ is the same for all orderings that a symmetry
relates. The symmetries split the 120 orderings into five classes, with 8, 24, 48, 24 and 16 orderings. There is one class for
each of $\ell=1$, 2 and 3, and two for $\ell=0$: the eight orderings in which any three consecutive gluons move along perpendicular
directions, and the 24 others. Table~\ref{tab:octahedron} lists one ordering of each class with its three partners. Summing over
the classes, $16X_h=8\cdot6+24\cdot6-48\cdot1+24\cdot0+16\cdot3=192$, so $X_h=12$ and $X_h/L=\frac34$. For SU(3) this means
$r_{\rm MHV}=\frac89\big(1+\frac29\cdot\frac34\big)=\frac{28}{27}$. As expected, every seed of the certificate vanishes at all 720
labelings of the octahedron.

The table also shows where the value $\frac34$ comes from. An ordering $\sigma$ and its partner $\sigma\pi_i$ leave one pairing $M$
of the six gluons whose pairs are adjacent in neither (Sec.~\ref{sec:reduction}). Every back-to-back pair is adjacent in
$\sigma$, adjacent in $\sigma\pi_i$, or in $M$, so that $|16\,\overline{\PT_\sigma}\PT_{\sigma\pi_i}|=2^{(\ell_M+1)/2}$ with $\ell_M$
back-to-back pairs in $M$. The terms of modulus 4, whose pairing consists of the three back-to-back pairs, give half of
$16X_h$. The terms of modulus 2, from the six pairings that contain one back-to-back pair, give the other half, and the terms
of modulus $\sqrt2$, from the eight pairings that contain none, cancel.

\begin{table}[t]
\caption{The five classes of orderings at the octahedron $z=(0,1,i,-1,-i,\infty)$, with
$\PT_\sigma=1/\prod_{m=1}^{6}\ang{\zeta_{\sigma_m}\zeta_{\sigma_{m+1}}}$, $\zeta_q=(z_q,1)$ for $q=1,\dots,5$ and $\zeta_6=(1,0)$. For one ordering $\sigma$ of each class the table lists the
number of orderings in the class, the number $\ell$ of back-to-back pairs adjacent in $\sigma$, the values $4\PT_\sigma$ and
$4\PT_{\sigma\pi_i}$, $i=1,2,3$, with $\pi_i$ as in Eq.~\eqref{eq:Xh}, and the real part of
$S_\sigma=16\sum_{i=1}^{3}\overline{\PT_\sigma}\PT_{\sigma\pi_i}$.}
\label{tab:octahedron}
\begin{ruledtabular}
\begin{tabular}{cccccc}
$\sigma$ & orderings & $\ell$ & $4\PT_\sigma$ & $4\PT_{\sigma\pi_i}$, $i=1,2,3$ & ${\rm Re}\,S_\sigma$\\
\hline
$(1,2,3,6,4,5)$ & 8 & 0 & $2$ & $1$, $1$, $1$ & $6$\\
$(1,2,3,4,6,5)$ & 24 & 0 & $2i$ & $2i$, $\frac{1+i}2$, $\frac{1+i}2$ & $6$\\
$(1,2,3,4,5,6)$ & 48 & 1 & $-1-i$ & $-1+i$, $1$, $-1+i$ & $-1$\\
$(1,2,3,5,4,6)$ & 24 & 2 & $1$ & $-1+i$, $2$, $-1-i$ & $0$\\
$(1,2,4,3,5,6)$ & 16 & 3 & $\frac{1+i}2$ & $2i$, $2i$, $2i$ & $3$\\
\end{tabular}
\end{ruledtabular}
\end{table}

The converse needs more work. If $X_h=\frac34L$, then $P_c=0$ and every block of Eq.~\eqref{eq:ceilcert} vanishes. Since the
$G^\beta$ are positive definite, $h^\beta_a(z\circ\pi)=0$ for every $\beta$, $a$ and $\pi$. We use only the even seeds and their
permutations, which span 95 dimensions. We fix the frame by a M\"obius map that sends $(z_1,z_2,z_3)$ to $(0,1,\infty)$, so
that the other three celestial coordinates are finite and distinct. In the homogeneous coordinates introduced above, an even
generator takes the form
$\prod_{1\le i<j\le6}\ang{\zeta_i\zeta_j}^{m_{ij}}\overline{\ang{\zeta_i\zeta_j}}^{\,m_{ij}}/\prod_{q=1}^6|\zeta^2_q|^4$. Its numerator is
${\rm SL}(2,\mathbb C)$ invariant and of degree two in each $\zeta_q$, so whether it vanishes depends only on the points of the
sphere. With $\zeta_q=(z_q,1)$ for $q\ne3$ and $\zeta_3=(1,0)$, every factor involving gluon 3 becomes $1$. The 95 even
polynomials thus become polynomials $F_1,\dots,F_{95}$ in $x=(z_4,z_5,z_6,w_4,w_5,w_6)$. An equality configuration then gives
a point, with $w=\bar z$, of
\begin{equation}
\mathcal V=\{x\in\mathbb C^6:\ F_k(x)=0\ \text{for all }k,\ \Delta_z(x)\Delta_w(x)\ne0\},
\end{equation}
where $\Delta_z=\prod(z_i-z_j)$ over the pairs $i<j$ of finite celestial coordinates with $j\ge4$, and $\Delta_w$ is its
analog in $w$.

The 24 rotations of the octahedron are the only M\"obius maps that preserve it, and only the identity fixes three of its
vertices. The $720$ labelings of the octahedron therefore fall into $720/24=30$ M\"obius classes. Each class has exactly one
representative with $(z_1,z_2,z_3)=(0,1,\infty)$, and these 30 points lie in $\mathcal V$. The equality statement follows once
we show that $\mathcal V$ has no other points. We do this with a certificate that consists only of exact polynomial
identities and a count of monomials, so that it does not rely on the correctness of any Gr\"obner-basis software:
\begin{enumerate}
\item a list $\mathcal F^{(0)}$ of 131 polynomials and a polynomial matrix $M^{(0)}$ with $\mathcal F^{(0)}=M^{(0)}F$, so every
$\mathcal F^{(0)}_i$ lies in the ideal generated by the $F_k$;
\item a list $\mathcal F^{(1)}$ of 57 polynomials with explicit quotients $q_{ij}$ such that
$\Delta_z\,\mathcal F^{(1)}_i=\sum_{j=1}^{131}q_{ij}\mathcal F^{(0)}_j$, so each $\mathcal F^{(1)}_i$ vanishes wherever all $F_k$ vanish and $\Delta_z\ne0$;
\item a list $\mathcal F^{(2)}$ of 29 polynomials with $\Delta_w\,\mathcal F^{(2)}_i=\sum_{j=1}^{57}q'_{ij}\mathcal F^{(1)}_j$, so each $\mathcal F^{(2)}_i$ vanishes
on $\mathcal V$;
\item in degree-reverse-lexicographic order, exactly 30 monomials are divisible by none of the leading monomials of
$\mathcal F^{(2)}$.
\end{enumerate}
By the division algorithm~\cite{Cox:2015ode}, the 30 monomials of the last item span the quotient ring $\mathbb C[x]/\ang{\mathcal F^{(2)}}$,
whether or not $\mathcal F^{(2)}$ is a Gr\"obner basis. Moreover, $k$ distinct common zeros of $\mathcal F^{(2)}$ define $k$ linearly
independent evaluation functionals on that quotient. Hence $\mathcal F^{(2)}$ has at most 30 common zeros, $\mathcal V$ has at most 30
points, and these are the 30 octahedral classes. Every configuration on the ceiling is therefore a M\"obius image of a
labeled octahedron, as stated after Eq.~\eqref{eq:band}. Both saturation steps are needed. The common zeros of the $F_k$
alone, or after only one of the two steps, include positive-dimensional components inside $\{\Delta_z\Delta_w=0\}$.

\subsection{How the certificate was found}

None of the following is needed for the proof, but it explains why the certificate has its shape. Each square in
Eq.~\eqref{eq:ceilcert} must vanish wherever $P_c$ does. Numerically, $P_c$ vanishes at the octahedra. Every seed must
therefore lie in the space of generator combinations that vanish at the 15 octahedral labelings that are distinct up to
symmetry. This space has dimension 105 for the even and 90 for the odd generators, and under $S_6$ it decomposes as
\begin{equation}
\begin{gathered}
(6)^2\oplus(5,1)\oplus(4,2)^4\oplus(3,2,1)^2\\
\oplus\,(3,1^3)\oplus(2^3)^3\oplus(2,1^4)\quad\text{(even)},\\
(4,2)^2\oplus(4,1^2)\oplus(3,2,1)^2\\
\oplus\,(3,1^3)^2\oplus(2^3)\oplus(2,1^4)\quad\text{(odd)}.
\end{gathered}
\label{eq:isotypic}
\end{equation}
By Schur's lemma an $S_6$-invariant quadratic form on an isotypic component, made of $m$ copies of one irreducible representation, is an $m\times m$
symmetric matrix, provided the copies are aligned~\cite{gatermann2004symmetry}. Choosing all seeds in the images of one Young symmetrizer
per representation~\cite{Fulton:2004uyc} achieves this. The ansatz then has $25+12=37$ unknowns. $P_c$ also vanishes whenever
three celestial coordinates coincide, because no cyclic ordering makes all three pairs of a triple adjacent, so every
$V\PT_\sigma$ retains a vanishing factor. Imposing this condition on the squares removes one copy of $(6)$ and one of
$(4,2)$. This leaves 95 even functions and 31 unknowns, subject to 12 independent linear conditions from matching $P_c$. We solve
these conditions exactly, which leaves 19 free parameters, and the resulting semidefinite program~\cite{parrilo2003semidefinite} in them is
strictly feasible. An interior point rounded to six significant digits in the free parameters, with the other 12 unknowns
then fixed exactly by the linear conditions, gives exactly positive-definite rational
blocks~\cite{peyrl2008computing,kaltofen2008exact,magron2021exact}, with a common denominator of about $10^{82}$. For the floor,
the Gram matrices had rank five and Schur's lemma fixed the certificate up to normalization. The ceiling certificate, by
contrast, has full rank on its face. The value $3/4$ and the octahedron nevertheless have a structure, to which we now turn.

\subsection{The structure of the bounds}
\label{sec:structure}

The certificates prove the two bounds, but they do not say where the values $0$ and $\frac34$ of $X_h/L$ come from, or why
the octahedron is special. Three exact observations go some way toward an answer. None of them is needed for the proofs.

The first concerns the color space. The KK subspace at six points is the sum of the representations $(4,2)$, $(2^3)$ and
$(3,1^3)$ of $S_6$, which are orthogonal to each other, and $\Gamma_1/L$ takes the values $12/7$, $4$ and $-4$ on them
(Table~\ref{tab:spectra}). Let $\alpha$, $\beta$ and $\gamma$ be the fractions of $L$ that the components of a KK vector in
these three representations carry, so that $\alpha+\beta+\gamma=1$. By the Mangano-Parke form,
\begin{equation}
\frac{X_h}{L}=\frac67\,\alpha+2\beta-2\gamma .
\label{eq:weights}
\end{equation}
The floor and the ceiling are therefore linear inequalities among the weights, $7\gamma\le3\alpha+7\beta$ and
$77\gamma\ge3\alpha+35\beta$. The representation $(3,1^3)$ is carried by the KK vectors whose SU(2) color factor $\mathcal E$
vanishes, the most destructive interference of Sec.~\ref{sec:kkderivation}, and the floor limits its share. By
Eq.~\eqref{eq:su2}, $|\mathcal E|^2=3L+\frac32X_h$, so the two bounds also read
\begin{equation}
3L\le|\mathcal E|^2\le\tfrac{33}{8}L .
\label{eq:su2band}
\end{equation}
The SU(2) color sum $2^4|\mathcal E|^2$ of a six-gluon MHV amplitude thus lies between its baseline value
$2^4\cdot3L$ and $11/8$ times this value. At the regular
octahedron, exact arithmetic gives $(\alpha,\beta,\gamma)=(105,101,50)/256$, and Eq.~\eqref{eq:weights} gives
$X_h/L=192/256=\frac34$, the value found by hand in Sec.~\ref{sec:attainment}.

The second observation concerns symmetry. A deformation of the octahedron moves each of its six directions by a small
tangent vector, and these vectors form a twelve-dimensional space, in which we measure lengths by the angles through which the
directions move. Rotations and boosts of the whole event span six of these dimensions and leave $r_{\rm MHV}$ unchanged. The
other six consist of three shears and three bendings. In a shear two axes turn toward each other in their common plane, for
example $\pm\hat x$ toward $\pm\hat y$ and $\pm\hat y$ toward $\pm\hat x$, so that every axis stays a line but two of them stop
being perpendicular. In a bending the two gluons of each of two axes move the same way, for example $\pm\hat x$ toward $+\hat z$
and $\pm\hat y$ toward $-\hat z$, so that they stop being back to back, in a way that no boost undoes. These four kinds of
deformation are orthogonal to each other. The 24 rotations of the octahedron are Lorentz transformations that permute its six
directions, and $r_{\rm MHV}$ is invariant under both, so each of them maps a deformation to another one with the same
$r_{\rm MHV}$. The shears and the bendings each carry the three-dimensional representation of these rotations in which a
rotation by $90^\circ$ has trace $-1$, and neither contains an invariant direction. The gradient of $r_{\rm MHV}$, which is
invariant, therefore vanishes at the octahedron, as it does for every Lorentz- and relabeling-invariant function. This is an
instance of the principle of symmetric criticality~\cite{Palais:1979rca}. The second derivatives are restricted as well.
Since $r_{\rm MHV}$ is constant along rotations and boosts, its first derivative along a rotation or a boost vanishes at every
configuration. Differentiating this once more at the octahedron, where all first derivatives vanish, shows that the Hessian of
$X_h/L$ there vanishes whenever one of its two arguments is a rotation or a boost. Parity, which reverses every direction and also leaves $r_{\rm MHV}$ unchanged, maps each shear to itself
and each bending to its negative, so the Hessian does not couple the two kinds. By Schur's lemma it is therefore a multiple
$\mu_s$ of the identity on the shears and a multiple $\mu_b$ on the bendings, with respect to the angles. We find the
two numbers at the end of this section.

The third observation concerns the radiation of one gluon off the others. We fix the directions of gluons $1,\dots,5$ and
let gluon 6 move. By the eikonal insertion~\eqref{eq:insert} with $p=6$, the color-dressed Parke-Taylor factor is that of
the other five gluons, dressed with the color-coherent eikonal current of gluon 6, for any momentum of gluon 6 and not only
in the soft limit. Summing over colors with complex conjugation, as in Eq.~\eqref{eq:collinear}, and using color
conservation~\eqref{eq:colourops}, we find
\begin{equation}
r_{\rm MHV}=\frac{-\sum_{1\le j<l\le5}\ang{\mathbf T_j\cdot\mathbf T_l}\,w_{jl}}{N^6\sum_{1\le j<l\le5}L_{jl}\,w_{jl}},\qquad
w_{jl}=\frac{|s_{jl}|}{|s_{j6}|\,|s_{l6}|},
\label{eq:antenna}
\end{equation}
where $\ang{\mathbf T_j\cdot\mathbf T_l}=\sum_{c=1}^{N^2-1}\ang{\overline{\mathbf T^c_j\mathcal P_5},\mathbf T^c_l\mathcal P_5}$
are the color correlators of the dressed Parke-Taylor factor $\mathcal P_5$ of gluons $1,\dots,5$, the conjugated analogs of
Eq.~\eqref{eq:correlated}, and $L_{jl}=\sum_{\sigma\in\mathcal O_5:\,j,l\ \text{adjacent}}|\PT_\sigma|^2$. The correlators are
real and symmetric in $j$ and $l$: they are the expectation values
$\sum_{a_1,\dots,a_5=0}^{N^2-1}\overline{\mathcal P_5^{a}}\,(\mathbf T_j\cdot\mathbf T_l\,\mathcal P_5)^{a}$ of the operator
$\mathbf T_j\cdot\mathbf T_l$, which is real and symmetric because the adjoint generators are imaginary and antisymmetric. Color
conservation gives $\sum_{l=1}^{5}\ang{\mathbf T_j\cdot\mathbf T_l}=0$ for every $j$, and the same holds for the planar
coefficients, with $-L_{jl}$ for $j\ne l$ and $\sum_{l=1,\,l\ne j}^{5}L_{jl}$ on the diagonal. These two properties turn the double
sums over $j$ and $l$ into the sums over pairs in Eq.~\eqref{eq:antenna}. The numerator is the
coherent radiation pattern of a gluon off a five-gluon antenna, a sum of eikonal dipole factors $w_{jl}$ weighted with color
correlators, as in soft-gluon emission~\cite{Bassetto:1983mvz,Catani:1996vz}. The denominator is its leading-color part, in
which only adjacent gluons radiate coherently. For MHV amplitudes Eq.~\eqref{eq:antenna} is exact at any energy of gluon 6,
and the floor says that the full-color radiation pattern never falls below $1-1/N^2$ times its leading-color part.

Equation~\eqref{eq:antenna} also shows why the bounds cannot be proved by adding one gluon at a time. The two color sums
are Hermitian forms in the eikonal factors $e_j(z_6)$, $j=1,\dots,5$, with coefficients from five-point data, and only the
differences $e_j-e_l$ enter. When gluon 6 becomes collinear with gluon $k$, $e_k(z_6)$ dominates, and by the collinear
limit~\eqref{eq:collinear} the subleading part $\Gamma_1$ of the forms vanishes on the unit vector of $k$. A semidefinite
Hermitian form that vanishes on vectors that span its space is zero. This part is not zero, so it is indefinite, and the
bounds hold only on the curve that the eikonal factors trace as gluon 6 moves, not for five-point forms in general. For random
five-point configurations and general vectors in place of $e_j(z_6)$, $\Gamma_1/L$ indeed takes negative values in every case we sampled, and values above
$\frac32$ in about one in twenty.
Positivity thus cannot come from a sum of squared moduli of holomorphic functions of $z_6$, which a semidefinite five-point
form would provide. It needs functions of both $z_6$ and $\bar z_6$, such as the parity-odd invariants of the
certificate~\eqref{eq:sos}.

The same formula gives $r_{\rm MHV}$ in closed form on a family of configurations through the octahedron. Let gluon 1 move
along $+\hat z$ and gluons $2,\dots,5$ along $\hat x$, $\hat y$, $-\hat x$ and $-\hat y$, five vertices of the octahedron, so
that $z_1,\dots,z_5=0,1,i,-1,-i$, and let gluon 6 have polar angle $\theta$ with respect to $\hat z$. Then, for every azimuth of
gluon 6 and every $N$,
\begin{equation}
\begin{aligned}
\frac{X_h}{L}&=\frac{24\cos^2\theta\,(1-\cos\theta)}{28-21\cos\theta+11\cos^2\theta-4\cos^3\theta},\\
\frac34-\frac{X_h}{L}&=\frac{21\,(1+\cos\theta)(4-7\cos\theta+4\cos^2\theta)}{4\,(28-21\cos\theta+11\cos^2\theta-4\cos^3\theta)}.
\end{aligned}
\label{eq:slice}
\end{equation}
On this family the floor is reached only at $\theta=\pi/2$ and $\theta=0$, the five-concyclic and the collinear
configurations. Since $\cos\theta=\varepsilon(p_2,p_3,p_4,p_6)/(2E_2E_3E_4E_6)$, with $E_i$ the energies, $X_h$ vanishes at
$\theta=\pi/2$ as the square of a parity-odd invariant, like the squares of Eq.~\eqref{eq:sosmom}, and at $\theta=0$ like the
invariant $s_{16}$. The ceiling is reached only at $\theta=\pi$, the octahedron.

Equation~\eqref{eq:slice} follows from Eq.~\eqref{eq:antenna}, symmetry and the collinear limit, up to one number. We write
the eikonal factors of gluon 6 as $e_j=(z_6-z_j)^{-1}$, so that $|e_j-e_l|^2=|t_6|^4w_{jl}$ by Eq.~\eqref{eq:dict2}, and express
$\Gamma_1$ through $r_{\rm MHV}$ with Eq.~\eqref{eq:partial}. Both six-point forms then become sums over the pairs of gluons
$1,\dots,5$, $\Gamma_1=\sum_{1\le j<l\le5}g_{jl}|e_j-e_l|^2$ and $L=\sum_{1\le j<l\le5}L_{jl}|e_j-e_l|^2$, with the real coefficients
$g_{jl}=-N^2[\ang{\mathbf T_j\cdot\mathbf T_l}/(N^6-N^4)+L_{jl}]$, which depend only on gluons $1,\dots,5$. The same sums give
both forms on the six-point vector $\PT_{\sigma\setminus6}\,(e_b-e_a)$ of Eq.~\eqref{eq:insertPT} for every vector $e\in\mathbb C^5$,
because Eq.~\eqref{eq:insert} and its proof in App.~\ref{app:insertion} use only that the coefficient of each ordering has this
form, and both forms are unchanged when the same constant is added to every $e_j$. Three facts fix the coefficients. First,
symmetry. Relabeling gluons $1,\dots,5$ in both the five-point factor and $e$ only permutes the pairs. The rotation $z\mapsto iz$
by $90^\circ$ about $\hat z$ maps the five directions onto themselves, with gluons $2,\dots,5$ permuted cyclically, and as a
M\"obius map it multiplies every $\PT_\sigma(z_1,\dots,z_5)$ by the same phase, which drops out of both forms. Complex conjugation
maps the six-point vector of $(z_1,\dots,z_5)$ and $e$ to that of $(\bar z_1,\dots,\bar z_5)$ and $\bar e$, which leaves both forms
unchanged, since their matrices are real, and $\bar z_1,\dots,\bar z_5$ are $z_1,\dots,z_5$ with gluons 3 and 5 exchanged. A form
$\sum_{1\le j<l\le5}c_{jl}|e_j-e_l|^2$ determines its coefficients, since its matrix has the entry $-c_{jl}$ in row $j$ and column
$l$. The coefficients $g_{jl}$ and $L_{jl}$ are therefore invariant under the cyclic permutation of gluons $2,\dots,5$ and under the
exchange of gluons 3 and 5, that is, under the eight symmetries of the square. Each takes one value on each of the three kinds of
pair: gluon 1 with a gluon of the square, two neighbors on the square, and two opposite gluons of the square. Second, the
collinear limits. As gluon 6 becomes collinear with gluon $k$, $(z_6-z_k)e_j\to\delta_{jk}$, and $\Gamma_1/L$, which does not change
when $e$ is multiplied by a number, tends to $\Gamma_1/L$ at the unit vector of gluon $k$, where
$\Gamma_1=\sum_{l=1,\,l\ne k}^{5}g_{kl}$ and $L=\sum_{l=1,\,l\ne k}^{5}L_{kl}>0$. By Eq.~\eqref{eq:collinear} the limit is zero,
because $r_{\rm MHV}=1-N^{-2}$ at five points. Hence $\sum_{l=1,\,l\ne k}^{5}g_{kl}=0$ for every $k$. At $k=1$ this gives $g_{1j}=0$ for $j=2,\dots,5$, and at $k=2$ it gives
$2g_{23}+g_{24}=0$. With $b\equiv g_{23}$, every pair of neighbors on the square has $g_{jl}=b$ and every pair of opposite gluons $g_{jl}=-2b$. Third, the planar
coefficients. With gluon 1 at $z=0$ and the others on the unit circle, $|\PT_\sigma|^2$ is the inverse product of
$|z_j-z_l|^2$ along the path that $\sigma$ traces through gluons $2,\dots,5$, and $|z_j-z_l|^2$ is 2 for neighbors and 4 for
opposite gluons. Of the 24 orderings, eight paths go around the square, with $|\PT_\sigma|^2=1/8$, eight cross it once, with
$1/16$, and eight cross it twice, with $1/32$. Each gluon of the square ends four paths of each kind, so the pairs of gluon 1
have $L_{jl}=4(\frac18+\frac1{16}+\frac1{32})=\frac78$. A pair of neighbors lies on six paths of the first kind, four of the
second and two of the third, so $L_{jl}=\frac68+\frac4{16}+\frac2{32}=\frac{17}{16}$, and a pair of opposite gluons lies on four
paths of the second kind and eight of the third, so $L_{jl}=\frac4{16}+\frac8{32}=\frac12$. With $\sum_\square$ over the four pairs
of neighbors and $\sum_\times$ over the two pairs of opposite gluons,
\begin{equation}
\begin{aligned}
\Gamma_1&=b\Big(\sum_\square|e_j-e_l|^2-2\sum_\times|e_j-e_l|^2\Big),\\
L&=\frac78\sum_{j=2}^{5}|e_1-e_j|^2+\frac{17}{16}\sum_\square|e_j-e_l|^2\\
&\quad+\frac12\sum_\times|e_j-e_l|^2 .
\end{aligned}
\label{eq:pyramidforms}
\end{equation}
The vector of eikonal factors is simple in the discrete Fourier modes of the square,
$\psi_m=(0,1,i^m,i^{2m},i^{3m})$ with angular momentum $m=1,2,3$ about $\hat z$, and the unit vector $\delta_1=(1,0,0,0,0)$ of gluon
1. With $w=z_6$, the gluons of the square have $z_j^4=1$, so $e_j=(w^3+w^2z_j+wz_j^2+z_j^3)/(w^4-1)$, while $e_1=1/w$. After
subtracting $w^3/(w^4-1)$ from every $e_j$ and multiplying by $w(w^4-1)$, neither of which changes $\Gamma_1/L$, the vector is
$w^3\psi_1+w^2\psi_2+w\psi_3-\delta_1$. Both forms in Eq.~\eqref{eq:pyramidforms} are unchanged when gluons $2,\dots,5$ are
permuted cyclically, so modes with different angular momentum are orthogonal with respect to them. For the mode $\psi_m$,
$|e_j-e_l|^2$ is 2, 4 and 2 for neighbors and 4, 0 and 4 for opposite gluons, for $m=1$, 2 and 3, and 1 for the pairs of gluon 1,
while $\delta_1$ contributes only through the pairs of gluon 1. Equation~\eqref{eq:pyramidforms} therefore gives
$\Gamma_1(\psi_1)=\Gamma_1(\psi_3)=-8b$, $\Gamma_1(\psi_2)=16b$, $\Gamma_1(\delta_1)=0$, $L(\psi_1)=L(\psi_3)=16$, $L(\psi_2)=\frac{41}2$
and $L(\delta_1)=\frac72$, and with $\rho=|w|=\tan(\theta/2)$,
$\Gamma_1\propto-8b\rho^6+16b\rho^4-8b\rho^2=-8b\rho^2(\rho^2-1)^2$ and $L\propto16\rho^6+\frac{41}2\rho^4+16\rho^2+\frac72$, with the
same factor. The azimuth of gluon 6 has dropped out, and with $\rho^2=(1-\cos\theta)/(1+\cos\theta)$ the ratio is Eq.~\eqref{eq:slice} for $b=-3$. At
the octahedron, $\rho\to\infty$, it gives $X_h/L=\Gamma_1/(2L)=-b/4$, so the octahedral value $\frac34$ of
Eq.~\eqref{eq:band}, which Sec.~\ref{sec:attainment} obtains by hand, fixes $b=-3$. In fact the six-point vector of $\psi_1$ is the
Parke-Taylor vector used there, with $L=16$, as found here, and $X_h=12$, so that $\Gamma_1(\psi_1)=24$ directly. The zero at $\rho=1$, where gluons $2,\dots,6$ are concyclic, then comes out automatically, as the equality
locus of Sec.~\ref{sec:pairing} requires, and $\frac34$ is the value of $X_h/L$ on the modes with $m=\pm1$, the vector of the
antipode of gluon 1.

\begin{figure}[t]
\centering
\includegraphics[width=\columnwidth]{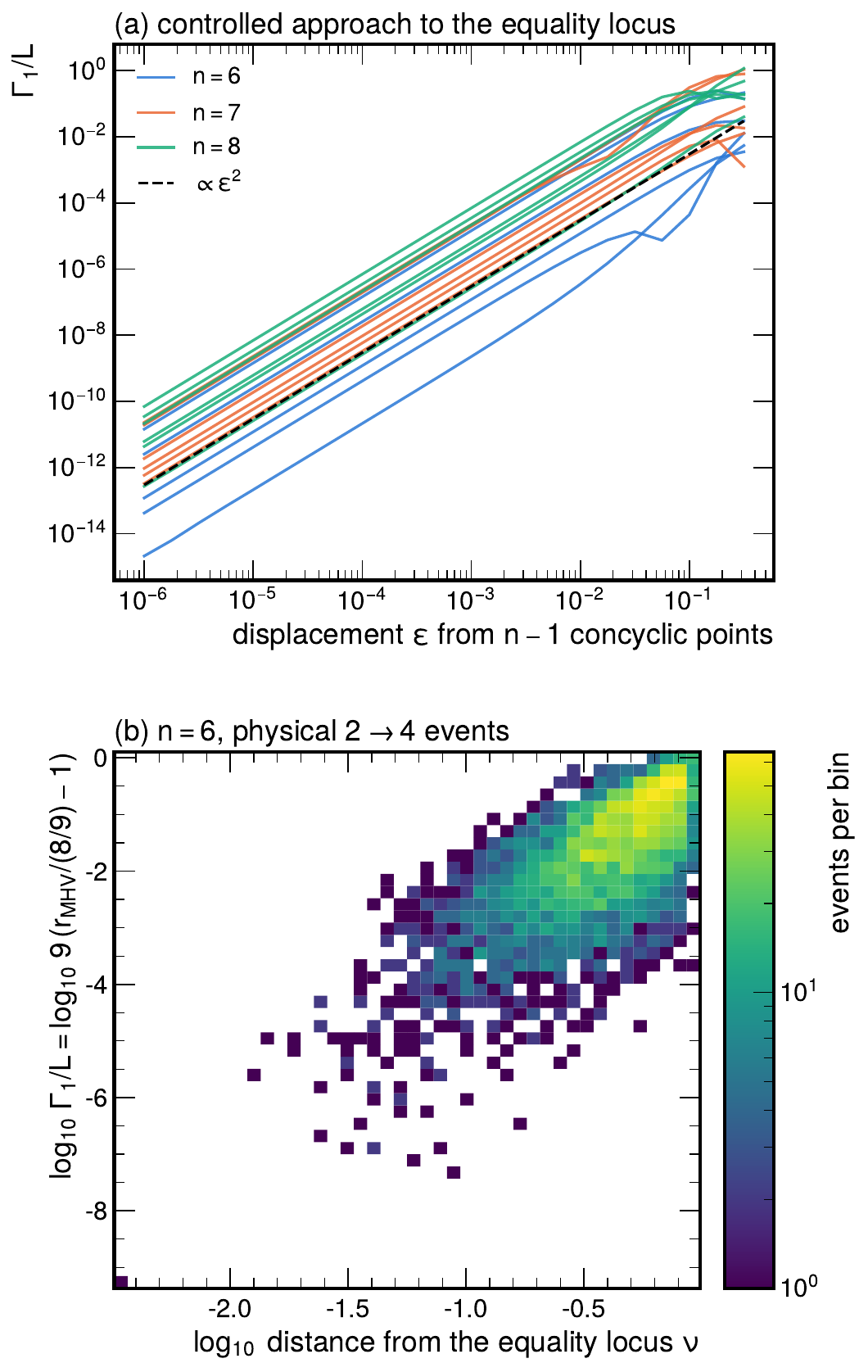}
\caption{The MHV floor near its equality locus. (a) Controlled approach: $n-1$ real celestial coordinates receive
imaginary parts $\epsilon\,\xi_i$, with Gaussian $\xi_i$ and $10^{-6}\le\epsilon\le10^{-1/2}$. For each of six random base
configurations at $n=6,7,8$, $\Gamma_1/L\propto\epsilon^2$ (double precision). (b) The first 4000 events of the fixed-energy
sample of App.~\ref{app:generator}: two-dimensional histogram of the excess above the floor against the Lorentz-invariant distance
$\nu=\min_i\max_k|{\rm Im}\,\chi_{ik}|/|\chi_{ik}|$ from the five-concyclic locus. For each gluon $i$ the $\chi_{ik}$ are the
cross ratios of three of the other five directions with each of the remaining two, so $\nu=0$ exactly when five directions
are concyclic.}
\label{fig:locus}
\end{figure}
A second family moves two gluons. Let gluons 1 and 2 move along $\pm\hat x$, gluons 3 and 4 along $\pm\hat y$ and gluons 5
and 6 along $\pm(\sin t,0,\cos t)$, so that one axis of the octahedron is tilted by an angle $t$ toward another and stays a line.
Then
\begin{equation}
\begin{aligned}
\frac{X_h}{L}&=\frac{24\cos^4t}{\cos^4t+7\cos^2t+24},\\
\frac34-\frac{X_h}{L}&=\frac{3\sin^2t\,(24+31\cos^2t)}{4\,(\cos^4t+7\cos^2t+24)} .
\end{aligned}
\label{eq:tilt}
\end{equation}
In celestial coordinates the family is $z=(1,-1,i,-i,u,-1/u)$ with $u=\tan(t/2)$ real. Up to sign, every $V\PT_\sigma$, with
$V=\prod_{1\le i<j\le6}(z_i-z_j)$ as in Eq.~\eqref{eq:sos}, is the product of the nine differences $z_j-z_l$ of gluons that are not adjacent in $\sigma$. Three of them contain gluon 6 and have the
form $-(1+z_ju)/u$, or $(1+u^2)/u$ for the pair of gluons 5 and 6, and the others that contain gluon 5 are linear in $u$. Hence
$u^3V\PT_\sigma$ is a polynomial in $u$ of degree at most six, and $u^6|V|^2X_h$ and $u^6|V|^2L$ are polynomials of degree at most twelve. Exact
evaluation at thirteen rational values of $u$ determines them: $u^6|V|^2X_h=3072\,(1-u^2)^4(1+u^2)^2$ and
$u^6|V|^2L=512\,(1+u^2)^2(8u^8+23u^6+34u^4+23u^2+8)$, whose ratio is Eq.~\eqref{eq:tilt}. The floor is reached only at
$t=\pi/2$, where the tilted axis meets the axis of gluons 1 and 2, two collinear limits at once, and the ceiling only at
$t=0$ and $t=\pi$, where the six directions form the octahedron.

The two families give the second derivatives at the octahedron. Let us consider a displacement of a single gluon by a unit angle. The 24
rotations preserve lengths and map each kind of deformation to itself, so the squared length of the component of a displacement
on each kind does not change when the displacement is rotated. They act transitively on the six directions, so this squared
length is the same for all gluons. On the tangent plane of one gluon it is a quadratic form that is invariant under the rotation
by $90^\circ$ about the axis of that gluon, and hence a multiple of the squared length of the displacement. It is therefore the
same for every gluon and every direction of motion. The twelve displacements of single gluons, two perpendicular ones for each
gluon, form an orthonormal basis, and summing the squared components over them gives three, the dimension, for each kind. Each component therefore has
squared length $\frac14$, and the Hessian of $X_h/L$ on the displacement is $\frac14(\mu_s+\mu_b)$. In
Eq.~\eqref{eq:slice}, gluon 6 moves away from the octahedron by the angle $\pi-\theta$, and
$X_h/L=\frac34-\frac{315}{512}(\pi-\theta)^2+O((\pi-\theta)^4)$, so that $\frac14(\mu_s+\mu_b)=-\frac{315}{256}$. In Eq.~\eqref{eq:tilt}, gluons 5 and 6 move by the angle $t$ in opposite
directions. This displacement has squared length 2, of which 1 belongs to the rotation about $\hat y$ and 1 to a shear, and
$X_h/L=\frac34-\frac{165}{128}t^2+O(t^4)$, so that $\mu_s=-\frac{165}{64}$. Hence $\mu_b=-\frac{75}{32}$. Both are
negative, and the octahedron is a strict local maximum, up to Lorentz transformations. None of this proves the ceiling away from
the two families, which rests on the certificate~\eqref{eq:ceilcert}, but it shows where the value $\frac34$ and the octahedron
come from.

\subsection{Consequences for event generation}
\label{sec:efficiency}

In leading-color event generation with full-color reweighting~\cite{Frederix:2024uvy,Frederix:2026ejl}, each event unweighted at leading
color is accepted with probability $r/r_{\max}$. The procedure is correct only if $r_{\max}\ge\sup r$. In current practice
$r_{\max}$ is taken to be the largest reweighting factor found in a sample~\cite{Frederix:2024uvy,Frederix:2026ejl}. The results of this paper
can provide a safe $r_{\max}$ in advance. For any six-gluon amplitude, the largest eigenvalue of $C_N/N^6$ on the KK subspace,
$104/81$ for SU(3) (Table~\ref{tab:spectra}), is an upper bound. For MHV events unweighted
separately, the ceiling~\eqref{eq:band} gives $r_{\max}=28/27$, which is both safe and attained. Together with the floor, the acceptance rate
$r/r_{\max}$ of these events is then at least $(8/9)/(104/81)=9/13$ with the KK bound alone, and at least
$(8/9)/(28/27)=6/7$ with the ceiling. Our two event samples (App.~\ref{app:generator}) show what this means in practice. In
the LHC-like sample 68\% of the events are MHV, and their reweighting factors lie in $[0.8889,1.0313]$. With the safe
$r_{\max}=28/27=1.0370$ they are accepted at an average rate of $0.861$, against $0.866$ with the largest value found in the
sample, so the guarantee costs about half a percent of the events. In the fixed-energy sample the two rates are $0.867$ and
$0.871$. The ceiling is not approached closely in either sample, since the octahedral events, with all four outgoing gluons at rapidity
zero and at right angles to each other, form a set of measure zero. For NMHV amplitudes no ceiling below $104/81$ is known,
so a safe $r_{\max}$ for all helicities unweighted together is still $104/81$. Over all helicities $r$ reaches $1.0313$ and $1.0324$
in the two samples, and using $104/81$ instead lowers the acceptance rate by about 20\%, from $0.865$ to $0.695$ in the
LHC-like sample.

\section{Beyond six points}
\label{sec:beyond}

Equation~\eqref{eq:partial} tells us what would be needed for a floor at any multiplicity. We conjecture that for MHV
amplitudes $r_{\rm MHV}\ge1-N^{-2}$ for all $n$ and $N$. It would follow if every partial genus sum satisfied $\Gamma_k\ge0$, but
this stronger statement fails at ten points: near planar events the partial sum $\Gamma_3=-H_4$ takes negative values, while
$r_{\rm MHV}$ stays above the floor there. Equality whenever $n-1$ of the gluon directions are concyclic is already proved, by
the pairing identity~\eqref{eq:polarized}.

We have tested this all-$n$ floor at seven and eight points, where one and two partial sums enter, respectively. Over random
complex kinematics the smallest value of $\Gamma_1/L$ at seven points is $2.8\times10^{-4}$. At eight points $\Gamma_1/L$ and $\Gamma_2/L$ stay above $5.7\times10^{-4}$ and $3.3\times10^{-6}$. Adversarial minimization does no better than zero, to
$10^{-16}$, and finds its minima either on the equality locus or where two gluons become collinear. Near the locus the
behavior is clean. Along controlled approaches $\Gamma_1$ vanishes exactly quadratically at $n=6,7,8$
[Fig.~\ref{fig:locus}(a)], as it does at a non-degenerate minimum. At six points the vanishing must be at least quadratic. By
the floor, $\Gamma_1=2X_h$ is a smooth non-negative function of the real and imaginary parts of the celestial coordinates, so
its zeros are critical points. Positivity is not a property of the color algebra alone. On generic vectors that satisfy the
KK relations the same forms are indefinite. On random such vectors $\Gamma_k/L$ reaches values between $-0.6$ and $-1.2$,
and at the bottom of the KK spectrum (Table~\ref{tab:spectra}) $\Gamma_1/L=-4$ at six and seven points. It is the
Parke-Taylor structure of MHV amplitudes that keeps them positive.

The obvious strategy at seven points is to repeat the six-point argument, and we have tried it. The target $P_7=|V|^2\Gamma_1$
has weight $-4$ in each gluon, so the natural ansatz is a sum of squares of invariants of weight $-2$. These are either
parity-odd, an $\varepsilon$-invariant times a polynomial in the $s_{ij}$ (3255 generators spanning 630 dimensions), or
parity-even, a product of two $\varepsilon$-invariants times such a polynomial (3605 generators spanning 406 dimensions). Each
square in a certificate must vanish where $P_7$ does, namely when six of the seven directions are concyclic. This leaves
exactly 105 odd and 21 even directions. $P_7$ does lie in the span of their products, but the semidefinite program, solved
with Clarabel~\cite{goulart2026clarabel} through CVXPY~\cite{diamond2016cvxpy}, finds no positive semidefinite Gram matrix. The best achievable
smallest eigenvalue is $t^*=-3.8\times10^{-3}$. This numerical result is strong evidence, but not a proof, that no such
certificate exists. Feeding in the six-point result inductively, as
$\sum_{i=1}^{7}\sum_{m\in\mathcal B}c_{i,m}P_6^{(i)}\,m(s)$ with $c\ge0$, where $P_6^{(i)}$ is the six-point
target of the gluons other than $i$ and $\mathcal B$ is the set of the 105
admissible monomials $m$, brings this to $t^*=-2.8\times10^{-4}$. Every inductive coefficient is then strictly positive, but
the eigenvalue does not reach zero. The obstruction sits entirely in the parity-odd block. Weight parity rules out a multiplier of weight $-2$, so the next step would be one of weight $-4$. We suspect that more
than a degree lift will be needed, since the six-point certificate rests on structure that is special to six points.

\section{Conclusions}
\label{sec:conclusions}

The ratio of full-color to leading-color squared amplitudes is usually treated as a number to be computed event by event.
We have seen that it is far more constrained than that. For MHV amplitudes it equals $1-1/N^2$ whenever $n-1$ of the gluon
momenta span a three-dimensional subspace, at any multiplicity. For physical scattering this means planar events. At six
points it never falls below that value, and in physical events the floor is approached only near planarity or in collinear
limits. It also never exceeds $(1-1/N^2)(1+3/(2N^2))$. This ceiling is reached only by the octahedral events, in which the
six gluons move along the coordinate axes of some Lorentz frame. For all helicities, $r$ has an exact rational spectrum on the KK
subspace up to seven gluons.

The six-point proof writes the subleading-color term as an explicit sum of squares of Mandelstam and parity-odd invariants,
whose structure reflects the outer automorphism of $S_6$. The ceiling has a certificate of the same kind, larger and
without a closed form. Both bounds have a simple meaning in color space. The subleading term is fixed by how the amplitude is
shared among the three representations of the permutation group in the KK subspace, which also proves the Mangano-Parke form
by hand, and the bounds limit the share of the destructive one. In SU(2) language they say that the color sum never falls below
its uncorrected value and exceeds it by at most three eighths. The octahedron is a critical point of $r_{\rm MHV}$ by symmetry alone, and a strict local
maximum. Seen from one gluon, the other five form a coherent antenna, and the radiation pattern of the sixth gluon gives
$r_{\rm MHV}$ in closed form along a family of configurations through the octahedron. The same picture shows why the bounds
cannot be proved by adding one gluon at a time.

If six-gluon MHV events are unweighted separately from the other helicities, the two bounds together fix a safe maximum
reweighting factor in advance, and they guarantee that
the full-color reweighting accepts at least $6/7$ of them. In realistic samples the guarantee costs about half a percent of
the events. For NMHV events only the Kleiss-Kuijf bound $104/81$ is proved. For higher multiplicities the same floor would follow
from the positivity of partial genus sums. This positivity holds in every test we could devise at seven and eight points, but
not at ten points, so we conjecture the floor for $r_{\rm MHV}$ itself. At
six points, for two incoming gluons, the BCJ relations appear to enforce the floor for every helicity. In four dimensions the
helicity sectors decouple exactly, and the BCJ floor becomes one inequality between the two conjugate pairs of NMHV solutions of the
scattering equations.

Several questions remain open. The ceiling still lacks a structural proof away from the two families through the octahedron. One route is a
certificate for the linear inequality $77\gamma\ge3\alpha+35\beta$ between the weights of the three representations,
organized around the octahedral corner. A seven-point certificate, if one exists, needs at least a lift in degree and probably
a new organizing principle. The BCJ floor still lacks a proof. In four dimensions it is now a single inequality for the NMHV
sector, and the real solutions of the scattering equations explain in part why it needs two incoming gluons. Physical NMHV
amplitudes do fall below $8/9$ at seven points. How close they can come to the Kleiss-Kuijf bound $40/81$ will be the subject
of a later paper. Finally, the floor, the ceiling, the planar value and the
helicity blindness of $r_{\rm MHV}$ hold event by event, so they give tests of full-color surrogates that need no labels. We
will study them separately.

\begin{acknowledgments}
The author is supported by the IIT Kanpur faculty initiation grant (IITK/PHY/2023499), by the Advanced Research Grant of the Anusandhan
National Research Foundation (ANRF/ARG/2025/005801/PS), and by the ANRF MISSION AI for Science and Engineering Grant
(ANRF/AISE/2025/000373/AISSAI). 

The author acknowledges the use of the Claude Opus 5.5 model for generating the cross-check scripts for numerical verification and for partly designing the certificate-based derivation. The main proofs are the author's own and were worked out by hand, and the author wrote the manuscript.
\end{acknowledgments}

\section*{Data and code availability} The exact generator, the verification scripts (including the exact-arithmetic proofs
of Eqs.~\eqref{eq:sos} and \eqref{eq:band}, with the seeds and Gram matrices of the ceiling certificate~\eqref{eq:ceilcert}
and the polynomial lists of its equality case, the evaluations behind Eq.~\eqref{eq:tilt} and the check of Eq.~\eqref{eq:degtwo}) and the event samples of App.~\ref{app:generator} are openly available on Zenodo~\cite{Ganguly:2026zenodo}. The code is also on
GitHub~\cite{Ganguly:2026github}, together with instructions for repeating the checks and an overview of the proofs.

\appendix

\section{Exact six-gluon generator and event samples}
\label{app:generator}

All six-gluon amplitudes in this paper come from an exact generator for tree amplitudes in all 64 helicity
configurations, in the conventions of Ref.~\cite{Badger:2023eqz}. For the seven-point NMHV and N$^2$MHV amplitudes of
Sec.~\ref{sec:spectra} we use Berends-Giele recursion~\cite{Berends:1987me} instead, at 24 random $2\to5$ points. MHV and anti-MHV amplitudes are given by the Parke-Taylor formula and its
conjugate~\cite{Badger:2023eqz}. We compute NMHV amplitudes from the Roiban-Spradlin-Volovich form of the
connected twistor-string formula~\cite{Witten:2003nn,Roiban:2004yf}, which is equivalent to the four-dimensional CHY
formulation~\cite{Cachazo:2013gna,Cachazo:2013hca,Cachazo:2013iea}, with parity relating conjugate sectors. Close to the boundary of phase space the
scattering-equation solutions degenerate and this evaluation loses precision. For $\min|s_{ijk}|/\hat s<10^{-5}$ or
$\min|s_{ij}|/\hat s<10^{-6}$ (with $\hat s=\max|s_{ij}|$) we therefore take the NMHV amplitudes from Berends-Giele
recursion~\cite{Berends:1987me} instead. In practice this fallback never triggers on our event samples.

For the recursion we use the polarizations and the color-ordered Feynman rules of Ref.~\cite{Badger:2023eqz}. Written as
bispinors, the polarizations are
\begin{equation}
\epsilon_{+,i}^{\dot\alpha\alpha}=-\sqrt2\,\frac{\tilde\lambda_i^{\dot\alpha}\mu_i^\alpha}{\ang{\lambda_i\mu_i}},\qquad
\epsilon_{-,i}^{\dot\alpha\alpha}=\sqrt2\,\frac{\tilde\mu_i^{\dot\alpha}\lambda_i^\alpha}{[\tilde\lambda_i\tilde\mu_i]},
\label{eq:polarizations}
\end{equation}
where $\mu_i$ and $\tilde\mu_i$ are reference spinors not parallel to $\lambda_i$ and $\tilde\lambda_i$. A bispinor
$v^{\dot\alpha\alpha}$ stands for the four-vector
\begin{equation}
\begin{aligned}
v^\nu=\tfrac12\big(&v^{\dot11}+v^{\dot22},\;v^{\dot21}+v^{\dot12},\\
&i(v^{\dot21}-v^{\dot12}),\;v^{\dot11}-v^{\dot22}\big).
\end{aligned}
\label{eq:bispinormap}
\end{equation}
For $v^{\dot\alpha\alpha}=\tilde\lambda_i^{\dot\alpha}\lambda_i^\alpha$ this is the momentum of Eq.~\eqref{eq:dict}. In Feynman
gauge a gluon of momentum $k$ has the propagator ${-i\eta_{\nu_1\nu_2}/(k^2+i0)}$. With all momenta outgoing and
the gluons in cyclic order, the three- and four-gluon vertices are
\begin{equation}
\begin{aligned}
V_3^{\nu_1\nu_2\nu_3}&=\frac{i g_s}{\sqrt2}\big[(p_1-p_2)^{\nu_3}\eta^{\nu_1\nu_2}\\
&\quad+(p_2-p_3)^{\nu_1}\eta^{\nu_2\nu_3}\\
&\quad+(p_3-p_1)^{\nu_2}\eta^{\nu_3\nu_1}\big],\\
V_4^{\nu_1\nu_2\nu_3\nu_4}&=\frac{i g_s^2}{2}\big[2\eta^{\nu_1\nu_3}\eta^{\nu_2\nu_4}\\
&\quad-\eta^{\nu_1\nu_2}\eta^{\nu_3\nu_4}-\eta^{\nu_2\nu_3}\eta^{\nu_4\nu_1}\big].
\end{aligned}
\label{eq:feynrules}
\end{equation}
In our code we set $g_s=1$.

The generator agrees with Berends-Giele recursion in all the collinear, soft and pole limits we scanned. On 20\,000 events
it reproduces MadGraph5\_aMC@NLO~\cite{Alwall:2014hca} over 999\,868 non-vanishing (event, helicity) pairs, with a median relative
deviation of $1.9\times10^{-14}$ and a maximum of $5.1\times10^{-9}$. At the drawn helicity of each event it reproduces the ratio $r$ to $1.4\times10^{-13}$. In a separate test we check the conventions of Ref.~\cite{Badger:2023eqz} one equation at a time: spinor identities, polarizations, color algebra, the three-gluon
amplitudes on complex kinematics, the MHV and anti-MHV formulas for $n=4,\dots,7$, the split-helicity six-gluon NMHV
amplitude, cyclicity, reflection, U(1) decoupling, the KK and BCJ relations, and the leading soft factors. All 32 checks
pass, the exact ones with deviations below $2\times10^{-10}$. We test the analytic properties of the MHV and NMHV
amplitudes themselves in App.~\ref{app:properties}.

Two samples of $gg\to gggg$ events enter our numbers. The fixed-energy sample has 300\,000 events, flat in phase
space~\cite{Kleiss:1985gy} at $\sqrt s=1$\,TeV with $p_T>20$\,GeV and $|s_{ij}|>10^3$\,GeV$^2$. Each event carries one
helicity, drawn in proportion to its LC weight. This sample is clean but unrealistic. It has no longitudinal boosts, no parton
luminosities and no color-flow selection, all of which shape a collider sample. We build the LHC-like sample the way the
training data of FASTColor are built~\cite{Villadamigo:2025our,Frederix:2026ejl}. It consists of $pp$ collisions at
$\sqrt S=14$\,TeV with the $gg$ luminosity of NNPDF2.3 NLO~\cite{Ball:2012cx} at $\mu_F=m_Z$. The outgoing gluons satisfy
$p_T>30$\,GeV, $|\eta|<6$ and $\Delta R>0.4$ (the cuts of Ref.~\cite{Frederix:2026ejl}). We unweight the events against
the helicity-summed leading-color weight of the single flow $\sigma=(1\,2\,3\,4\,5\,6)$, with the beams as legs 1 and 2, and
draw one helicity per event in proportion to its LC weight. The sample has $10^6$ events. Its median partonic energy is
480\,GeV, and $r$ sits closer to the floor than in the fixed-energy sample (mean 0.8925 against 0.8996).

For the LHC-like sample we generate the transverse momenta, rapidities and azimuths of the outgoing gluons on an
adaptive (VEGAS-type~\cite{Lepage:1977sw}) grid, with $x_{1,2}$ fixed by momentum conservation. Unweighting against the single-flow
LC weight would be slow if every trial point required the NMHV amplitudes, so we unweight in two stages. The first stage uses
only the analytic MHV and anti-MHV part of the weight, $2N^6|\hat A_\sigma|^2\sum_{1\le a<b\le6}|\ang{ab}|^8$ with $\hat A_\sigma$
as in Eq.~\eqref{eq:sosmom}. The second stage accepts with probability $\vartheta/\vartheta_{\max}$. Here $\vartheta\ge1$ is the ratio of the
full weight to this part (the NMHV contributions are non-negative), and $\vartheta_{\max}=2.903$ is its largest value in a large
sample. The product of the two acceptance probabilities is proportional to the full weight, and we evaluate the expensive amplitudes
only for events that pass the first stage. The procedure is exact as long as neither maximum is exceeded. We
estimated both from large samples. The production run recorded 74 events above the maximum of the first stage and 26 above
$\vartheta_{\max}$, among about $10^6$ accepted events, so the unweighting is exact up to a fraction of order $10^{-4}$ of the
events. This is a small instance of the problem discussed in Sec.~\ref{sec:efficiency}: a maximum estimated from a sample
can be exceeded.

\section{Analytic properties of the generated amplitudes}
\label{app:properties}

The numerical results of this paper rest on the amplitudes of the generator. We have therefore checked that they have the
analytic properties expected of tree-level gluon amplitudes, separately for MHV and NMHV (Table~\ref{tab:properties}). Two
independent engines enter: we compare the generator's closed forms, the Parke-Taylor formula for MHV and the RSV formula for
NMHV, with Berends-Giele recursion. The recursion also runs at complex momenta, and we use it for every test that requires complex
kinematics.

The tests of symmetries and of the Ward identity are direct. We check Lorentz invariance on the moduli of the amplitudes after a boost with
$|\beta|=0.8$ and a rotation, since the phases change by little-group factors. We check little-group covariance by
rescaling $\lambda_i\to t_i\lambda_i$, $\tilde\lambda_i\to\tilde\lambda_i/t_i$ with complex $t_i$, and the Ward identity
by replacing the polarization vector of one gluon, Eq.~\eqref{eq:polarizations}, by its momentum, for every gluon in turn.

We probe the analytic structure with the BCFW shift~\cite{Britto:2004ap,Britto:2005fq} $|\hat1\rangle=|1\rangle-z|n\rangle$,
$|\hat n]=|n]+z|1]$, with gluons 1 and $n$ of negative helicity, a valid shift~\cite{Badger:2023eqz}. We measure
the falloff of $A(z)$ at large $|z|$ and show that a contour integral of $A(z)/z$ over a large circle vanishes (no boundary
term). We locate every pole and check that $A(0)$ equals minus the sum of the residues. We then compare each residue with
the product of lower-point amplitudes, $-z_P\sum_{h=\pm}A_L\,(i/P^2)\,A_R$, summed over the helicity of the exchanged gluon,
with both sub-amplitudes again computed by Berends-Giele recursion. For MHV there is a single two-particle pole, at
$z=\ang{12}/\ang{n2}$. For NMHV we find two to four contributing two- and three-particle channels. We also check the absence
of poles that the amplitude should not have. For MHV these are the zeros of shifted three-particle invariants, and for NMHV
the spurious pole $\langle5|1+6|2]=0$ of the compact BCFW form of the split-helicity six-gluon amplitude. Finally, we approach
collinear limits with an exactly momentum-conserving Catani-Seymour map~\cite{Catani:1996vz}, and soft limits with a
recoiling spectator.

\begin{table*}[t]
\caption{Analytic properties of the generator's amplitudes: largest relative deviation over the tested points. Closed
form: Parke-Taylor (MHV) and RSV (NMHV) at six points, against Berends-Giele recursion for all helicities and orderings.
The large-$z$ falloff is the log-slope per decade, measured before double-precision round-off sets in near $|z|\sim10^7$.
The collinear and soft limits are approached with $y=10^{-10}$ and $\delta=10^{-7}$. Ward identity, little group and
helicity rules use $n=4$-7 (MHV) and $n=6,7$ (NMHV).}
\label{tab:properties}
\begin{ruledtabular}
\begin{tabular}{lcc}
 & MHV & NMHV\\
\hline
closed form $=$ Berends-Giele, all helicities $\times$ 120 orderings & $3.4\times10^{-14}$ & $1.2\times10^{-12}$\\
Lorentz invariance of $|A|$ (boost and rotation) & $6.2\times10^{-11}$ & $3.8\times10^{-10}$\\
little-group covariance, $A\to\prod_{i=1}^nt_i^{-2h_i}A$ & $2.4\times10^{-11}$ & $1.4\times10^{-11}$\\
mass dimension $4-n$ & $9.5\times10^{-12}$ & $2.4\times10^{-11}$\\
Bose symmetry & $1.6\times10^{-14}$ & $1.5\times10^{-11}$\\
Ward identity, $\epsilon_i\to p_i$ & $6.1\times10^{-13}$ & $8.4\times10^{-14}$\\
helicity selection rules [$A(\pm\,+\cdots+)=0$] & $2.1\times10^{-14}$ & -\\
reference-spinor independence; cyclicity, reflection, U(1), KK, BCJ & \multicolumn{2}{c}{$\le4.0\times10^{-14}$ (all helicities)}\\
BCFW: large-$z$ falloff $1/z$ (exponent) & $2.0\times10^{-4}$ & $1.6\times10^{-4}$\\
BCFW: no boundary term & $5.9\times10^{-14}$ & $4.7\times10^{-13}$\\
BCFW: $A(0)=-\sum_{\rm poles}$ residues & $2.1\times10^{-14}$ (1 pole) & $4.7\times10^{-10}$ (2-4 poles)\\
BCFW: residues $=$ products of lower-point amplitudes & $1.6\times10^{-14}$ & $1.7\times10^{-10}$\\
no multi-particle poles (MHV) / no spurious pole (NMHV) & finite & $2.7\times10^{-5}$\\
collinear splitting, $\mathrm{Split}_-(x,a^+,b^+)$ & $9.9\times10^{-6}$ & $1.1\times10^{-5}$\\
leading soft factor $S_+$ & $4.5\times10^{-7}$ & $1.8\times10^{-6}$\\
parity (conjugate helicity sector) & \multicolumn{2}{c}{$4.8\times10^{-11}$}\\
\end{tabular}
\end{ruledtabular}
\end{table*}

The collinear and soft deviations decrease steadily as the limits are approached, from $10^{-3}$ at $y=10^{-6}$ to
$10^{-5}$ at $y=10^{-10}$, as expected for corrections that vanish in the limit. The ``finite'' entry means that $|A|$ stays
of order one at the zero of every shifted multi-particle invariant, where an NMHV amplitude would diverge. The spurious-pole
entry is the change of $|A|$ as the zero of $\langle5|1+6|2]$ is approached from a distance $10^{-6}$ to $10^{-9}$, against
the factor $10^3$ that a pole would produce. Together with the agreement with MadGraph5\_aMC@NLO (App.~\ref{app:generator}),
these tests make us confident that the generator produces the correct tree amplitudes for all helicities.

\section{The five-point truncation}
\label{app:fivepoint}

Here we derive the truncation of the genus expansion at five points, which App.~\ref{app:interference} proves for every odd
$n\ge5$, from the pairing identity~\eqref{eq:polarized}.

At five points $g_{\max}=2$, and $\Gamma_2=|\sum_{\sigma\in\mathcal O_5}A_\sigma|^2$ vanishes by U(1) decoupling. Hence
$\Gamma_1=-H_2$, and the partial-sum formula~\eqref{eq:partial} reads
\begin{equation}
r=\Big(1-\frac1{N^2}\Big)\Big(1-\frac{H_2}{N^2L}\Big),\qquad
H_2=\sum_{\substack{\sigma,\tau\in\mathcal O_5\\ c(\hat\sigma\hat\tau^{-1})=1}}\overline{A_\sigma}\,A_\tau .
\label{eq:fiver}
\end{equation}
We show that the top-genus form $H_2$ vanishes on the KK subspace, so that $r\equiv1-N^{-2}$ for every five-gluon amplitude,
of any helicity. This is the result of Mangano and Parke~\cite{Mangano:1990by}. Here it follows from the pairing
identity~\eqref{eq:polarized} and from the rank of fifteen explicit vectors.

Let $w,z\in\mathbb C^5$ have distinct entries and differ in at most one entry. Both sides of Eq.~\eqref{eq:polarized} are
polynomials in $N$, and the identity holds for every positive integer $N$, so their coefficients agree. With the bilinear
forms $H_g(w,z)=\sum_{\sigma,\tau\in\mathcal O_5:\,c(\hat\sigma\hat\tau^{-1})=5-2g}\PT_\sigma(w)\,\PT_\tau(z)$ the identity reads
\begin{equation}
\sum_{g=0}^{2}N^{5-2g}H_g(w,z)=(N^5-N^3)\sum_{\sigma\in\mathcal O_5}\PT_\sigma(w)\,\PT_\sigma(z),
\label{eq:fivegenus}
\end{equation}
and the coefficient of $N$ gives $H_2(w,z)=0$.

For fixed $w$, $H_2(w,z)$ is linear in the vector $\PT(z)$. It therefore vanishes on the span of the vectors $\PT(z)$ of all
configurations $z$ that differ from $w$ in one entry. This span is the whole KK subspace, of dimension $(5-2)!=6$. To see
this, let us take $w=(0,1,3,7,12)$ and replace one entry at a time by $20$, $-5$ or $1/2$. The fifteen vectors $\PT(z)$ obtained in
this way lie in the KK subspace~\cite{Kol:2014yua}, and an exact computation over $\mathbb Q$ shows that they have rank six. The
same construction at any other $w$ gives vectors that are rational functions of $w$. A $6\times6$ minor that is nonzero at
one point is nonzero outside a proper algebraic subset. For $w$ outside this subset, therefore, $\PT(w)^TM_{H_2}v=0$ for every
vector $v$ of the KK subspace, where $M_{H_2}$ is the 0/1 matrix of $H_2$. By continuity this holds for every $w$ with
distinct entries. The vectors $\PT(w)$ themselves span the KK subspace, as the fifteen above show, so $u^TM_{H_2}v=0$ for all
$u$ and $v$ in it. A KK vector is $A=Ka$ with a real matrix $K$, as in Sec.~\ref{sec:kkspace}. Hence
$H_2(A)=a^\dagger K^TM_{H_2}Ka=0$, and Eq.~\eqref{eq:fiver} gives $r=1-N^{-2}$. As a check, we verified that the integer matrix $K^TM_{H_2}K$
vanishes, and the result also follows from the five-point spectrum in Table~\ref{tab:spectra}.

At six points the same route does not reach the Mangano-Parke form $\Gamma_1=2X_h$ of Sec.~\ref{sec:floor}. The pairing
identity again gives $\Gamma_1(w,z)=0$ when $w$ and $z$ differ in one entry. But an identity between bilinear forms that is
known only for such pairs extends at most to the span of the neighboring vectors $\PT(z)$. At random points this span has
dimension 15 rather than the 24 of the KK subspace. This is why we prove the Mangano-Parke form with the representations
of the KK subspace instead (App.~\ref{app:schur}).

\section{Verification of the certificates}
\label{app:certificate}

The computer-assisted step in the proof of Eq.~\eqref{eq:sos} is the vanishing of a polynomial on a finite grid. We
evaluated both sides of Eq.~\eqref{eq:soscomplex} on the slice $z_{1,2,3}=w_{1,2,3}=(0,1,-1)$, for
$(z_4,z_5,z_6,w_4,w_5,w_6)$ in the product of the six sets $\{2,\dots,6\}$, $\{7,\dots,11\}$, \dots, $\{27,\dots,31\}$. We chose these
sets so that all celestial coordinates are distinct, and we computed the left side from the polynomials $V\PT_\tau$ and the
right side from $4\times4$ integer determinants of the rows $(1,z_i,w_i,z_iw_i)$, all in exact rational arithmetic. The two
sides agree at all 15\,625 points, which proves Eq.~\eqref{eq:soscomplex} by the argument given in the proof. As a separate
check of the equality statement, independent of the pairing identity, we placed five celestial coordinates on $\mathbb R$,
three of them at $0,\pm1$. Then $|V|^2X_h$ is a polynomial of degree at most $(6,6,3,3)$ in $(x_4,x_5,z_6,\bar z_6)$, and it
vanishes on a $7\times7\times4\times4$ exact grid.

Since the sum-of-squares identity rests on this computation, we repeated it independently, with SymPy~\cite{Meurer:2017yhf}. This
code shares nothing with the grid evaluation and rebuilds the Parke-Taylor products, the Mangano-Parke pairs, the pairings
and the determinants from their definitions. Expanded exactly as a polynomial with integer coefficients in
$(z_4,z_5,z_6,w_4,w_5,w_6)$, the left side of Eq.~\eqref{eq:soscomplex} has 3452 monomials, of degree at most four in each
variable. The difference of the two sides is the zero polynomial, so this check needs no interpolation argument at all. The
real form, Eq.~\eqref{eq:sos} with its constants 192 and 16, also expands to an exact identity in the real coordinates of
$z_{4,5,6}$ with $z_{1,2,3}=(0,1,-1)$. Finally, both sides agree exactly at random rational points without fixing the frame,
which tests the Lorentz-covariance step on its own. The momentum form, Eq.~\eqref{eq:sosmom}, follows from Eq.~\eqref{eq:sos}
by the exact substitution~(\ref{eq:dict2}). We also evaluated it directly from spinor brackets, Mandelstam invariants and
$\varepsilon$-invariants. It holds on 400 physical events (half of them from the LHC-like sample) to $3\times10^{-9}$, the
precision of the double-precision arithmetic, and the dictionary itself holds to $10^{-12}$.

\emph{The ceiling certificate.} For Eq.~\eqref{eq:ceilcert} the integer identity is
\begin{equation}
\begin{aligned}
4\mathcal D\,P'_c={}&4\sum_{\beta\ \rm even}\sum_{\pi\in S_6}h'^{\beta\,T}_\pi(\mathcal DG^\beta)h'^\beta_\pi\\
&-\sum_{\beta\ \rm odd}\sum_{\pi\in S_6}h'^{\beta\,T}_\pi(\mathcal DG^\beta)h'^\beta_\pi ,
\end{aligned}
\label{eq:ceilc}
\end{equation}
with $P'_c$ the complexified left side and $h'^\beta_\pi$ the vector of complexified seeds at $(z\circ\pi,w\circ\pi)$. With
$\mathcal D\approx10^{82}$ the coefficients are large, so we did not expand Eq.~\eqref{eq:ceilc} symbolically. Instead we evaluated both
sides on the slice $z_{1,2,3}=w_{1,2,3}=(0,1,-1)$ at the $5^6$ points with $z_{4,5,6},w_{4,5,6}\in\{-2,\dots,2\}$. The polynomial
identity does not require distinct celestial coordinates. We assemble the right side as one Gram matrix on the generator
space for each parity, $\mathcal G=\sum_{\beta\ \text{of that parity}}\sum_{\pi\in S_6}R^{\beta T}_\pi(\mathcal DG^\beta)R^\beta_\pi$, with
$R^\beta_\pi$ the integer coefficient matrix of the permuted seeds, and reduce both sides modulo primes. At each grid point the
difference of the two sides is an integer bounded a~priori by
\begin{equation}
\begin{aligned}
\Lambda={}&\max|4\mathcal DP'_c|\\
&+\sum_{\beta=1}^{13}c_\beta\,720\,m_\beta^2\max|\mathcal DG^\beta|\,(\max_a\|h^\beta_a\|_1)^2\max|\Xi'|^2\\
<{}&10^{105.2},
\end{aligned}
\label{eq:bound}
\end{equation}
with $c_\beta=4$ for even and $1$ for odd blocks and $\Xi'$ the complexified generators. The difference vanishes modulo each of
15 primes below $2^{25}$ whose product exceeds $2\Lambda$. By the Chinese remainder theorem it therefore vanishes at every grid
point, and the interpolation argument used for Eq.~\eqref{eq:sos} proves the identity. We check the positive definiteness of the
thirteen $G^\beta$, the signs of the odd generators under permutations, and the vanishing of every seed at all 720 labeled
octahedra in exact rational arithmetic, and we cross-check Eq.~\eqref{eq:Pc} against the color matrix at
random points.

\emph{The equality case of the ceiling.} We produced the lists $\mathcal F^{(0)},\mathcal F^{(1)},\mathcal F^{(2)}$ with
\texttt{Groebner.jl}~\cite{demin2023groebner} over $\mathbb Q$. $\mathcal F^{(0)}$ and $M^{(0)}$ are a Gr\"obner basis with its change matrix.
$\mathcal F^{(1)}$ and $\mathcal F^{(2)}$ come from saturation with an auxiliary variable $t$ and the generator $1-t\Delta$, eliminated
afterward, and the quotients from multivariate division~\cite{Cox:2015ode}. None of these steps needs to be trusted. The
verification script multiplies out $M^{(0)}F$ and the two sums $\sum_{j=1}^{131}q_{ij}\mathcal F^{(0)}_j$ and
$\sum_{j=1}^{57}q'_{ij}\mathcal F^{(1)}_j$, and compares them exactly with $\mathcal F^{(0)}$, $\Delta_z\mathcal F^{(1)}$ and $\Delta_w\mathcal F^{(2)}$. It then
counts the standard monomials of the leading monomials of $\mathcal F^{(2)}$. It reports $|\mathcal F^{(0)}|=131$, $|\mathcal F^{(1)}|=57$ and
$|\mathcal F^{(2)}|=29$, finds all identities exact, and counts 30 standard monomials. The same chain modulo $2^{31}-1$ gives the same numbers. We did not use the built-in certification of the software,
which checks the opposite inclusion $\ang{F}\subseteq\ang{\mathcal F^{(0)}}$. We also verify in exact arithmetic that the 30 octahedral points, with coordinates in
$\mathbb Q(i)$, are distinct common zeros of all 95 $F_k$.

\section{The Mangano-Parke form from Schur's lemma}
\label{app:schur}

Here we carry out the three evaluations behind the proof of the Mangano-Parke form in Sec.~\ref{sec:floor}. Let $\mathcal Q=\Gamma_1-2X_h$ on the KK subspace. It is invariant under relabelings of the gluons, and the KK subspace carries the
representations $(4,2)$, $(2^3)$ and $(3,1^3)$, each once. By Schur's lemma
\begin{equation}
\mathcal Q(A)=\sum_{R\in\{(4,2),(2^3),(3,1^3)\}}q_R\,L(A_R)
\label{eq:schurQ}
\end{equation}
for every KK vector $A$, with three constants $q_R$, where $A_R$ is the component of $A$ in the representation $R$. We show that all three constants vanish.

We read every ordering from gluon 1, $\sigma=(1,\sigma_2,\dots,\sigma_6)$. The permutations $\pi_i$ of Eq.~\eqref{eq:Xh} act on
positions and fix the first one, so $\sigma\pi_i$ again starts with gluon 1, and gluon 6, at position $q$ in $\sigma$, stands at
position $\pi_i^{-1}(q)$ in $\sigma\pi_i$. For $q=2,\dots,6$ these positions are
\begin{equation}
\begin{gathered}
\big(\pi_1^{-1}(q),\pi_2^{-1}(q),\pi_3^{-1}(q)\big)\\
=(4,5,5),\,(2,3,2),\,(6,6,4),\,(3,2,6),\,(5,4,3).
\end{gathered}
\label{eq:positions}
\end{equation}

\emph{The representation $(4,2)$.} The vector $v$ of Sec.~\ref{sec:kkderivation} belongs to $(4,2)$, and
$\Gamma_1(v)=\frac{12}{7}L(v)=2880$ by Table~\ref{tab:spectra}. Its entry depends only on the position $q$ of gluon 6: by
Sec.~\ref{sec:kkderivation} it is $v_q=(-1)^{6-q}\binom{4}{6-q}$, that is $1,-4,6,-4,1$ for $q=2,\dots,6$. Each position
occurs for $4!=24$ orderings, so Eq.~\eqref{eq:positions} gives
\begin{equation}
\begin{aligned}
X_h(v)&=24\sum_{q=2}^{6}v_q\sum_{i=1}^{3}v_{\pi_i^{-1}(q)}\\
&=24\,\big[1\cdot(-2)+(-4)(-2)+6\cdot8\\
&\qquad+(-4)(-2)+1\cdot(-2)\big]\\
&=1440=\tfrac12\Gamma_1(v).
\end{aligned}
\label{eq:Xhv}
\end{equation}
Hence $q_{(4,2)}=0$.

\emph{The representation $(3,1^3)$.} Let $a$ be the sum of the 24 half-ladders of Eq.~\eqref{eq:halfladder}, each weighted
with the sign of its permutation $\omega$ of the gluons $2,\dots,5$. Its SU(2) function $\mathcal E$ is linear in the four
vectors $x_2,\dots,x_5$ and antisymmetric in them, and such a function of four vectors in three dimensions vanishes. Hence $a$
lies in the subspace $\mathcal E=0$, which carries $(3,1^3)$ (Table~\ref{tab:spectra}), and $\Gamma_1(a)=-4L(a)$ by
Eq.~\eqref{eq:su2}. For the ordering $\sigma=(1,\alpha,6,\beta)$ with $|\beta|=k$, the KK matrix gives the entry
$(-1)^k\sum_{\omega\in\mathcal S(\alpha,\beta^R)}{\rm sgn}(\omega)$, where $\mathcal S(\alpha,\beta^R)$ is the set of
shuffles of $\alpha$ and $\beta^R$. A shuffle differs from the
word $\alpha\beta^R$ by as many transpositions as it has crossings, pairs of letters of $\beta^R$ and $\alpha$ in the
reverse order. For $k=1$ and $k=3$ the single letter of the shorter word crosses the other three one at a time, and the four
signs cancel. For $k=2$ the six shuffles have 0, 1, 2, 2, 3 and 4 crossings, and the signs add up to 2. Hence
\begin{equation}
a_\sigma=c_q\,{\rm sgn}(\alpha\beta^R),\qquad c_q=1,0,2,0,1\quad\text{for }q=2,\dots,6,
\label{eq:aentries}
\end{equation}
where $q=6-k$ is the position of gluon 6 and ${\rm sgn}(\alpha\beta^R)$ is the sign of the word $\alpha\beta^R$ as a
permutation of $(2,3,4,5)$. The factor $(-1)^k$ is 1 wherever the sum does not vanish. In particular $L(a)=24\,(1+4+1)=144$. The word $\alpha\beta^R$ is $\sigma$
read at the positions $P_2=(6,5,4,3)$, $P_4=(2,3,6,5)$ and $P_6=(2,3,4,5)$ for $q=2,4,6$, and that of $\sigma\pi_i$ is $\sigma$
read at the positions $\pi_i(P_{q'})$, with $q'=\pi_i^{-1}(q)$. By Eq.~\eqref{eq:positions} the pairs with $c_q\,c_{q'}\ne0$ are
$(q,i)=(2,1)$, $(4,1)$, $(4,2)$, $(4,3)$ and $(6,2)$, with $\pi_i(P_{q'})=(3,5,4,6)$, $(3,5,2,6)$, $(5,3,6,2)$, $(3,6,5,2)$ and
$(5,3,4,2)$. Each differs from $P_q$ by a transposition or a cycle of four positions, an odd permutation, so every term is
negative, and
\begin{equation}
X_h(a)=-24\,(2+2+2+4+2)=-288=\tfrac12\Gamma_1(a).
\label{eq:Xha}
\end{equation}
Hence $q_{(3,1^3)}=0$.

\emph{The representation $(2^3)$.} Let $S$ be one of the nine cubic diagrams of the vector $u$ of Eq.~\eqref{eq:udef}. It
contributes only to orderings in which its three pairs of gluons are adjacent, and an ordering that shares no adjacent pair
with such an ordering has none of them adjacent. Hence $X_h(S)=0$, and $\Gamma_1(S)=0$ by Eq.~\eqref{eq:onediagram}, so $\mathcal Q(S)=0$. With $q_{(4,2)}=q_{(3,1^3)}=0$, Eq.~\eqref{eq:schurQ} leaves $\mathcal Q(S)=q_{(2^3)}L(S_{(2^3)})$. The component
$S_{(2^3)}$ does not vanish, because $S$ is not orthogonal to $u$, which belongs to $(2^3)$. By the counts of
App.~\ref{app:interference}, $S$ overlaps with itself in 16 orderings and with each of the four diagrams of $u$ that differ
from it in both $i$ and $j$ in two, all with the same sign, so $\sum_{\sigma\in\mathcal O_6}S_\sigma u_\sigma=24$. Hence
$q_{(2^3)}=0$, and $\Gamma_1=2X_h$ on the KK subspace.

\emph{A check without representation theory.} With the KK matrix $K$ of Sec.~\ref{sec:kkspace}, both forms agree on all KK
vectors if and only if the $24\times24$ integer matrix $K^T(M_{\Gamma_1}-2M_X)K$ vanishes. We evaluated it in exact integer
arithmetic, and it vanishes identically. Evaluated directly from their entries, the vectors $v$, $a$, $S$ and $u$ give
$X_h=1440$, $-288$, $0$ and $432$, and $\Gamma_1=2880$, $-576$, $0$ and $864$.

\section{Real solutions of the scattering equations}
\label{app:real}

Here we explain why the BCJ floor conjectured in Sec.~\ref{sec:spectra} needs two incoming gluons and fails for $3\to3$
kinematics. For six gluons the scattering equations~\cite{Cachazo:2013gna,Cachazo:2013hca} are
\begin{equation}
\sum_{j=1,\,j\ne i}^{6}\frac{s_{ij}}{x_i-x_j}=0,\qquad i=1,\dots,6,
\label{eq:scatteq}
\end{equation}
for points $x_i$ of the Riemann sphere. Up to M\"obius transformations they have $(6-3)!=6$ solutions. Every tree amplitude is
a combination of the Parke-Taylor vectors $\PT(x)$ at these solutions, which lie in the BCJ subspace and span
it~\cite{Cachazo:2013gna}. For real momenta the $s_{ij}$ are real, so the complex conjugate of a solution is again a solution. We call a
solution real if its six points lie on one circle, that is, if a M\"obius transformation maps them all to the real line.

Let $p_1,\dots,p_6$ be real massless momenta in $D$ dimensions whose only linear relation is momentum conservation, as for
generic kinematics with $D\ge5$. Then, going around the circle of a real solution, incoming and outgoing particles
alternate. In particular, $2\to4$ kinematics has no real solution. To see this, we note that a real M\"obius transformation maps
solutions to solutions and preserves the cyclic order of points on the circle up to reversal. We may therefore take all
$x_i$ real and finite. Let us consider the vector-valued function
\begin{equation}
\begin{gathered}
P(u)=\sum_{i=1}^{6}\frac{p_i}{u-x_i},\\
P(u)\cdot P(u)=\sum_{i=1}^{6}\frac{1}{u-x_i}\sum_{j=1,\,j\ne i}^{6}\frac{s_{ij}}{x_i-x_j},
\end{gathered}
\label{eq:Pofu}
\end{equation}
where the second form uses $p_i^2=0$, $2p_i\cdot p_j=s_{ij}$ and
$[(u-x_i)(u-x_j)]^{-1}=[(u-x_i)^{-1}-(u-x_j)^{-1}]/(x_i-x_j)$. On a solution $P(u)$ is therefore a null vector for every $u$,
and so is
\begin{equation}
Q(u)=P(u)\prod_{j=1}^{6}(u-x_j)=\sum_{i=1}^{6}p_i\prod_{j=1,\,j\ne i}^{6}(u-x_j),
\label{eq:Qofu}
\end{equation}
a polynomial in $u$ that is a real vector for real $u$. It has no zero on the real line. At $u=x_k$ it equals
$p_k\prod_{j=1,\,j\ne k}^{6}(x_k-x_j)\ne0$. At any other real $u$ a zero would be the linear relation
$\sum_{i=1}^{6}p_i/(u-x_i)=0$, whose coefficients are not all equal, and our assumption excludes this. Since $Q(u)$ is null
and nonzero, its energy component $Q^0(u)$ never vanishes, and by continuity it has one sign for all real $u$. At $u=x_k$
this is the sign of $E_k\prod_{j=1,\,j\ne k}^{6}(x_k-x_j)$. The product has the sign $(-1)^m$, where $m$ is the number of the
$x_j$ that are larger than $x_k$. Along the real line the energies therefore alternate in sign, and since six is even they
also alternate across the point at infinity. Three of the six particles are thus incoming and three outgoing.

In four dimensions six momenta always satisfy a second linear relation. The argument then fails if, for some real $u$, the
coefficients $1/(u-x_i)$ form a relation. Counting conditions suggests that this does not happen for generic kinematics,
although it does for planar events, on which the MHV solution is real. Numerically, none of the $2\to4$ points we sampled in
four, five or ten dimensions has a real solution, and every real solution we found at $3\to3$ points alternates.

For the BCJ floor this has the following consequence. A real solution $x$ gives a real vector $\PT(x)$ of the BCJ subspace.
For a real vector the holomorphic color sum~\eqref{eq:holo} gives $\Gamma_1(\PT(x))=\Gamma_1^{\rm hol}(\PT(x))=0$. If
$\Gamma_1$ were non-negative on the subspace, $\PT(x)$ would have to lie in its kernel, $\PT(x)^TM_{\Gamma_1}v=0$ for every
$v$ in the subspace. Otherwise $\Gamma_1(\PT(x)+\epsilon v)=2\epsilon\,{\rm Re}[\PT(x)^TM_{\Gamma_1}v]+\epsilon^2\,\Gamma_1(v)$ is
negative for a suitable $v$ and a small real $\epsilon$. At every $3\to3$ point with a real solution that we sampled, in
four, five and ten dimensions, $\PT(x)$ is not in the kernel, and the floor fails. It also fails at some $3\to3$ points
without real solutions, so real solutions are one reason for the failure but not the only one. For $2\to4$ kinematics the
six solutions instead form three complex-conjugate pairs. On the plane spanned by $\PT(x)$ and
$\PT(\bar x)=\overline{\PT(x)}$,
\begin{equation}
\Gamma_1\big(\alpha\,\PT(x)+\beta\,\overline{\PT(x)}\big)=\big(|\alpha|^2+|\beta|^2\big)\,2X_h(x)\ \ge\ 0,
\label{eq:pairplane}
\end{equation}
since the cross terms are complex conjugates of $\Gamma_1^{\rm hol}(\PT(x))=0$. Moreover, $\Gamma_1(\PT(x))=2X_h(x)$ is
non-negative by the Mangano-Parke form and the sum of squares~\eqref{eq:sos}, which hold at every complex point. What the
conjecture still requires is that the couplings between different pairs do not overcome these diagonal terms.

Real solutions of the scattering equations were studied by Cachazo, Mizera and Zhang~\cite{Cachazo:2016ror}. They found a region of the
space of Mandelstam invariants in which all solutions are real. Its sign pattern cannot be realized by real momenta in
Minkowski space. For physical $2\to n-2$ kinematics with $s_{aA}=s_{aB}$ for every outgoing gluon $a$ and the incoming gluons
$A$ and $B$, they also found solutions whose $n-3$ free points lie on a line. In these solutions $A$ and $B$ sit at
complex-conjugate points, so the solutions are not real in our sense. Accordingly, at the 20 such points that we sampled in
five and ten dimensions the scattering equations have no real solution.

\section{Helicity sectors in four dimensions}
\label{app:sectors}

The holomorphic color sum~\eqref{eq:holo} pairs a Parke-Taylor vector with itself. At six points it extends to pairs of
vectors whose celestial coordinates are related by a rational map of degree two, and in four dimensions this splits the BCJ
floor of Sec.~\ref{sec:spectra} into helicity sectors. For two vectors $u$ and $v$ on the orderings we write
$H_g(u,v)=\sum_{\sigma,\tau\in\mathcal O_n:\,c(\hat\sigma\hat\tau^{-1})=n-2g}u_\sigma v_\tau$ for the genus-$g$ term of
Eq.~\eqref{eq:Hg} without complex conjugation, and $\Gamma_1^{\rm hol}(u,v)=H_0(u,v)+H_1(u,v)$. For six gluons, every $N$,
every rational map $R$ of degree at most two, and all $w\in\mathbb C^6$ at which both sides are defined,
\begin{equation}
\begin{aligned}
&\sum_{\sigma,\tau\in\mathcal O_6}\PT_\sigma(R(w))\,C_N[\sigma,\tau]\,\PT_\tau(w)\\
&\qquad=\mathcal N_6\sum_{\sigma\in\mathcal O_6}\PT_\sigma(R(w))\,\PT_\sigma(w),
\end{aligned}
\label{eq:degtwo}
\end{equation}
where $R(w)=(R(w_1),\dots,R(w_6))$. Since $C_N[\sigma,\tau]=N^{6-2g}$ at genus $g$ and $\mathcal N_6=N^6-N^4$, comparing
powers of $N$ shows that Eq.~\eqref{eq:degtwo} says $\Gamma_1^{\rm hol}(\PT(R(w)),\PT(w))=0$ and
$H_2(\PT(R(w)),\PT(w))=0$. We call it the degree-two pairing identity. For maps of degree one it is the holomorphic color
sum, because a M\"obius map multiplies every $\PT_\sigma$ by the same factor.

A M\"obius map brings $R$ to a standard form. A rational map of degree two has two critical points, and their images are
distinct, since otherwise the fiber over the common image would contain two double points and the map would have degree at
least four. M\"obius maps that send the critical points to $0$ and $\infty$, and their images to $0$ and $\infty$, bring $R$ to
the form $w\mapsto cw^2$, and a rescaling of $w$ sets $c=1$. Under $y\mapsto(\alpha y+\beta)/(\gamma y+\delta)$ every
$\PT_\sigma$ of Eq.~\eqref{eq:PT} picks up the same factor $\prod_{i=1}^{6}(\gamma y_i+\delta)^2$, on either side of
Eq.~\eqref{eq:degtwo}, so it suffices to take $R(w)=w^2$.

For $R(w)=w^2$ we follow the proof of the holomorphic color sum in Sec.~\ref{sec:holo} and let the last gluon move. We fix
$w_1,\dots,w_5$, nonzero and with pairwise distinct squares, write $x=w_6$, $\hat w=(w_1,\dots,w_5)$ and
$w^2=(w_1^2,\dots,w_6^2)$, and let $\Phi(x)$ be the left side of Eq.~\eqref{eq:degtwo} minus its right side. By
Eq.~\eqref{eq:bilinear}, $\Phi=\ang{\mathcal P_6(w^2),\mathcal P_6(w)}-\mathcal N_6\,\Pi_6(w^2,w)$. The dressed eikonal
insertion~\eqref{eq:insert} for gluon 6 gives $\mathcal P_6(w^2)=-\sum_{j=1}^{5}e^{(2)}_j\,\mathbf T^{a_6}_j\mathcal P_5(\hat w^2)$
and $\mathcal P_6(w)=-\sum_{l=1}^{5}e_l\,\mathbf T^{a_6}_l\mathcal P_5(\hat w)$, with the eikonal factors $e^{(2)}_j=(x^2-w_j^2)^{-1}$
and $e_l=(x-w_l)^{-1}$ of the two configurations. We sum over the color index of gluon 6 with the first relation of
Eq.~\eqref{eq:colourops} and expand the planar term with Eq.~\eqref{eq:insertPT}, as in Eqs.~\eqref{eq:pairLHS} and
\eqref{eq:pairright}. This gives
\begin{equation}
\begin{gathered}
\Phi(x)=\sum_{j,l=1}^{5}e^{(2)}_j\,e_l\,B_{jl},\\
B_{jl}=-\ang{\mathcal P_5(\hat w^2),\mathbf T_j\cdot\mathbf T_l\,\mathcal P_5(\hat w)}-\mathcal N_6\,\Pi_{jl},
\end{gathered}
\label{eq:degtwoexp}
\end{equation}
where $\Pi_{jj}=2\Pi_5(\hat w^2,\hat w)$ and, for $j\ne l$,
$\Pi_{jl}=-\sum_{\sigma\in\mathcal O_5:\,j,l\ \text{adjacent}}\PT_\sigma(\hat w^2)\PT_\sigma(\hat w)$, by the counting that leads to
Eq.~\eqref{eq:pairPi}. The $B_{jl}$ do not depend on $x$.

$\Phi$ is therefore a rational function of $x$. The factor $e^{(2)}_j=[(x-w_j)(x+w_j)]^{-1}$ has simple poles at $x=\pm w_j$,
and $e_l$ has a simple pole at $x=w_l$. The ten points $\pm w_k$ are distinct, because the $w_k$ are nonzero and have distinct
squares. At $x=w_k$ only the term with $j=l=k$ has a double pole, and at $x=-w_k$ all poles are simple. For large $x$, gluon 6
enters every $\PT_\sigma(w^2)$ through two factors of the form $(x^2-w_a^2)^{-1}$ and every $\PT_\tau(w)$ through two factors of
the form $(x-w_b)^{-1}$. Every term on either side of Eq.~\eqref{eq:degtwo} is therefore $O(x^{-6})$, and so is $\Phi$.

\emph{Double poles: the Casimir.} The coefficient of $(x-w_k)^{-2}$ is $B_{kk}/(2w_k)$. As in Eq.~\eqref{eq:casimirP}, the
Casimir relation and the U(1) decoupling of $\mathcal P_5(\hat w)$ give
$\ang{\mathcal P_5(\hat w^2),\mathbf T_k\cdot\mathbf T_k\,\mathcal P_5(\hat w)}=2N\ang{\mathcal P_5(\hat w^2),\mathcal P_5(\hat w)}$.
With $\Pi_{kk}=2\Pi_5(\hat w^2,\hat w)$ and $\mathcal N_6=N\mathcal N_5$,
\begin{equation}
B_{kk}=-2N\big[\ang{\mathcal P_5(\hat w^2),\mathcal P_5(\hat w)}+\mathcal N_5\,\Pi_5(\hat w^2,\hat w)\big]=0 .
\label{eq:degtwoBkk}
\end{equation}
The bracket vanishes because at five points the identity holds for any two configurations. For two vectors $u$ and $v$ of the
KK subspace at five points,
$\sum_{\sigma,\tau\in\mathcal O_5}u_\sigma C_N[\sigma,\tau]v_\tau=N^5H_0(u,v)+N^3H_1(u,v)+NH_2(u,v)$. Here
$H_0+H_1+H_2=(\sum_{\sigma\in\mathcal O_5}u_\sigma)(\sum_{\tau\in\mathcal O_5}v_\tau)=0$ by U(1) decoupling, and $H_2(u,v)=0$,
because the top-genus form vanishes between any two vectors of the KK subspace (App.~\ref{app:interference}). Hence
$H_1=-H_0$, and the sum is $\mathcal N_5\sum_{\sigma\in\mathcal O_5}u_\sigma v_\sigma$. For $u=\PT(\hat w^2)$ and $v=\PT(\hat w)$,
Eq.~\eqref{eq:bilinear} with $n=5$ turns this into $\ang{\mathcal P_5(\hat w^2),\mathcal P_5(\hat w)}=-\mathcal N_5\,\Pi_5(\hat w^2,\hat w)$.

\emph{Simple poles at $x=w_k$: Bose symmetry.} Relabeling the gluons leaves $\Phi$ unchanged, because the map $w\mapsto w^2$
acts on each celestial coordinate separately. Since the double pole is gone, $(x-w_k)\Phi$ is regular near $x=w_k$. It is odd
under the exchange of $x$ and $w_k$, so it vanishes at $x=w_k$, and $\Phi$ has no pole there, as in the proof of
Eq.~\eqref{eq:holo}.

\emph{Simple poles at $x=-w_k$: a count.} The only poles left are the simple ones at $x=-w_k$, and $\Phi\to0$ as $x\to\infty$.
Hence $\Phi(x)=\sum_{k=1}^{5}R_k/(x+w_k)$ with constants $R_k$, and the expansion in $1/x$ is
$\Phi(x)=\sum_{m=0}^{\infty}x^{-m-1}\sum_{k=1}^{5}(-w_k)^mR_k$. Since $\Phi=O(x^{-6})$, its first five coefficients vanish,
\begin{equation}
\sum_{k=1}^{5}(-w_k)^m\,R_k=0,\qquad m=0,1,\dots,4 .
\label{eq:degtwomoments}
\end{equation}
These are five linear equations for the five $R_k$, and their matrix is the Vandermonde matrix of the distinct numbers
$-w_1,\dots,-w_5$, which is invertible. Every $R_k$ therefore vanishes, and $\Phi\equiv0$. Both sides of Eq.~\eqref{eq:degtwo}
are rational functions of $w$, so the identity, proved here for $w_1,\dots,w_5$ nonzero with distinct squares and every $w_6$,
holds wherever both sides are defined.

As a check that does not use this argument, we also evaluated the identity directly. The sum over all genera is
$\sum_{g=0}^{2}H_g(u,v)=(\sum_{\sigma\in\mathcal O_6}u_\sigma)(\sum_{\tau\in\mathcal O_6}v_\tau)$, which vanishes for
Parke-Taylor vectors by U(1) decoupling. Hence $H_2=-\Gamma_1^{\rm hol}$, and Eq.~\eqref{eq:degtwo} is equivalent to
$\Gamma_1^{\rm hol}(\PT(w^2),\PT(w))=0$. Multiplying by $D(w)=\prod_{1\le a<b\le6}(w_a-w_b)^2(w_a+w_b)$ gives
\begin{equation}
\Psi(w)=D(w)\sum_{\substack{\sigma,\tau\in\mathcal O_6\\ c(\hat\sigma\hat\tau^{-1})\ge4}}\PT_\sigma(w^2)\,\PT_\tau(w).
\label{eq:degtwopoly}
\end{equation}
Each of its 4320 terms is plus or minus a product of 27 linear forms $w_a\pm w_b$. Of the 45 linear forms in $D$, the six
factors $w_a^2-w_b^2$ of $\PT_\sigma(w^2)$ cancel twelve and the six factors of $\PT_\tau(w)$ cancel six, and at most nine of
the remaining 27 contain a given $w_a$. $\Psi$ is therefore a polynomial with integer coefficients, homogeneous of degree 27
and of degree at most nine in each variable, and the absolute values of its coefficients add up to at most
$4320\cdot2^{27}<6\times10^{11}$. By homogeneity we may set $w_1=1$. We evaluated the sum in Eq.~\eqref{eq:degtwopoly} at the
$10^5$ points with $w_a\in\{a,a+5,\dots,a+45\}$ for $a=2,\dots,6$, in exact arithmetic modulo the primes $p_1=10^9+7$ and
$p_2=998\,244\,353$. These five sets are disjoint and positive, so $D(w)\ne0$ at every point, also modulo either prime, and
the sum vanishes at all of them. Modulo each prime, $\Psi$ is then a polynomial of degree at most nine in each of five
variables that vanishes on a product of ten-element sets, and by the induction on the number of variables of
Sec.~\ref{sec:floor} it is the zero polynomial. Every coefficient of $\Psi$ is therefore divisible by $p_1p_2>9\times10^{17}$,
and since none exceeds $6\times10^{11}$ in size, $\Psi=0$. An independent implementation repeats the computation.

The proof shows why the identity is special to degree two and to six points. In each case the double poles at $x=w_k$ cancel
as long as the identity holds with one gluon less, and the simple poles there cancel by relabeling. What decides is how many
poles remain and how fast $\Phi$ decays. Two generic configurations of six points are related by a map of degree three,
since its eight coefficients need only satisfy six homogeneous linear conditions.
For $w\mapsto w^3$, $\PT_\sigma(w^3)$ also has poles at $x=e^{\pm2\pi i/3}w_k$, ten unknown residues, while every term is only
$O(x^{-8})$, which gives seven conditions. Indeed, the sum in Eq.~\eqref{eq:degtwopoly} with $w^3$ in place of $w^2$ is nonzero
at every point of a $3^5$ grid. At seven points the double poles cancel by the six-point identity just proved, but six
residues at $x=-w_k$ face the same five conditions. Their solutions form a line, so that
$\Phi(w_7)=c/\prod_{k=1}^{6}(w_7+w_k)$, with $c$ independent of $w_7$. We find $c\ne0$ at random points, so at seven points maps
of degree two violate the analog of Eq.~\eqref{eq:degtwo}. At five points, by contrast, the identity holds for any two vectors
of the KK subspace, as shown above.

In four dimensions the solutions of the scattering equations~\eqref{eq:scatteq} fall into sectors~\cite{Witten:2003nn,Roiban:2004yf,Geyer:2014fka}. On
the solutions $x$ that carry the amplitudes with $k$ negative-helicity gluons there are polynomials $\lambda(u)$ of degree
$k-1$ and $\tilde\lambda(u)$ of degree $n-k-1$, with values in $\mathbb C^2$, such that $\lambda_i\propto\lambda(x_i)$ and
$\tilde\lambda_i\propto\tilde\lambda(x_i)$ for every gluon, and these amplitudes are combinations of the Parke-Taylor vectors
on those solutions alone. At six points the sectors with $k=2$, 3 and 4 contain one, four and one solutions. Since
$\lambda_i=t_i(1,z_i)$, the celestial coordinates are $z_i=R(x_i)$, with $R$ the ratio of the two components of $\lambda(u)$,
a rational map of degree $k-1$. On the MHV solution it has degree one, so this solution is the configuration of celestial
coordinates up to a M\"obius map. On each NMHV solution $R$ has degree two, and so has the map $\tilde R$ to the celestial
coordinates $\tilde z_i$ of the $\tilde\lambda_i$, which form the anti-MHV solution. A map of degree two has only five
parameters, so for six points this is a genuine condition. Equation~\eqref{eq:degtwo} gives
$\Gamma_1^{\rm hol}(\PT(z),\PT(x))=\Gamma_1^{\rm hol}(\PT(\tilde z),\PT(x))=0$ for every NMHV solution $x$, and
Eq.~\eqref{eq:holo} gives the same for the pairs $(z,z)$ and $(\tilde z,\tilde z)$. For any two helicity configurations $h$
and $h'$ with $k$ and $k'$ negative helicities and $k+k'\ne6$, and for real or complex momenta, it follows that
\begin{equation}
\begin{aligned}
&\sum_{\sigma,\tau\in\mathcal O_6}A_\sigma(h)\,C_N[\sigma,\tau]\,A_\tau(h')\\
&\qquad=\mathcal N_6\sum_{\sigma\in\mathcal O_6}A_\sigma(h)\,A_\sigma(h').
\end{aligned}
\label{eq:sectorrule}
\end{equation}
The pairs it leaves out are MHV with anti-MHV and NMHV with NMHV. No map of degree two relates their solutions, and
Eq.~\eqref{eq:sectorrule} indeed fails for them. We also checked Eq.~\eqref{eq:sectorrule} directly, in exact arithmetic over
finite fields, with Berends-Giele recursion~\cite{Berends:1987me} at random complex kinematics. At three points modulo each of two
primes it holds for all 5040 pairs of non-vanishing configurations with $k+k'\ne6$ and for none of the 2610 with $k+k'=6$. At
seven points the analogous rule fails for every pair of different sectors.

For real momenta, complex conjugation exchanges $\lambda_i$ and $\tilde\lambda_i$ up to signs. By parity, the conjugate of an
amplitude is therefore the amplitude of the conjugate configuration $\bar h$, which has $6-k$ negative helicities, times a
phase that does not depend on the ordering (App.~\ref{app:generator}). The conjugated forms of Eq.~\eqref{eq:Hg} between
two configurations are thus unconjugated forms between $\bar h$ and $h'$, and Eq.~\eqref{eq:sectorrule} makes $\Gamma_1$
vanish between them unless $(6-k)+k'=6$, that is, unless $k=k'$. For any state of polarizations, $A=\sum_hc_hA(h)$,
\begin{equation}
\begin{gathered}
\Gamma_1(A)=\sum_{k=2}^{4}\Gamma_1(A_k),\\
A_k=\sum_{h:\ k\ \text{negative helicities}}c_h\,A(h).
\end{gathered}
\label{eq:sectorsplit}
\end{equation}
In four dimensions the BCJ floor therefore holds if and only if it holds in each sector. The MHV and anti-MHV sectors are
spanned by $\PT(z)$ and $\PT(\tilde z)=\overline{\PT(z)}$, on which $\Gamma_1=2X_h(z)\ge0$ by the six-point
floor~\eqref{eq:floor}. What remains is the four-dimensional NMHV sector. For $2\to4$ kinematics its four solutions form two
complex-conjugate pairs, $x,\bar x$ and $y,\bar y$ (App.~\ref{app:real}). Equation~\eqref{eq:pairplane} and the holomorphic
color sum give the Hermitian matrix of $\Gamma_1$ in the basis $\PT(x)$, $\PT(\bar x)$, $\PT(y)$, $\PT(\bar y)$,
\begin{equation}
\begin{pmatrix}g_x\mathbf 1&B\\ B^\dagger&g_y\mathbf 1\end{pmatrix},\qquad
B=\begin{pmatrix}\alpha&\beta\\ \bar\beta&\bar\alpha\end{pmatrix},
\label{eq:nmhvblock}
\end{equation}
with $g_x=\Gamma_1(\PT(x))=2X_h(x)$, $\alpha=\Gamma_1^{\rm hol}(\PT(\bar x),\PT(y))$ and
$\beta=\Gamma_1^{\rm hol}(\PT(\bar x),\PT(\bar y))$. The singular values of $B$ are $|\alpha|+|\beta|$ and
$\big||\alpha|-|\beta|\big|$, so the matrix is positive semidefinite exactly when $|\alpha|+|\beta|\le\sqrt{g_xg_y}$. In four
dimensions the BCJ floor for $2\to4$ kinematics is therefore this single inequality between the two conjugate pairs of NMHV
solutions. The largest value of $(|\alpha|+|\beta|)/\sqrt{g_xg_y}$ at the $2\to4$ points we sampled is $0.999$, and the
minimizations of Sec.~\ref{sec:spectra} probe the inequality where it is nearly saturated. In five or more dimensions there are no helicity sectors. The genus-one pairings of
Parke-Taylor vectors at different solutions then do not vanish, with typical values of $10^{-3}$ to $10^{-2}$ for unit
vectors in $D=5$, 6 and 10, and the floor couples all three conjugate pairs.

\section{Color loops and the genus at six points}
\label{app:genus}

The genus expansion of Sec.~\ref{sec:expansion} is 't~Hooft's counting of powers of $N$~\cite{tHooft:1973alw}, applied to a single
pair of traces. Here we draw it in the double-line notation of the large-$N$ literature~\cite{Coleman:1985rnk,Manohar:1998xv,Srednicki:2007qs,Schwartz:2014sze}
and work it out for six gluons. The conventions are those of Sec.~\ref{sec:colour}: the U($N$) generators are normalized to
$\Tr(T^aT^b)=\delta^{ab}$, with $a=0,\dots,N^2-1$ and $T^0=N^{-1/2}\mathbf 1$, and obey the Fierz identity
$\sum_{a=0}^{N^2-1}T^a_{ij}T^a_{kl}=\delta_{il}\delta_{jk}$. Reference~\cite{Srednicki:2007qs} uses the same normalization and
labels the U(1) generator $a=N^2$.

In the double-line notation every fundamental index runs along a line, and the generator $T^{a_m}_{ij}$ of gluon $m$ is a
pair of lines that carry its row index $i$ and its column index $j$. In the trace $t_\sigma^a$ the column index of each
generator is the row index of the next one, so the $n$ double lines meet at a vertex in the cyclic order of $\sigma$. The
complex conjugate $\overline{t_\tau^a}$ is a second vertex. By Hermiticity it equals $t_{\tau^R}^a$, so its cyclic order is
that of $\tau^R$. With $\overline{T^a_{kl}}=T^a_{lk}$ the Fierz identity reads
$\sum_{a=0}^{N^2-1}T^a_{ij}\overline{T^a_{kl}}=\delta_{ik}\delta_{jl}$, so the sum over $a_m$ joins the double line of gluon
$m$ at one vertex to that at the other, row index to row index and column index to column index. Every index line then
closes into a loop with a free sum $\sum_{i=1}^N\delta_{ii}=N$, and by the contraction rule of Sec.~\ref{sec:colour} the loops
are the cycles of $\hat\sigma\hat\tau^{-1}$. Hence
\begin{equation}
\sum_{a_1,\dots,a_n=0}^{N^2-1}t_\sigma^a\,\overline{t_\tau^a}=N^{F},\qquad F=c(\hat\sigma\hat\tau^{-1}),
\label{eq:dlsum}
\end{equation}
which is Eq.~\eqref{eq:CN}, since $C_N$ is real and symmetric. The double-line diagram is a vacuum diagram with $V=2$
vertices, $E=n$ propagators and $F$ index loops. Gluing a disk into every index loop turns it into a closed orientable
surface whose faces are the loops, and Euler's formula $V-E+F=2-2g$~\cite{tHooft:1973alw,Coleman:1985rnk,Manohar:1998xv,Srednicki:2007qs,Schwartz:2014sze} fixes its
genus,
\begin{equation}
2-n+c(\hat\sigma\hat\tau^{-1})=2-2g ,
\label{eq:euler}
\end{equation}
so that $C_N[\sigma,\tau]=N^{n-2g}$. This is the surface of Sec.~\ref{sec:expansion} described from the other side. There the
two traces are its faces and the color loops its vertices; here the traces are the vertices and the color loops the
faces.

Every diagram has at least one index loop, and $n-F=2g$ is even. Hence $F\ge1$ for odd $n$ and $F\ge2$ for even $n$, and
\begin{equation}
0\le g\le g_{\max}=\Big\lfloor\frac{n-1}2\Big\rfloor .
\label{eq:gmax}
\end{equation}
Every ordering reaches the upper bound with its reverse. For $\tau=\sigma^R$ the conjugate trace is
$\overline{t_{\sigma^R}^a}=t_\sigma^a$, so both vertices carry the cyclic order of $\sigma$, and since
$\widehat{\sigma^R}=\hat\sigma^{-1}$ the index loops are the cycles of
\begin{equation}
\hat\sigma\,\widehat{\sigma^R}^{\,-1}=\hat\sigma^{2},\qquad
c(\hat\sigma^2)=\begin{cases}1,& n\ \text{odd},\\ 2,& n\ \text{even}.\end{cases}
\label{eq:topgenus}
\end{equation}
The permutation $\hat\sigma^2$ moves every gluon two places along $\sigma$. For odd $n$ it is a single cycle, and for even
$n$ it splits into the gluons at the odd and at the even positions of $\sigma$. The lowest power of $N$ in the color matrix
is therefore $N$ for odd $n$ and $N^2$ for even $n$.

\begin{figure*}
\includegraphics[width=0.86\textwidth]{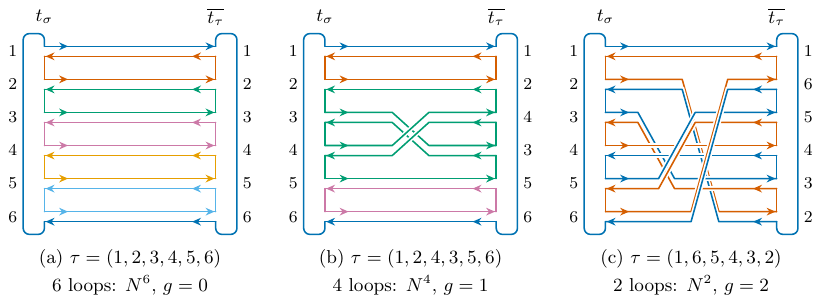}
\caption{Double-line diagrams of the color factor $C_N[\sigma,\tau]$ of six gluons for $\sigma=(1,2,3,4,5,6)$. In each panel the trace $t_\sigma$ is on the left and the complex conjugate of the trace
$t_\tau$ on the right, with the gluons listed in the order of the trace and the outer lines closing the traces. Each gluon
is a double line, and each closed index line, drawn in its own color, gives a factor $N$. The arrows show the direction of
the index lines at both traces. (a) $\tau=\sigma$: six loops, a sphere. (b) $\tau=(1,2,4,3,5,6)$: four loops, a torus.
(c) $\tau=\sigma^R$: two loops, genus two.}
\label{fig:genus}
\end{figure*}

Figure~\ref{fig:genus} shows the six-gluon case for $\sigma=(1,2,3,4,5,6)$. For $\tau=\sigma$ the six double lines run side by side, the index loops are the six gaps between
neighboring double lines, counted around the circle, and the surface is a sphere. For $\tau=(1,2,4,3,5,6)$, which exchanges
gluons 3 and 4, two double lines cross and three of the loops merge into one. Then $\hat\sigma\hat\tau^{-1}=(3\,5\,4)$ has
four cycles, and the surface is a torus. For the reversed ordering $\tau=\sigma^R=(1,6,5,4,3,2)$ only the two loops of
$\hat\sigma^2=(1\,3\,5)(2\,4\,6)$ remain, and the surface has genus two, the largest possible for six gluons.

Let $d_g(n)$ be the number of orderings $\tau$ that form a genus-$g$ pair with a given ordering $\sigma$, its genus-$g$
partners. It is the same for every
ordering, because relabeling the gluons does not change the number of loops. Each ordering of six gluons has one partner at
genus zero, itself, $d_1(6)=35$ at genus one and $d_2(6)=84$ at genus two, so every row of the six-gluon color matrix sums to
\begin{equation}
\sum_{\tau\in\mathcal O_6}C_N[\sigma,\tau]=N^6+35N^4+84N^2 .
\label{eq:row6}
\end{equation}
The genus-one partners arise from $\sigma$ by exchanging two blocks of consecutive gluons, as in panel (b) of
Fig.~\ref{fig:genus}. Two neighboring blocks are fixed by three cuts of the circle of $\sigma$, which gives $\binom63=20$
partners, and two blocks that are not neighbors by four cuts, which gives $\binom64=15$. For example, $(1,4,5,2,3,6)$
exchanges the blocks $\{2,3\}$ and $\{4,5\}$, and $(1,5,3,4,2,6)$ the blocks $\{2\}$ and $\{5\}$. The other 84 orderings,
the reverse among them, have genus two.

The same counting appears in $\mathcal N=4$ super-Yang-Mills theory, in the free two-point function of the chiral primary
operator $\Tr Z^n$ built from a complex adjoint scalar $Z$. Its propagator, $\langle Z_{ij}\overline{Z_{kl}}\rangle=
\delta_{ik}\delta_{jl}$, is the color sum over one gluon above. We label the fields of $\Tr Z^n$ by $1,\dots,n$ in cyclic order
and each field of $\overline{\Tr Z^n}$ by its Wick partner. The labels of the second trace then form an ordering $\tau$, the
$n$ contractions that differ by a rotation give the same $\tau$, and each contraction is the double-line diagram of
$\sigma=(1,\dots,n)$ and $\tau$. Hence
\begin{equation}
\begin{aligned}
&\big\langle\Tr Z^n\,\overline{\Tr Z^n}\big\rangle=n\sum_{\tau\in\mathcal O_n}C_N[\sigma,\tau]\\
&\qquad=\frac1{n+1}\Big[\prod_{k=0}^{n}(N+k)-\prod_{k=0}^{n}(N-k)\Big].
\end{aligned}
\label{eq:bmn}
\end{equation}
The closed form is Eq.~(2.4) of Ref.~\cite{Kristjansen:2002bb}, where it was derived with matrix-model techniques. As the distribution of
the number of cycles of $\hat\sigma\beta$ over the $n$-cycles $\beta$ it had been found by Zagier~\cite{Zagier1995OnTD}. At $n=6$ it
reproduces Eq.~\eqref{eq:row6}. Expanding the two products in powers of $N$ gives the number of partners at every genus,
\begin{equation}
d_g(n)=\frac{2}{n(n+1)}\genfrac{[}{]}{0pt}{}{n+1}{n-2g},
\label{eq:dg}
\end{equation}
where $\genfrac{[}{]}{0pt}{}{m}{k}$ is the coefficient of $N^k$ in $\prod_{j=0}^{m-1}(N+j)$, a Stirling number of the first kind,
which counts the permutations of $m$ objects with $k$ cycles. In particular, $d_1(n)=\binom{n+1}4$. The genus expansion of
this correlator was central to the comparison of $\mathcal N=4$
super-Yang-Mills theory with strings on a plane wave, and its genus-one term was counted there by dividing the $n$
contractions into three or four groups, $\binom n3+\binom n4=\binom{n+1}4$~\cite{Kristjansen:2002bb,Constable:2002hw}. These groups are the blocks
exchanged above.

The counts limit the interference terms of Eq.~\eqref{eq:Hg}. Since
$2|\overline{A_\sigma}A_\tau|\le|A_\sigma|^2+|A_\tau|^2$, any vector of partial amplitudes obeys $|H_g|\le d_g(n)L$. Powers of
$1/N^2$ alone therefore do not make subleading color small. For SU(3) the ratio $d_1(n)/N^2$ is $5/9$ for four gluons, but
$15/9$ for five and $35/9$ for six. The bounds are attained together by the vector whose entries are all equal. It is the
eigenvector of $C_N$ with the largest eigenvalue, the common row sum of $C_N$, and for six gluons and SU(3) it gives
$r=160/27\approx5.9$. U(1) decoupling, $\sum_{\sigma\in\mathcal O_n}A_\sigma=0$, makes every amplitude orthogonal to this vector.

For six gluons Eq.~\eqref{eq:Hg} gives $A^\dagger C_NA=N^6H_0+N^4H_1+N^2H_2$. U(1) decoupling sets
$\Gamma_2=H_0+H_1+H_2=0$, and Eq.~\eqref{eq:partial} keeps a single correction,
\begin{equation}
r=\Big(1-\frac1{N^2}\Big)\Big(1+\frac{\Gamma_1}{N^2L}\Big),
\label{eq:r6}
\end{equation}
with $\Gamma_1=L+H_1=-H_2$. Six-gluon MHV amplitudes stay far inside the bounds $|H_1|\le35L$ and $|H_2|\le84L$. By
Eq.~\eqref{eq:r6} the floor~\eqref{eq:floor} and the ceiling~\eqref{eq:band} state that
$0\le\Gamma_1\le\frac32L$, that is,
\begin{equation}
-L\le H_1\le\tfrac12L,\qquad -\tfrac32L\le H_2\le0 ,
\label{eq:window6}
\end{equation}
with $(H_0,H_1,H_2)=(L,-L,0)$ at the planar events of the floor and $(L,\frac12L,-\frac32L)$ at the octahedral events of
the ceiling. The 35 genus-one and 84 genus-two partners of each ordering therefore interfere almost completely
destructively, and what remains of their interference confines $r_{\rm MHV}$ to $8/9\le r_{\rm MHV}\le28/27$ for SU(3).

\section{Color factors of interfering diagrams}
\label{app:interference}

Here we derive what Sec.~\ref{sec:kkderivation} uses about the interference of two cubic diagrams: the color factors with six
and with seven gluons, and the vanishing of the top-genus form for every odd $n\ge5$.

\begin{figure}
\includegraphics[width=0.95\columnwidth]{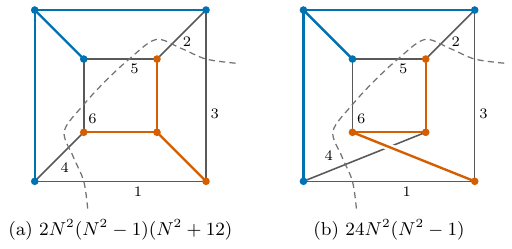}
\caption{The two vacuum diagrams with eight vertices in which every loop has at least four lines, with their color factors up
to a sign. They are the only interference terms of six gluons that contain the quartic Casimir. The dashed curve cuts the
lines of the six gluons and separates the two cubic diagrams (blue and orange). In (a) these are the terms $(i,j)=(1,4)$ and
$(2,5)$ of $u$ in Eq.~\eqref{eq:udef}.}
\label{fig:quartic}
\end{figure}
With the adjoint generators $(\mathbf T^a)_{bc}=-i\sqrt2f^{abc}$ of Sec.~\ref{sec:colourops} and $C_A=2N$, a loop of four lines
is [Eq.~(42) of Ref.~\cite{vanRitbergen:1998pn}]
\begin{equation}
\begin{aligned}
&\Tr(\mathbf T^a\mathbf T^b\mathbf T^c\mathbf T^d)\\
&\quad=d_A^{abcd}+\frac{C_A}3\sum_{e=1}^{N^2-1}\big(f^{ade}f^{bce}-f^{abe}f^{cde}\big).
\end{aligned}
\label{eq:box}
\end{equation}
With six gluons the joined diagram has eight vertices. If it has a loop of two or three lines, a factor $C_A$ comes out and six
vertices remain, so the color factor is a multiple of $C_A^4(N^2-1)$. Otherwise its smallest loop has four lines. The other
four vertices then form a second loop of four lines, and four lines join the two loops. They may or may not cross, which gives
the two diagrams of Fig.~\ref{fig:quartic}. By Eq.~\eqref{eq:box} their color factors are
\begin{equation}
\begin{aligned}
\text{(a)}\quad&d_{44}+\tfrac1{12}C_A^4(N^2-1)\\
&\quad=2N^2(N^2-1)(N^2+12),\\
\text{(b)}\quad&d_{44}-\tfrac1{24}C_A^4(N^2-1)=24N^2(N^2-1),
\end{aligned}
\label{eq:cube}
\end{equation}
where $d_{44}=\sum_{a,b,c,d=1}^{N^2-1}d_A^{abcd}d_A^{abcd}=\frac23N^2(N^2-1)(N^2+36)$ is $2^4$ times the value for $C_A=N$ in
Refs.~\cite{vanRitbergen:1997va,Czakon:2004bu}. Up to a common sign, a pair of diagrams that joins to (a) contributes 2 to $L$
and 24 to $\Gamma_1$, a pair that joins to (b) contributes 24 to $\Gamma_1$ and nothing to $L$, and no other pair contributes to
$\Gamma_1$. We can then count the rows of $u$ and $v$ at six points in Table~\ref{tab:spectra}. Each of the nine diagrams of
$u$ in Eq.~\eqref{eq:udef} gives 16 with itself, (a) with the four diagrams that differ from it in both $i$ and $j$, and zero
with the other four, so $L(u)=9\cdot16+36\cdot2=216$ and $\Gamma_1(u)=36\cdot24=864$. Each of the 24 half-ladders of $v$ gives (a)
with one half-ladder and (b) with four, for $\omega=(2,3,4,5)$ with $(4,5,2,3)$ and with $(4,5,3,2)$, $(5,3,4,2)$, $(5,4,2,3)$ and
$(5,4,3,2)$. Hence $\Gamma_1(v)=24\cdot5\cdot24=2880$. With $L(v)=1680$ the ratios $\Gamma_1/L$ are $4$ and $12/7$, as in
Table~\ref{tab:spectra}.

With seven gluons the joined diagram has ten vertices. A loop of five lines is reduced to loops of four lines. A loop of two or
three lines, and the tree diagrams in Eq.~\eqref{eq:box}, give a factor $C_A$ and a diagram with eight vertices. This leaves
$d_A^{abcd}$ in place of a loop of four lines. The other six vertices are joined by seven lines, so they contain a loop of at
most four lines, which gives a factor $C_A$ or a second tensor. In the latter case two vertices lie between the tensors. If
two lines of a vertex end on the same tensor, the result is zero. Otherwise four lines connect the tensors, and a gluon is
exchanged between two of them. Since the tensors are symmetric, all six pairs $i,j$ of these lines give the same result, and
color conservation,
$(\sum_{i=1}^4\mathbf T_i)^2=4C_A+12\,\mathbf T_i\cdot\mathbf T_j=0$, fixes it, $\mathbf T_i\cdot\mathbf T_j=-\frac13C_A$
[Eq.~(102) of Ref.~\cite{vanRitbergen:1998pn}]. Every color sum of seven gluons is therefore $C_A$ times a combination of
$C_A^4(N^2-1)$ and $d_{44}$.

We now turn to the top-genus form $H_{(n-1)/2}$, the sum of $\overline{A_\sigma}A_\tau$ over the pairs of orderings with a single
color loop, and show that it vanishes on the KK subspace for every odd $n\ge5$. Let us read two orderings $\sigma$ and $\tau$
from gluon 1. For $a,b=2,\dots,n$ we set $J_{ab}=1$ if $a$ stands before $b$ in $\sigma$ and behind it in $\tau$, $J_{ab}=-1$ in
the opposite case, and $J_{ab}=0$ if the two orderings agree. In the double-line diagram, drawn as in Fig.~\ref{fig:genus}, the
lines of $a$ and $b$ cross if $J_{ab}\ne0$, and these crossings determine the number $F$ of index loops. To see this, we let
momenta $p_1,\dots,p_n$ with $\sum_{a=1}^{n}p_a=0$ flow through the double lines from $t_\sigma$ to $\overline{t_\tau}$. Let $x_a$ be
the sum of the momenta of the gluons from 1 to $a$ in the order of $\sigma$, and $y_a$ the same in the order of $\tau$. These
are the region momenta of the gaps below gluon $a$ on the two sides, and those of the gaps above it are $x_a-p_a$ and
$y_a-p_a$. A gluon $b$ contributes to only one of $x_a$ and $y_a$ if its line crosses that of $a$, so
\begin{equation}
y_a-x_a=\sum_{b=2}^{n}J_{ab}\,p_b .
\label{eq:mismatch}
\end{equation}
If the right-hand side vanishes for every $a$, the region momenta agree at the two ends of every index line and are therefore
constant along every index loop. Conversely, any choice of one region momentum for each of the $F$ loops gives such momenta
$p_a$, each the difference of the region momenta below and above its gluon, and only a common shift of all region momenta has
no effect. The solutions of $\sum_{b=2}^{n}J_{ab}\,p_b=0$ thus form a space of $F-1$ dimensions, and the antisymmetric matrix
$J$ has
\begin{equation}
{\rm rank}\,J=n-1-(F-1)=n-F=2g .
\label{eq:rankJ}
\end{equation}
\begin{figure}
\includegraphics[width=\columnwidth]{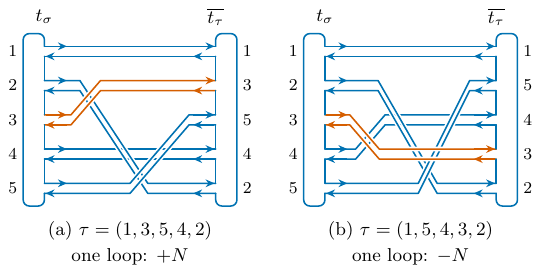}
\caption{Two double-line diagrams of five gluons that cancel in the top-genus form, drawn as in Fig.~\ref{fig:genus} with
$\sigma=(1,2,3,4,5)$. They differ only in the place of gluon 3 (orange) in $\tau$, which the commutator with $T_3$ puts (a)
before and (b) behind gluons 5 and 4, with opposite signs. Each of them is a single index loop.}
\label{fig:cancel}
\end{figure}
In Fig.~\ref{fig:genus} no lines cross in (a), one pair crosses in (b), and all ten pairs of the gluons $2,\dots,6$ cross in (c),
and $J$ has rank 0, 2 and 4. A single loop requires odd $n$, and $J$ is then invertible. Following the loop once around, we
find the region momenta for any given integers $y_a-x_a$, and they are integers again. The inverse of $J$ is therefore an
integer matrix as well, and $\det J=\pm1$. As the square of the Pfaffian it is $\det J=1$. The same criterion for a single
index loop is used in noncommutative field theory~\cite{Minwalla:1999px}. For odd $n$ the top-genus form is thus the sum of
$\overline{A_\sigma}A_\tau\det J$ over all $\sigma$ and $\tau$.

In the half-ladder~\eqref{eq:halfladder} the commutator with $T_i$ puts gluon $i$ to the left of all gluons inside it, with
the sign $\kappa_i=1$, or to their right, with the sign $\kappa_i=-1$. The order of two gluons is thus fixed by one sign, that
of the gluon with the outer commutator. If $\tau$ is a trace of a second half-ladder, with signs $\kappa'_i$, every entry of
$J$ is half the sum or the difference of a $\kappa$ and a $\kappa'$. Hence $\det J$ is a polynomial of degree $n-1$ in the
$2(n-2)$ signs, and each of its terms lacks at least one of them if $n>3$. The two values of the missing sign cancel in the
top-genus form of the two half-ladders,
\begin{equation}
\sum_{\kappa,\kappa'=\pm1}\Big(\prod_{i=2}^{n-1}\kappa_i\kappa'_i\Big)\det J(\kappa,\kappa')=0\qquad(n>3),
\label{eq:signsum}
\end{equation}
and the top-genus form vanishes on the KK subspace, which the half-ladders span. Figure~\ref{fig:cancel} shows the simplest
case. For five gluons and two half-ladders $\Tr(T_1[T_2,[T_3,[T_4,T_5]]])$ the determinant is
$\frac1{16}(\kappa_2-\kappa'_2)^2(\kappa_4-\kappa'_4)^2$. There is a single loop if gluon 2 changes sides between the two traces
and gluon 4 does, too, no matter where gluon 3 is. The two terms of the commutator with $T_3$ therefore cancel.

\section{Proofs of the color identities}
\label{app:coloridentities}

Here we prove Eq.~\eqref{eq:bilinear} and the dressed eikonal insertion~\eqref{eq:insert} of Sec.~\ref{sec:colourops}
and the pairing identity~\eqref{eq:polarized} of Sec.~\ref{sec:pairing}, and we recall how the four relations of
Eq.~\eqref{eq:colourops} follow in our normalization.

\subsection{Color matrix and dressed factors}
\label{app:colormatrix}

The proof of Eq.~\eqref{eq:bilinear} has three steps.

\emph{Step 1 (color matrix).} The reversed ordering $\sigma^R$ corresponds to $\hat\sigma^{-1}$, so the contraction rule
$\ang{t_\sigma,t_\rho}=N^{c(\hat\sigma\hat\rho)}$ gives
\begin{equation*}
\begin{aligned}
\ang{t_{\sigma^R},t_\tau}&=N^{c(\hat\sigma^{-1}\hat\tau)}=N^{c(\hat\tau\hat\sigma^{-1})}\\
&=N^{c(\hat\sigma\hat\tau^{-1})}=C_N[\sigma,\tau].
\end{aligned}
\end{equation*}
The second equality holds because $\hat\tau\hat\sigma^{-1}=\hat\sigma(\hat\sigma^{-1}\hat\tau)\hat\sigma^{-1}$ is conjugate to
$\hat\sigma^{-1}\hat\tau$, the third because $\hat\sigma\hat\tau^{-1}$ is the inverse of $\hat\tau\hat\sigma^{-1}$. Conjugation
and inversion do not change the number of cycles. The last equality is Eq.~\eqref{eq:CN}.

\emph{Step 2 (bilinearity).} The color sum $\ang{\cdot,\cdot}$ is bilinear, since it contains no complex conjugation. Hence
\begin{equation*}
\begin{aligned}
&\sum_{\sigma,\tau\in\mathcal O_n}\PT_\sigma(w)\,\ang{t_{\sigma^R},t_\tau}\,\PT_\tau(z)\\
&\quad=\Big\langle\sum_{\sigma\in\mathcal O_n}\PT_\sigma(w)\,t_{\sigma^R},\,\sum_{\tau\in\mathcal O_n}\PT_\tau(z)\,t_\tau\Big\rangle\\
&\quad=\Big\langle\sum_{\sigma\in\mathcal O_n}\PT_\sigma(w)\,t_{\sigma^R},\,\mathcal P_n(z)\Big\rangle .
\end{aligned}
\end{equation*}

\emph{Step 3 (relabeling).} The map $\sigma\mapsto\sigma^R$ is a bijection of $\mathcal O_n$. Substituting $\sigma=\rho^R$ and
using $\PT_{\rho^R}=(-1)^n\PT_\rho$ from Eq.~\eqref{eq:PT}, we obtain
\begin{equation*}
\begin{aligned}
&\sum_{\sigma\in\mathcal O_n}\PT_\sigma(w)\,t_{\sigma^R}=\sum_{\rho\in\mathcal O_n}\PT_{\rho^R}(w)\,t_\rho\\
&\quad=(-1)^n\sum_{\rho\in\mathcal O_n}\PT_\rho(w)\,t_\rho=(-1)^n\mathcal P_n(w).
\end{aligned}
\end{equation*}
Inserting the results of Steps 1 and 3 into that of Step 2 gives Eq.~\eqref{eq:bilinear}.

\subsection{Standard relations for color operators}
\label{app:standard}

The four relations of Eq.~\eqref{eq:colourops} are standard~\cite{Catani:1996vz,vanRitbergen:1998pn}, and we only indicate
how they follow in our normalization. Since $T^0$ commutes with every matrix, the structure constants vanish when one of
their indices is 0, and the commutator of Sec.~\ref{sec:colour} gives $\sum_{b=0}^{N^2-1}(\mathbf T^c)_{be}\,T^b=[T^c,T^e]$.
The map $\Theta(x)=\sum_{b=0}^{N^2-1}x_bT^b$ from adjoint vectors to $N\times N$ matrices therefore turns $\mathbf T^c$ into
the commutator with $T^c$,
\begin{equation}
\Theta(\mathbf T^cx)=[T^c,\Theta(x)] .
\label{eq:adjmap}
\end{equation}
Since the $T^b$ form a basis of the $N\times N$ matrices, $\Theta$ is invertible, so identities among nested commutators are
identities among the $\mathbf T$'s, and the Fierz identity sums them in the form $\sum_{c=0}^{N^2-1}T^cXT^c=\Tr(X)\mathbf 1$. The
first relation is the antisymmetry of $(\mathbf T^c)_{be}=-i\sqrt2f^{cbe}$ in $b$ and $e$, applied to the summed index of
gluon $k$. For the second, $\mathbf T^c_k$ replaces $T^{a_k}$ in the trace $t_\sigma$ by $-[T^c,T^{a_k}]$, and the sum of these
replacements over $k$ is minus the trace of the commutator of $T^c$ with the product of all the generators, which vanishes.
For the third, the Fierz identity gives $\sum_{c=0}^{N^2-1}[T^c,[T^c,X]]=2NX-2\Tr(X)\mathbf 1$, and for $X=\Theta(x)$ the right
side is $2N\,\Theta(x-P_0x)$, because $\Tr(X)\mathbf 1=Nx_0T^0$. For the last, it gives
$\sum_{c=0}^{N^2-1}[T^c,[T^d,[T^c,X]]]=N[T^d,X]$: of the eight products in the expansion, six cancel in pairs and the two with
$T^cT^c$ remain. Since $\mathbf T^0=0$, the sums over $c$ may be restricted to $c=1,\dots,N^2-1$, and Eq.~\eqref{eq:adjmap}
turns the last two results into the Casimir relation with $C_A=2N$ and the triple product with $\frac12C_A=N$.

\subsection{The dressed eikonal insertion}
\label{app:insertion}

Here we prove Eq.~\eqref{eq:insert} for every $m\ge3$, distinct $x\in\mathbb C^m$ and every gluon $p$. The proof has four steps.

\emph{Step 1 (bijection).} Every ordering $\sigma\in\mathcal O_m$ arises exactly once from a pair $(\sigma',j)$, where
$\sigma'\in\mathcal O_{m-1}$ is an ordering of the other gluons and $j$ is the right-hand neighbor of $p$ in $\sigma$. Deleting
$p$ from $\sigma$ gives $\sigma'=\sigma\setminus p$, and inserting $p$ immediately before $j$ gives $\sigma$ back, as the count
$(m-2)!\,(m-1)=(m-1)!$ confirms. Let $i$ be the left-hand neighbor of $j$ in $\sigma'$, so that $\sigma=(\dots,i,p,j,\dots)$.

\emph{Step 2 (eikonal identity).} Equation~\eqref{eq:insertPT} with $a=i$ and $b=j$ gives
$\PT_\sigma(x)=\PT_{\sigma'}(\hat x)\,[e_j(x_p)-e_i(x_p)]$. Summing over $\sigma'$ and $j$, we obtain
\begin{equation}
\begin{aligned}
\mathcal P_m(x)&=\sum_{\sigma'\in\mathcal O_{m-1}}\PT_{\sigma'}(\hat x)\\
&\quad\times\sum_{j=1,\,j\ne p}^{m}\big[e_j(x_p)-e_i(x_p)\big]\,t_{(\dots,i,p,j,\dots)} .
\end{aligned}
\label{eq:insertsorted}
\end{equation}

\emph{Step 3 (eikonal factors).} We fix $\sigma'$ and a gluon $j$ with left-hand neighbor $i$ and right-hand neighbor $k$, so that
$\sigma'=(\dots,i,j,k,\dots)$. The factor $e_j(x_p)$ occurs in exactly two terms of the inner sum. It comes with a plus sign
from the insertion immediately before $j$, which gives $(\dots,i,p,j,k,\dots)$, and with a minus sign from the insertion
immediately after $j$, which gives $(\dots,i,j,p,k,\dots)$. Its coefficient is
\begin{equation}
\begin{aligned}
&\Tr\big(\cdots T^{a_i}\,T^{a_p}T^{a_j}\,T^{a_k}\cdots\big)\\
&\qquad-\Tr\big(\cdots T^{a_i}\,T^{a_j}T^{a_p}\,T^{a_k}\cdots\big)\\
&\quad=\Tr\big(\cdots T^{a_i}\,[T^{a_p},T^{a_j}]\,T^{a_k}\cdots\big),
\end{aligned}
\label{eq:tracediff}
\end{equation}
that is, $t_{\sigma'}$ with $T^{a_j}$ replaced by $[T^{a_p},T^{a_j}]$. For $m\ge3$ the gluons $j$ and $k$ differ, so the two
insertions are in different gaps of $\sigma'$. Running over all $j$ uses each of the $m-1$ gaps exactly twice, once for each of
its ends, so this accounts for every term. Grouped in this way, Eq.~\eqref{eq:insertsorted} becomes
\begin{equation}
\begin{aligned}
\mathcal P_m(x)&=\sum_{\sigma'\in\mathcal O_{m-1}}\PT_{\sigma'}(\hat x)\sum_{j=1,\,j\ne p}^{m}e_j(x_p)\\
&\quad\times\big[t_{(\dots,i,p,j,k,\dots)}-t_{(\dots,i,j,p,k,\dots)}\big],
\end{aligned}
\label{eq:insertgrouped}
\end{equation}
with $i$ and $k$ the neighbors of $j$ in $\sigma'$.

\emph{Step 4 (color operator).} The commutator of Sec.~\ref{sec:colour} and the adjoint generators
$(\mathbf T^{a_p})_{a_je}=-i\sqrt2f^{a_pa_je}$ give
\begin{equation}
\begin{aligned}
[T^{a_p},T^{a_j}]&=i\sqrt2\sum_{e=1}^{N^2-1}f^{a_pa_je}\,T^e\\
&=-\sum_{e=1}^{N^2-1}(\mathbf T^{a_p})_{a_je}\,T^e .
\end{aligned}
\label{eq:commutator}
\end{equation}
The replacement in Step 3 is therefore $-\mathbf T^{a_p}_j$ acting on $t_{\sigma'}$, where the label $a_p$ of the operator becomes
the index of gluon $p$. With this, Eq.~\eqref{eq:insertgrouped} reads
\begin{equation}
\mathcal P_m(x)=-\!\!\sum_{\sigma'\in\mathcal O_{m-1}}\!\!\PT_{\sigma'}(\hat x)\sum_{j=1,\,j\ne p}^{m}\!e_j(x_p)\,\mathbf T^{a_p}_j\,t_{\sigma'} .
\label{eq:insertacted}
\end{equation}
Neither $e_j(x_p)$ nor $\mathbf T^{a_p}_j$ depends on $\sigma'$. We can take both out of the sum over $\sigma'$, which is then
$\sum_{\sigma'\in\mathcal O_{m-1}}\PT_{\sigma'}(\hat x)\,t_{\sigma'}=\mathcal P_{m-1}(\hat x)$, so
\begin{equation}
\mathcal P_m(x)=-\sum_{j=1,\,j\ne p}^{m}e_j(x_p)\,\mathbf T^{a_p}_j\,\mathcal P_{m-1}(\hat x),
\label{eq:insertsummed}
\end{equation}
and $-e_j(x_p)=-1/(x_p-x_j)=1/(x_j-x_p)$. This is Eq.~\eqref{eq:insert}.

\subsection{The pairing identity}
\label{app:pairingproof}

Here we prove Eq.~\eqref{eq:polarized} for two configurations $w$ and $z$ of $n\ge3$ gluons, each with distinct entries, that
differ in at most one entry. If $w=z$, it is the holomorphic color sum~\eqref{eq:holo}. Otherwise we may assume that they
differ in gluon $n$. A relabeling $\pi$ of the gluons in both configurations only permutes the orderings. With
$(z\circ\pi)_i=z_{\pi(i)}$ and $\pi\sigma=(\pi(\sigma_1),\dots,\pi(\sigma_n))$ it gives $\PT_\sigma(z\circ\pi)=\PT_{\pi\sigma}(z)$
and $C_N[\sigma,\tau]=C_N[\pi\sigma,\pi\tau]$, so neither side of Eq.~\eqref{eq:polarized} changes. We write $w=(x,u)$ and
$z=(x,v)$ with $x\in\mathbb C^m$, $m=n-1$ and $u\ne v$.

\emph{Three gluons.} Let $n=3$. Since $\PT_{(132)}(y)=-\PT_{(123)}(y)$ for every $y$, both sides are multiples of
$P=\PT_{(123)}(w)\,\PT_{(123)}(z)$. With
$C_N=\big(\begin{smallmatrix}N^3&N\\N&N^3\end{smallmatrix}\big)$ as in Sec.~\ref{sec:holo},
\begin{equation}
\begin{aligned}
&\sum_{\sigma,\tau\in\mathcal O_3}\PT_\sigma(w)\,C_N[\sigma,\tau]\,\PT_\tau(z)\\
&\quad=(N^3-N-N+N^3)\,P=\mathcal N_3\cdot2P\\
&\quad=\mathcal N_3\sum_{\sigma\in\mathcal O_3}\PT_\sigma(w)\,\PT_\sigma(z) .
\end{aligned}
\label{eq:pairbase}
\end{equation}
For $n\ge4$ the proof has three steps.

\emph{Step 1 (left side).} By Eq.~\eqref{eq:bilinear} the left side of Eq.~\eqref{eq:polarized} is
$(-1)^n\ang{\mathcal P_n(w),\mathcal P_n(z)}$. Equation~\eqref{eq:insert} for gluon $n$ expresses both factors through the same
$\mathcal P_m=\mathcal P_m(x)$,
\begin{equation}
\begin{aligned}
\mathcal P_n(w)&=-\sum_{k=1}^{m}e_k(u)\,\mathbf T^{a_n}_k\mathcal P_m,\\
\mathcal P_n(z)&=-\sum_{l=1}^{m}e_l(v)\,\mathbf T^{a_n}_l\mathcal P_m .
\end{aligned}
\label{eq:pairinsert}
\end{equation}
We insert both and sum over the color index of gluon $n$, where $\mathbf T^0=0$ leaves only $c=1,\dots,N^2-1$. The first relation
in Eq.~\eqref{eq:colourops} then moves $\mathbf T^c_k$ to the right,
\begin{equation}
\begin{aligned}
&(-1)^n\ang{\mathcal P_n(w),\mathcal P_n(z)}\\
&\quad=(-1)^n\sum_{k,l=1}^{m}e_k(u)\,e_l(v)\sum_{c=1}^{N^2-1}\ang{\mathbf T^c_k\mathcal P_m,\mathbf T^c_l\mathcal P_m}\\
&\quad=(-1)^{n+1}\sum_{k,l=1}^{m}e_k(u)\,e_l(v)\,\ang{\mathcal P_m,\mathbf T_k\cdot\mathbf T_l\,\mathcal P_m} ,
\end{aligned}
\label{eq:pairleft}
\end{equation}
which is Eq.~\eqref{eq:pairLHS}.

\emph{Step 2 (right side).} In $w$ and in $z$ gluon $n$ has the same neighbors in $\sigma$ and leaves the same
$\sigma\setminus n$. Equation~\eqref{eq:insertPT}, applied to both, therefore gives
\begin{equation}
\begin{aligned}
\PT_\sigma(w)\,\PT_\sigma(z)&=\PT_{\sigma\setminus n}(x)^2\sum_{k=1}^{m}c_k[\sigma]\,e_k(u)\\
&\quad\times\sum_{l=1}^{m}c_l[\sigma]\,e_l(v),
\end{aligned}
\label{eq:pairproduct}
\end{equation}
with the coefficients of Sec.~\ref{sec:holo}: $c_k[\sigma]=+1$ ($-1$) if gluon $n$ immediately precedes (follows) gluon $k$ in
$\sigma$, and $c_k[\sigma]=0$ otherwise. Summing over $\sigma$, we write the right side of Eq.~\eqref{eq:polarized} as
\begin{equation}
\begin{aligned}
&\mathcal N_n\sum_{\sigma\in\mathcal O_n}\PT_\sigma(w)\,\PT_\sigma(z)\\
&\quad=\mathcal N_n\sum_{k,l=1}^{m}e_k(u)\,e_l(v)\,\Pi_{kl},\\
&\Pi_{kl}=\sum_{\sigma\in\mathcal O_n}c_k[\sigma]\,c_l[\sigma]\,\PT_{\sigma\setminus n}(x)^2 .
\end{aligned}
\label{eq:pairright}
\end{equation}
For $k=l$, each ordering $\sigma'\in\mathcal O_m$ of the other gluons has exactly two insertions of gluon $n$ next to gluon
$k$, one on each side, and $c_k[\sigma]^2=1$ for both. For $k\ne l$ the product $c_k[\sigma]\,c_l[\sigma]$ differs from zero only if
gluon $n$ is adjacent to both, that is, for $\sigma=(\dots,k,n,l,\dots)$ or $\sigma=(\dots,l,n,k,\dots)$. Then $k$ and $l$ are adjacent in
$\sigma\setminus n$, and gluon $n$ stands in the gap between them. It precedes one of them and follows the other, so
$c_k[\sigma]\,c_l[\sigma]=(+1)(-1)=-1$. Since $m\ge3$, each $\sigma'$ in which $k$ and $l$ are adjacent has exactly one such gap. Hence
\begin{equation}
\begin{aligned}
\Pi_{kk}&=2\sum_{\sigma'\in\mathcal O_m}\PT_{\sigma'}(x)^2=2\,\Pi_m(x,x),\\
\Pi_{kl}&=-\!\!\sum_{\sigma'\in\mathcal O_m:\,k,l\ \text{adjacent}}\!\!\PT_{\sigma'}(x)^2=-\mathcal A_{kl},
\end{aligned}
\label{eq:pairPi}
\end{equation}
the second for $k\ne l$.

\emph{Step 3 (comparison).} Since $n=m+1$, we have $(-1)^{n+1+m}=(-1)^{2m+2}=1$ and $\mathcal N_n=N\mathcal N_m$. For $k=l$ we
use the Casimir relation in Eq.~\eqref{eq:colourops} with the U(1) decoupling $P_0^{(k)}\mathcal P_m=0$, which give
$\mathbf T_k\cdot\mathbf T_k\,\mathcal P_m=C_A\mathcal P_m=2N\mathcal P_m$, and Eq.~\eqref{eq:holo} in the form
$\ang{\mathcal P_m,\mathcal P_m}=(-1)^m\mathcal N_m\,\Pi_m$ with $\Pi_m=\Pi_m(x,x)$:
\begingroup\allowdisplaybreaks
\begin{align}
&(-1)^{n+1}\ang{\mathcal P_m,\mathbf T_k\cdot\mathbf T_k\,\mathcal P_m}\nonumber\\
&\quad=(-1)^{n+1}\,2N\ang{\mathcal P_m,\mathcal P_m}\nonumber\\
&\quad=(-1)^{n+1}\,2N\,(-1)^m\mathcal N_m\,\Pi_m=2N\mathcal N_m\,\Pi_m\nonumber\\
&\quad=\mathcal N_n\cdot2\,\Pi_m=\mathcal N_n\,\Pi_{kk} .
\label{eq:pairdiagonal}
\end{align}
\endgroup
For $k\ne l$ the color-correlated square~\eqref{eq:correlated} gives
\begingroup\allowdisplaybreaks
\begin{align}
&(-1)^{n+1}\ang{\mathcal P_m,\mathbf T_k\cdot\mathbf T_l\,\mathcal P_m}\nonumber\\
&\quad=(-1)^{n+1}\big[-(-1)^mN\mathcal N_m\,\mathcal A_{kl}\big]\nonumber\\
&\quad=-(-1)^{n+1+m}\,\mathcal N_n\,\mathcal A_{kl}=-\mathcal N_n\,\mathcal A_{kl}\nonumber\\
&\quad=\mathcal N_n\,\Pi_{kl} .
\label{eq:pairoffdiagonal}
\end{align}
\endgroup
These are the two lines of Eq.~\eqref{eq:paircompare}. The coefficients of $e_k(u)\,e_l(v)$ on the two sides of
Eq.~\eqref{eq:polarized} agree for all $k$ and $l$, and so do the two sides.

\clearpage
\bibliography{references}

\end{document}